\documentclass[symmetry,article,submit,moreauthors]{Definitions/mdpi}

\Title{Scrutinizing the extraction of ground-state parameters from QCD sum rules}

\Author{Wolfgang Lucha \textsuperscript{1}\orcidA{}*, Dmitri Melikhov \textsuperscript{2}\orcidB{} and Silvano Simula \textsuperscript{3}\orcidC{}}
\AuthorNames{Wolfgang Lucha, Dmitri Melikhov, and Silvano Simula}
\address{%
$^{1}$ \quad
Marietta Blau Institute for Particle Physics, Austrian Academy of Sciences, Dominikanerbastei 16, A-1010 Vienna, Austria; Wolfgang.Lucha@oeaw.ac.at\\
$^{2}$ \quad D.~V.~Skobeltsyn Institute of Nuclear Physics, M.~V.~Lomonosov Moscow State University, 119991, Moscow, Russia; Joint Institute for Nuclear Research, 141980 Dubna, Russia; Faculty of Physics, University of Vienna, Boltzmanngasse 5, A-1090 Vienna, Austria; dmitri\_melikhov@gmx.de\\$^{3}$ \quad Istituto Nazionale di Fisica Nucleare, Sezione di Roma Tre, Via della Vasca Navale 84, I-00146 Rome, Italy; silvano.simula@roma3.infn.it}
\corres{Correspondence: Wolfgang.Lucha@oeaw.ac.at; wolfgang.lucha@cern.ch}

\abstract{\nolinenumbers QCD sum rules provide a means of translating the predictions of quantum chromodynamics (the quantum field theory that governs all strong interactions between quarks and gluons)~to the level of experimentally observable hadron states. In the actual study, we review, in due detail, a variety of promising improvements of the existing formalism of QCD sum rules proposed for both the conventional as well as the exotic, mesonic or baryonic, hadron~states.}


\begin{document}

\nolinenumbers

\section{Introduction}\label{sec:intro}
The method of QCD sum rules \cite{svz} is based on few relevant theoretical concepts: the nonperturbative structure of the physical QCD vacuum, the operator product expansion (OPE) and quark--hadron duality. The first concept states that the physical QCD vacuum is different from the perturbative-QCD vacuum and its description requires the introduction of condensates, i.e., non-vanishing amplitudes of gauge-invariant local operators over the physical vacuum. The framework of perturbative QCD can still be applied far from hadronic thresholds and the nonperturbative contributions given by the condensates appear as power corrections to the usual perturbative expressions. Such additions to the perturbative-QCD theory can be obtained by using the OPE.

The central quantity considered within the QCD sum-rule method is the correlator of quark currents over the physical vacuum.
The spectral representation for the correlator can be obtained in two different ways: either using the perturbative-QCD theory including condensates (i.e., the OPE) or using hadron saturation. Local quark--hadron duality claims that both representations of the spectral density should be equal to each other after the application of a proper, common smearing of the OPE and hadronic parts. The two smeared representations of the spectral density give the two sides of the QCD sum rule.

In order to extract hadron properties from QCD sum rules the choice of the smearing function is relevant. In particular, an appropriate choice could be the one allowing the dominance of a single hadronic state in the hadronic part of the sum rule, and at the same time the dominance of few condensates of the lowest dimension on the OPE side. In many cases it is possible to find smearing functions which satisfy the above competing requirements \cite{bell}. Then, one can obtain hadronic observables, such as masses, decay constants and form factors (see, e.g., the review papers \cite{shifman,ck} and references therein).
Depending on the choice of the smearing function one obtains various versions of the QCD sum rules (moment, Borel, Gaussian, etc). The resulting sum rules contain OPE parameters, such as quark masses and condensates, and parameters related to the smearing procedure, which may vary from one observable to another. The latter ones are usually fixed by requiring the stability of the QCD sum rule or from fits to available experimental and/or theoretical data.

A crucial issue is represented by the uncertainties of the extracted hadronic observables. Indeed, for many applications of the QCD sum-rule method, especially those for flavour physics, one needs rigorous error estimates of the extracted hadronic quantities for comparing theoretical predictions with experimental data. On the one hand, the OPE part of the sum rule lies fully within QCD and this allows (at least in principle) a rigorous treatment of the uncertainties. Indeed, while the
correlator in QCD is not known precisely because of uncertainties in quark masses, condensates, strong coupling, radiative corrections, etc., the corresponding uncertainties in the correlator may be systematically controlled (we stress: at least in principle). On the other hand, after the smearing of the spectral density and the application of quark--hadron duality the hadronic observable of interest is extracted through a numerical procedure based on an approximate stability of the sum rule. The uncertainties hidden in this step are more tricky.

The aim of this work is to summarize what has been achieved concerning the estimate of the systematic error associated to the extraction of hadronic observables from a typical Shifman--Vainshtein--Zakharov (SVZ) sum rule. In Sections~\ref{sec:sec1} and \ref{sec:sec2} we consider the extraction of few relevant hadronic parameters related to the ground state of a {\em conventional} quark-antiquark meson or three-quark baryon. In Section~\ref{Sec:MQ}, the case of {\em exotic} multiquark states is discussed.

\section{Bound-State Parameters Extracted from SVZ Dispersive Sum Rules}\label{sec:sec1}
In this section, we study the possibility to control systematic errors of the ground-state parameters obtained by SVZ sum rules \cite{svz,nsvz} and formulate modifications of the extraction procedure.

A QCD sum-rule calculation of hadron parameters \cite{svz} involves two steps: (i) one calculates the OPE series for a relevant correlator and obtains the sum rule which relates this OPE to the sum over hadronic states, and (ii) one
extracts the parameters of the ground state by a numerical procedure. Each of these steps leads to uncertainties in the final
result.

The first step lies fully within QCD and allows a rigorous treatment of the uncertainties: the correlator in QCD is not known
precisely (because of uncertainties in quark masses, condensates, $\alpha_s$, radiative corrections, etc.), but the corresponding errors in the correlator may be systematically controlled (at least in principle).

The second step lies beyond QCD and is more cumbersome: even if several terms of the OPE for the correlator were known precisely, the hadronic parameters might be extracted by a QCD sum rule only within some error, which may be treated as a systematic error of the method. It is useful to recall that a successful extraction of the hadronic parameters by a sum rule is not guaranteed: as noticed already in the classical papers \cite{svz,nsvz}, the method may work in some cases and fail in others; moreover, error estimates (in the mathematical sense) for the numbers obtained by sum rules may not be easily provided --- e.g., according to \cite{svz}, any value obtained by varying the parameters in the sum-rule stability region has equal probability. However, for many applications of sum rules, especially in flavour physics, one needs rigorous error estimates of the theoretical results for comparing theoretical predictions with the experimental data. Systematic errors of the sum-rule results are usually estimated by varying the Borel parameter and the continuum threshold within some ranges and are believed to be under control.

To understand better the systematic uncertainties of the extracted ground-state parameters, a quantum-mechanical potential model is an excellent tool \cite{nsvz,nsvz1,qmsr,orsay}:

(i) In the potential model, one can obtain the analogue of the truncated OPE for the vacuum Green function.

(ii) In the potential model, one can obtain the ground-state parameters by solving the Schr\"odinger equation.

These two features provide the possibility to control the extraction procedures and to work out possible improvements of these procedures.

(iii) Each step of the extraction procedures in the potential model and in QCD follow precisely the same pattern.

This feature gives us confidence, that the extraction procedures formulated and tested in a potential model can be successfully applied in QCD.

\subsection{\label{sect:qcd}Correlator and sum rule in QCD}
Let us consider the correlator
\begin{eqnarray}
\label{Pi_QCD} \Pi(p^2)=i \int d^4x e^{ipx}\langle
0|T\left(j_5(x)j_5^\dagger(0)\right)| 0\rangle
\end{eqnarray}
of two pseudoscalar currents $j_5(x)=(m_b+m_u)\bar q(x) i\gamma_5 b(x)$. The Borel-transformed OPE series for this correlator has the form
\begin{eqnarray}
\label{OPE_QCD}
\Pi(\tau)=\int\limits^\infty_{(m_b+m_u)^2}e^{-s\tau}\rho_{\rm pert}(s,\mu)ds + \Pi_{\rm power}(\tau,\mu),
\end{eqnarray}
where the perturbative spectral density has the form
\begin{eqnarray}
\label{rhopert} \rho_{\rm pert}(s,\mu)=\rho^{(0)}(s,\mu)+\frac{\alpha_s(\mu)}{\pi}\rho^{(1)}(s,\mu)+
\left(\frac{\alpha_s(\mu)}{\pi}\right)^2\rho^{(2)}(s,\mu)+\cdots,
\end{eqnarray}
$\mu$ being the renormalization scale.

We make use of the results for $\rho_{\rm pert}$ reported in \cite{jamin}. Our main goal here is to demonstrate that the extraction procedures in quantum-mechanical potential models and in QCD follow precisely the same pattern. This similarity
allows us to formulate an improved algorithm to the extraction of the decay constants which can be tested in potential models and then used (to some extent as an educated guess) in QCD.

The correlator (\ref{Pi_QCD}) may be calculated in terms of hadron intermediate states:
\begin{eqnarray}
 \label{Pi_phen}
 \Pi(\tau)=\Pi_{\rm g}(\tau)+\mbox{contributions of excited states},
\qquad \Pi_{\rm g}(\tau)\equiv {f_B^2M_B^4}e^{-M_B^2\tau},
\end{eqnarray}
where $f_B$ is the decay constant of the $B$-meson, defined by
\begin{eqnarray}
\label{decay_constant}
(m_b+m_u)\langle 0 |\bar u i\gamma_5 b| B \rangle = f_B M_B^2.
\end{eqnarray}
For large values of $\tau$ the contributions of the excited states decrease faster than the ground-state contribution and $\Pi(\tau)$ is dominated by the ground state. Unfortunately, the truncated OPE does not allow to evaluate the correlator~at sufficiently large $\tau$, so the excited states give a sizeable contribution to $\Pi(\tau)$ for the considered values of $\tau$.

According to the duality assumption, the contribution of the excited states is described by the perturbative contribution above some effective continuum threshold $s_{\rm eff}$. Then one obtains the following relation:
\begin{eqnarray}
\label{SR_QCD}
\Pi_{\rm g}(\tau)=\Pi_{\rm dual}(\tau, s_{\rm eff})
\end{eqnarray}
with
\begin{eqnarray}
 \label{Pidual}
\Pi_{\rm dual}(\tau, s_{\rm eff})\equiv
\int\limits^{s_{\rm eff}(\tau)}_{(m_b+m_u)^2} e^{-s\tau}\rho_{\rm pert}(s,\mu)\,ds + \Pi_{\rm power}(\tau,\mu).
\end{eqnarray}
In the region near the physical continuum threshold at $s=(M_{B^*}+m_\pi)^2$, the perturbative spectral density and the
hadron spectral density are very different. Consequently, the effective continuum threshold as defined in (\ref{SR_QCD}) turns
out to be necessarily a function of the Borel parameter $\tau$.

The necessity of the $\tau$-dependence of $s_{\rm eff}$ may be easily understood by comparing the left-hand side (l.h.s.) and right-hand side (r.h.s.) of (\ref{SR_QCD}): the only way to obtain a single exponential on the l.h.s.\ for a given spectral density of the integral representation on the r.h.s.\ is to have a $\tau$-dependent $s_{\rm eff}$.

The $\tau$-dependence of $s_{\rm eff}$ may be also demonstrated explicitly: for any value of the ground-state parameters on the l.h.s.\ of (\ref{SR_QCD}) one can obtain numerically $s_{\rm eff}$ and see that it does depend on $\tau$.

Let us emphasize an important feature of our approach: In the Borel-parameter space, the expression for the $\mu$-dependent $s_{\rm eff}(\mu)$ is a simple algebraic expression. In the momentum space, the introduction of the $p^2$-effective threshold leads to a highly-nonlocal relation. This explains why we introduce a Borel-parameter dependent threshold.

One should be aware of the fact that the $\tau$-dependence of $s_{\rm eff}$ cannot and does not contradict any principles of field theory: the dual correlator is a {\it hand-made} object; such an object does not emerge in field theory. Therefore, the properties of the dual correlator (e.g., its analytic properties) are very different from the properties of the field-theoretic correlators.

Clearly, the standard assumption of a $\tau$-independent $s_{\rm eff}$ is a possible assumption. We shall demonstrate, however, that relaxing this assumption leads to a visible improvement of the obtained results.

We define the dual decay constant and the dual invariant mass by the relations
\begin{eqnarray}
\label{fdual}
f_{\rm dual}^2(\tau)=M_B^{-4} e^{M_B^2\tau}\Pi_{\rm dual}(\tau, s_{\rm eff}(\tau)), \qquad
\label{mdual}
M_{\rm dual}^2(\tau)=-\frac{d}{d\tau}\log \Pi_{\rm dual}(\tau, s_{\rm eff}(\tau)).
\end{eqnarray}
Notice that the deviation of the dual mass from the actual mass of the ground state gives an indication of the excited-state
contributions picked up by the dual correlator.

If we use the exact bound-state parameters in (\ref{Pidual}), the corresponding $\tau$-dependent effective threshold is referred to as the {\it exact effective threshold}. So the possibility to find an approximation to the exact effective threshold and to control the accuracy of this approximation opens the way to control the systematic uncertainty of the bound-state parameters extracted from QCD sum rules.

It may seem that by now we have not gained much: instead of the unknown parameters $M_g$ and $R_g$ we have the full function
$s_{\rm eff}(\tau)$. We shall see shortly that we can propose an algorithm of finding an approximation to this quantity.

\subsection{\label{sect:qm}Correlator and sum rule in potential models}
In parallel to QCD, we consider a quantum-mechanical model with an interaction potential composed of a confining part, for which we take
the harmonic-oscillator (HO) form, and an attractive Coulomb interaction:
\begin{eqnarray}
\label{H}
H=\frac{k^2}{2m}+\frac{m\omega^2 r^2}{2}-\frac{\alpha}{r}.
\end{eqnarray}

\begin{figure}[htb]
\includegraphics[width=10cm]{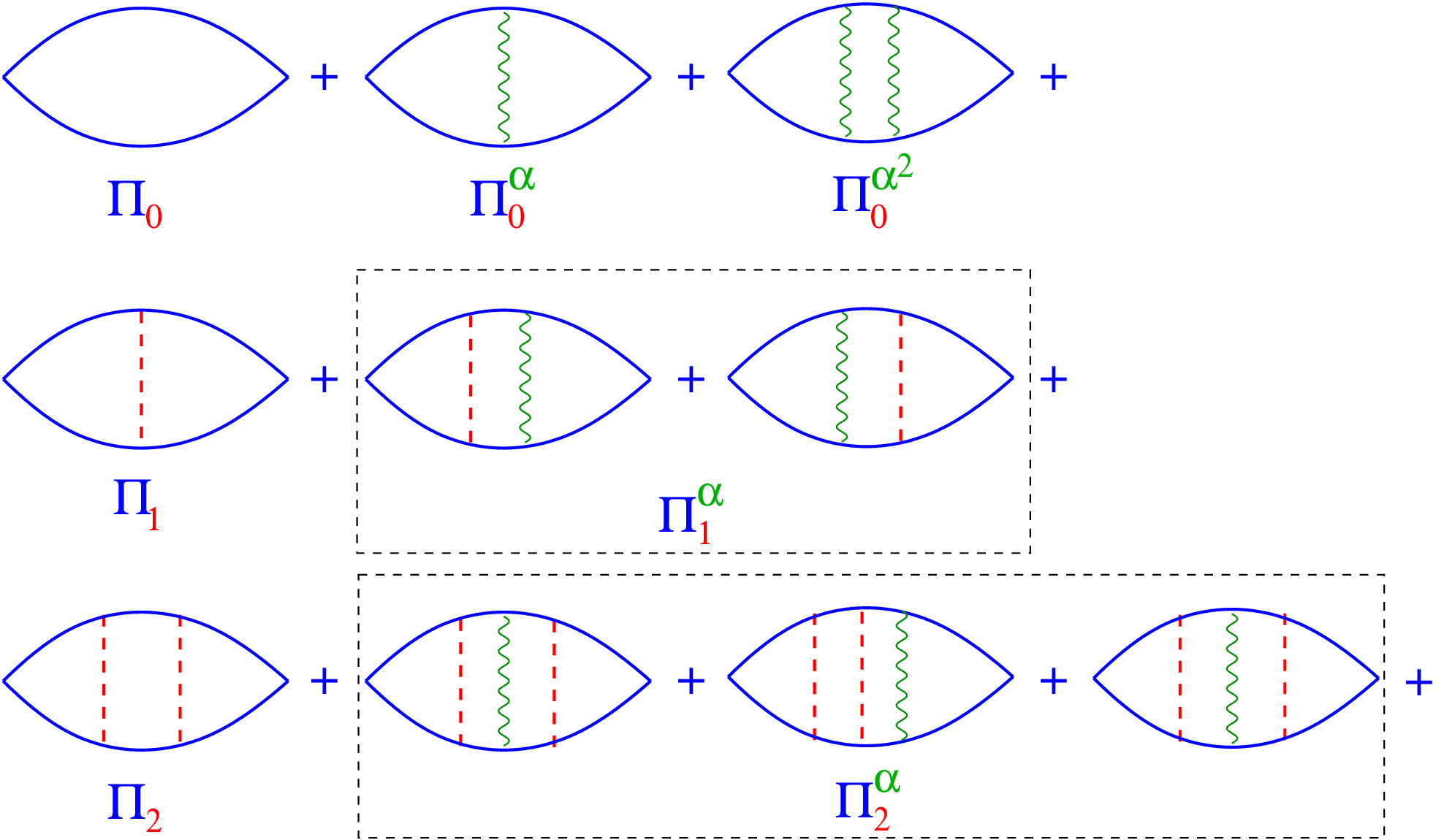}
\caption{\label{Fig:01}Expansion of the polarization operator $\Pi(E)$ in powers of the interaction: wavy lines (green)
represent the Coulomb-part exchange, dashed lines (red) represent the confining-part exchange.}
\end{figure}

A quantum-mechanical analogue of the Borelized two-point function has the form \cite{nsvz}
\begin{eqnarray}
\Pi(T)=\langle \vec r'=0|\exp(-H T)|\vec r=0\rangle.
\end{eqnarray}
We construct the analogue of the OPE series for this correlator by retaining, similar to the QCD case, the perturbative contributions up to $O(\alpha^2)$ (three loops of the non-relativistic field theory) and two power corrections, including $O(\alpha)$ corrections to them (see Figure~\ref{Fig:01}). The resulting expression reads (the correlator for a pure Coulomb potential can be found in~\cite{voloshin}):\footnote{Interestingly, at small values of $T$ the system behaves like a free system, since the contribution of the confining potential as well as~that of the radiative corrections vanish for small $T$. According to \cite{svz} this is a signature of asymptotic freedom. So, a non-relativistic potential model (\ref{H}) even with a constant $\alpha$ behaves like an asymptotically free theory.}
\begin{eqnarray}
\Pi_{\rm OPE}(T)&=&\Pi_{\rm pert}(T)+\Pi_{\rm power}(T),
\nonumber\\
\Pi_{\rm pert}(T)&=&
\left(\frac{m}{2\pi T}\right)^{3/2}
\left[1+\sqrt{2\pi mT}\alpha+\frac{1}{3}m\pi^2 T \alpha^2\right],
\nonumber\\
\Pi_{\rm power}(T)&=&
\left(\frac{m}{2\pi T}\right)^{3/2}\nonumber\\&\times&
\left[-\frac{\omega^2 T^2}{4}\left(1+\frac{11}{12}\sqrt{2\pi m T}\alpha\right)
+\frac{19}{480}\omega^4 T^4\left(1+\frac{1541}{1824}\sqrt{2\pi m T}\alpha\right)\right].
\end{eqnarray}
Now, according to the standard procedures of the method of sum rules, the dual correlator is obtained as follows: we represent
the perturbative contribution as a single spectral representation in the relative kinetic energy $z$ of the interacting quarks and cut this representation at $z_{\rm eff}$:
\begin{eqnarray}
\Pi_{\rm dual}(T,z_{\rm eff})&=&
\left(\frac{m}{2\pi}\right)^{3/2}\int\limits_0^{z_{\rm eff}} dz
\exp(-z T)\left[2\sqrt{\frac{z}{\pi}}+\sqrt{2\pi m}\alpha+\frac{\pi^{3/2} m\alpha^2}{3\sqrt{z}}\right]\nonumber\\
&+&\Pi_{\rm power}(T).
\end{eqnarray}
By construction, this dual correlator is related to the ground-state contribution by the exact expression
\begin{eqnarray}
\label{PidualQM}
\Pi_{\rm dual}(T,z_{\rm eff})=\Pi_{\rm g}(T)\equiv R_{\rm g}\exp(-E_{\rm g}T),\qquad R_{\rm g}=|\psi_{\rm g}(r=0)|^2.
\end{eqnarray}
We shall see that the exact effective continuum threshold defined according to (\ref{PidualQM}) is a function of the Borel time parameter $T$. Obviously, $R_g$ in the potential model is the analog of $f_P^2$ in QCD.

For our numerical analysis, we adopt the following parameter values: a reduced quark mass of $m=0.175$~GeV,~which corresponds
to a constituent quark mass of 0.350~GeV relevant for nonrelativistic computations; $\omega=0.5$~GeV, which leads to a realistic radius of the $q\bar q$ system, and $\alpha=0.3$.

The energy and wave function of the ground state are found by solving numerically the Schr\"odinger equation with the help of the Mathematica code provided in \cite{franz}: the ground-state energy is $E_g=0.6473$~GeV [for comparison, a pure HO model yields $E^{\rm HO}_g=0.75$~GeV]; the ground-state wave function at the origin has the value $\psi(r=0)=0.0783$~GeV$^{3/2}$ [$\psi^{\rm HO}(r=0)=(m \omega/\pi)^{3/4}= 0.068$ GeV$^{3/2}$]. Obviously, the effect of the Coulomb interaction is not small.

\subsection{\label{sect:sr}Improving the extraction of the decay constant. Probing the systematic uncertainties.}
Whether a $\tau$-independent or some $\tau$-dependent effective continuum threshold is considered, the crucial problem~is~the
choice of the criterion for fixing this quantity. We shall proceed as follows.
\subsubsection{The Borel window}
First, we must fix the working $\tau$ window where, on the one hand, the OPE gives an accurate description of the exact correlator (i.e., the higher-order radiative and power corrections are small) and, on the other hand, the ground~state gives a sizeable contribution to the correlator. In QCD, we set the window as follows:
\begin{eqnarray}
\label{our_window}
0.05\, {\rm GeV}^{-2} < \tau < 0.18\, {\rm GeV}^{-2}.
\end{eqnarray}
In the region $\tau < 0.18$ GeV$^{-2}$ the $\alpha_s$ and $\alpha_s^2$ terms to $\Pi(\tau)$ contribute less than 10\% and 3\% of the leading term, respectively. Power corrections give about 20\% of the leading term. We point out that the radiative corrections to the condensates increase rather fast with $\tau$, so it is preferable to stay at relatively low values of $\tau$. Therefore, our window is located at the lower values of $\tau$ compared to the window adopted in \cite{jamin}; in the region (\ref{our_window}), the accuracy of the truncated OPE is higher.

It is known that the experimental value of the $B$ meson decay constant is $f_B\approx 200$ MeV. Adopting this value, we may calculate the relative contribution of the ground state to the correlator. In our window it does not exceed 50\%.

In the potential model, we choose the window as
\begin{eqnarray}
0.2\, {\rm GeV}^{-1}< T < 0.8\, {\rm GeV}^{-1}.
\end{eqnarray}
For these values of $T$ the omitted unknown higher-order power corrections are negligible, so the correlator is known with good accuracy. The relative contribution of the ground state to the correlator amounts to 10\% at $T=0.2\, {\rm GeV}^{-1}$ and to 50\% at $T=0.8\,{\rm GeV}^{-1}$.

We shall see that, for a relative ground-state contribution of this size, our procedure allows one to extract the decay constant with a reasonable accuracy.

\subsubsection{Our criterion for fixing the effective continuum threshold\label{sec:zeff}}
Widely used is the so-called stability criterion: one looks for that constant value of $s_{\rm eff}$ for which the extracted~decay constant is most stable throughout the window. This Borel stability is an implementation of the self-evident statement that the physical observable cannot depend on $\tau$, an auxiliary parameter of the method. The problem is, however, that the independence of a hadron decay constant of $\tau$, being a necessary condition, is not sufficient to guarantee the extraction of the right value. We have given several examples for potential models \cite{LMS07c,LMS07f,LMS07d,LMS08a,M08a} which nicely demonstrate that assuming~a $\tau$-independent effective continuum threshold and fixing its value by requiring maximal stability in the Borel window may lead to the extraction of a very inaccurate value.

We proposed a different algorithm for the extraction of $f_B,$ {\em which makes use of the knowledge of the ground-state mass \cite{jamin}}. In parallel to QCD we present also the results for a quantum-mechanical model (\ref{H}). This is done in order to demonstrate the way our algorithm works in the case where the exact value of the decay constant is known. A comparison makes~clear that, with respect to the extraction procedure, there are no essential differences between QCD and quantum mechanics.

Our algorithm is very simple: we consider a set of $\tau$-dependent Ans\"atze for the effective continuum threshold (for the case of the potential model one just replaces $\tau\to T$ and $M\to E$):
\begin{eqnarray}
 \label{zeff}
 s^{(n)}_{\rm eff}(\tau)=
\sum\limits_{j=0}^{n}s_j^{(n)}\tau^{j}.
\end{eqnarray}
Obviously, the standard $\tau$-independent effective continuum threshold is also taken account by (\ref{zeff}). Now, we fix the parameters on the r.h.s.\ of (\ref{zeff}) as follows: we calculate the dual mass squared according to (\ref{mdual}) for the $\tau$-dependent $s_{\rm eff}$ of Eq.~(\ref{zeff}). We then evaluate $M^2_{\rm dual}(\tau)$ at several values of $\tau = \tau_i$ ($i = 1,\dots, N$, where $N$ can be taken arbitrarily large) chosen uniformly in the window. Finally, we minimize the squared difference between $M^2_{\rm dual}$ and the known value $M^2_B$:
\begin{eqnarray}
\label{chisq}
\chi^2 \equiv \frac{1}{N} \sum_{i = 1}^{N} \left[ M^2_{\rm dual}(\tau_i) - M_B^2 \right]^2.
\end{eqnarray}
This gives us the parameters of the effective continuum thresholds. As soon as the latter are fixed, it is straightforward to obtain the decay constant.

\begin{figure}[H]
\begin{adjustwidth}{-\extralength}{0cm}
\centering
\subfloat[\centering]{\includegraphics[width=7cm]{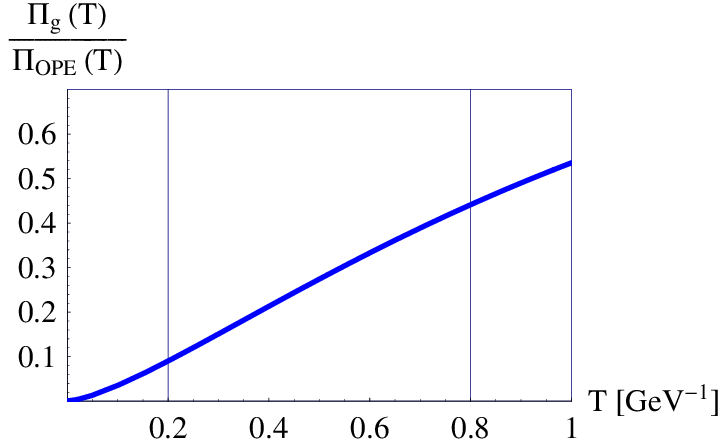}}
\subfloat[\centering]{\includegraphics[width=7cm]{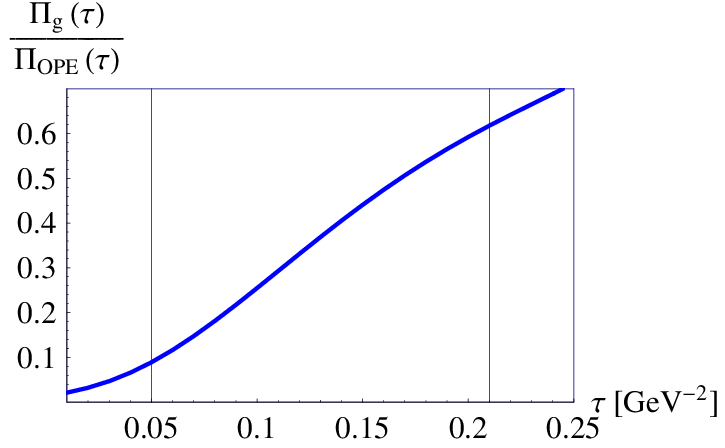}}\\
\subfloat[\centering]{\includegraphics[width=7cm]{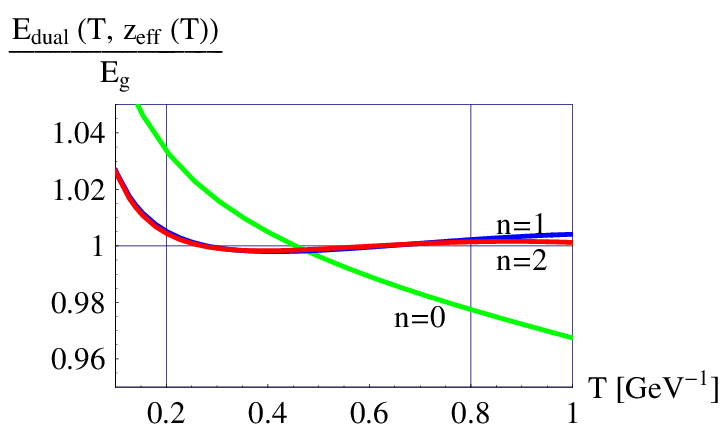}}
\subfloat[\centering]{\includegraphics[width=7cm]{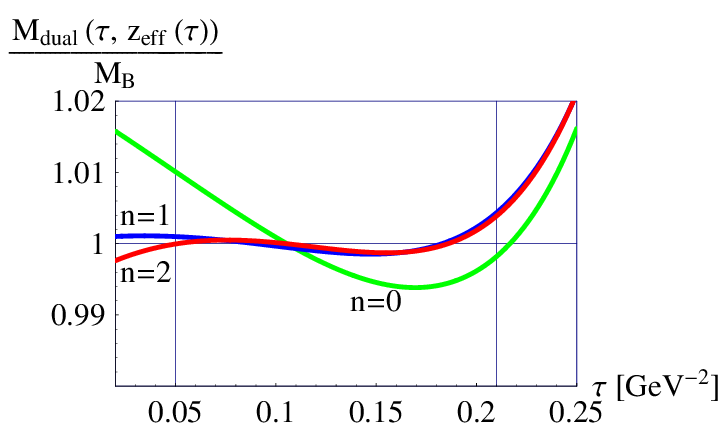}}\\
\subfloat[\centering]{\includegraphics[width=7cm]{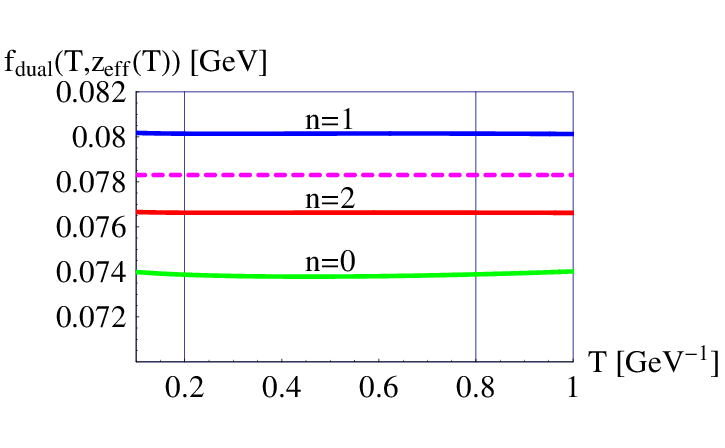}}
\subfloat[\centering]{\includegraphics[width=7cm]{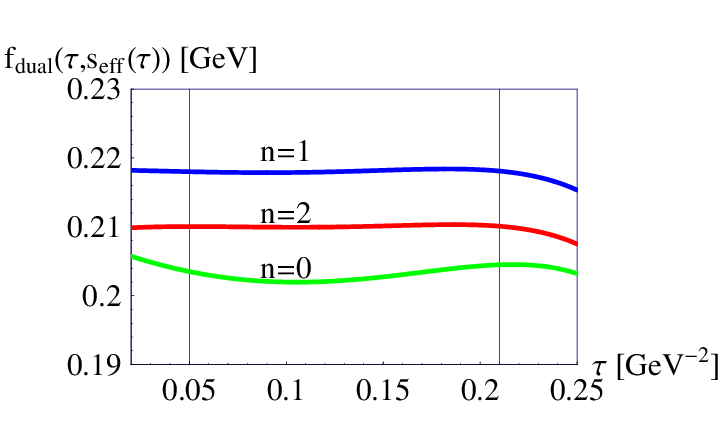}}
\end{adjustwidth}
\caption{\label{Plot:1} Left column: potential model (\ref{H}); right column: QCD. First line: relative contribution of the ground state to the correlator; second line: fitted dual mass; third line: corresponding dual decay constant. The dashed line in Figure~\ref{Plot:1}({\bf e}) corresponds to the~true value of the decay constant obtained by solving the Schr\"odinger equation. The index $n$ is the power of the polynomial Ansatz~for the Borel-parameter-dependent effective continuum threshold.}
\end{figure}

Figure~\ref{Plot:1} shows the results both for QCD and for our potential model; for the latter, the actual value of the decay constant has been found from the Schr\"odinger equation, so that we may control each step of the extraction procedure.

First, let us notice that the Borel-parameter-dependent effective thresholds corresponding to $n=1$ and $n=2$ lead to a visible improvement of the stability of the dual mass [Figures~\ref{Plot:1}({\bf c}) and ({\bf d})] compared to the constant threshold. This means that the dual correlator for $n>0$ is less contaminated by the excited states; according to the philosophy of QCD sum rules the better stability of $M_{\rm dual}$ with $n>0$ is an important achievement for the trustability of the results.

According to Figure~\ref{Plot:1}, in the potential model the true value of the decay constant lies in the band provided by the linear ($n=1$) and the quadratic ($n=2$) fits. We have checked that this result holds in a broad range of the parameters of the potential model. The similarities of each step of the extraction procedure in QCD and in the potential model~are evident.\footnote{One may observe that outside the window the behavior of the dual mass in QCD and in the potential model is not exactly the same. This is related to the fact that the quark condensate in QCD is negative, whereas the corresponding power correction in potential models (for any confining potential) has a positive sign.} Therefore, it is tempting to expect that also in QCD the decay constant lies in the range provided by the linear and the quadratic fits. Anyway, the difference of the results obtained for $n=1$ and $n=2$ constitutes a realistic estimate of the intrinsic uncertainty of the extracted decay constant. If one considers only the standard constant Ansatz ($n=0$) for the effective continuum threshold, the accuracy of the extracted decay constant cannot be probed.

\subsubsection{Uncertainties of the extracted decay constant}
The above discussion implies that the extracted result for the decay constant is sensitive both to the precise values~of the OPE parameters and to the particular prescription for fixing the effective continuum threshold. The corresponding uncertainties of the predicted decay constant are labeled as its {\it OPE-related error\/} and its {\it systematic~error}, respectively:
\begin{enumerate}\item{\it OPE-related error}. The OPE-related uncertainty is estimated as follows: We perform a bootstrap
analysis~\cite{bootstrap}~by allowing the OPE parameters to vary over the ranges quoted in Eqs.~(\ref{Eq:OPEP}), using 1000
bootstrap events. Gaussian distributions for all parameters but $\mu$ are employed. For $\mu$ we assume a uniform distribution in the corresponding range, which we choose to be $1 \leq \mu\;(\mathrm{GeV}) \leq 3$ for charmed mesons and $2 \leq \mu\;(\mathrm{GeV}) \leq 8$ for beauty mesons.~The resulting distribution of the decay constant turns out to be close to a Gaussian shape. The quoted OPE-related error is therefore the Gaussian error.\item{\it Systematic error}. The systematic uncertainty of some hadron parameter obtained by the sum-rule method (i.e., the error related to the intrinsically limited accuracy of this approach) represents the perhaps most subtle point in all applications of this method. So far no way to provide a {\it rigorous\/} --- in the mathematical sense --- systematic error has been devised. However, a {\it realistic} estimate of the corresponding error may be found:~As~prompted by detailed comparisons of the extraction of the decay constant in QCD and in potential models of the previous section, the band~of~$f_P$ values
spanned by the linear, quadratic, and cubic Ans\"atze for the effective continuum threshold contains~the~true value of the decay constant. Trusting in these findings, the half-width of this band is interpreted as the systematic error of the decay constant. Presently, we do not envisage any other possibility to provide more reliable estimates for the systematic error.
\end{enumerate}

\subsection{\label{sect:conclusions}Summary of our comparison of sum rules in QCD and in potential models}
We have presented a detailed analysis of the extraction of the decay constant from the two-point function in QCD and in a potential model. Our results may be summarized as follows:
\begin{enumerate}\item The comparison makes obvious that, with respect to the extraction of the ground-state parameters, there are no essential differences between QCD and quantum mechanics: as soon as the parameters of the Lagrangian are fixed, and the truncated OPE is calculated with a reasonable accuracy (taking into account also the relevant choice of the renormalization scale in QCD), the extraction procedures are very similar.

At first glance, this similarity might look surprising since we know that the structure of bound states in potential models and the structure of bound states in QCD are rather different. However, the method of dispersive sum rules does not make use of (and does not provide) information about the details of the ground-state structure. What really matters for extracting the ground-state parameters in this method is the structure of the OPE for a given correlator. Since the structure of the OPE in QCD and of its analogue in potential models is rather similar, it should not be surprising at all that the extraction procedures in potential models and in QCD are similar, too.

In view of the above similarity, our results for the extraction of the ground-state parameters (including also the form factors \cite{LMSS09}) obtained in potential models have direct implications for the corresponding analyses~in QCD and should be taken quite seriously.
\item Allowing for $\tau$-dependent Ans\"atze for the effective continuum threshold leads to two essential improvements:

(a) The stability of both the dual mass and the dual decay constant in the window is considerably improved if one proceeds from the standard $\tau$-independent to the $\tau$-dependent Ansatz for the effective continuum threshold.

(b) In the potential model, where the exact decay constant has been calculated from the Schr\"odinger equation, allowing for a $\tau$-dependent effective continuum threshold and fixing its parameters according to (\ref{chisq}) --- i.e., by minimizing the deviation of the dual mass from the known ground-state mass in the window --- leads to the extraction of a more accurate value. As follows from our analysis, a realistic band of values of the decay constant is provided by the numerical results obtained with the linear and quadratic Ans\"atze for the effective continuum threshold. The intrinsic uncertainty (i.e., the one related to the extraction procedure) of the decay constant found in this way is expected to be at the level of a few percent.

Although not rigorous in the mathematical sense, this estimate for the systematic uncertainty may be considered as a realistic educated guess supported by findings in models where the true value of the decay constant is known. Moreover, we have~doubts that a more rigorous estimate of the intrinsic error of the method of sum rules may be obtained in principle.
\end{enumerate}

In the next section, we shall see that the concept of a $\tau$-dependent threshold, complemented by our algorithm to fix this quantity and to probe the systematic uncertainties, has strong impact on the extraction of decay constants of heavy mesons in QCD.

\section{\label{sec:sec2}Improved QCD Sum Rules Applied to Heavy-Meson Decay Constants}
The extraction of the ground-state decay constant within the method of QCD sum rules is a complicated problem:

First, one should derive a reliable OPE for the Borel-transformed (vulgo ``Borelized'') correlator $\Pi(\tau)$. The OPE in QCD is a double expansion: a perturbative expansion in powers of the strong coupling~$\alpha_s$ and an expansion~in powers of the Borel parameter $\tau$ in terms of condensates of increasing dimension. In practice,~one has a truncated double series for which at most a few lowest-order terms can be calculated. This truncated series~for~the correlator depends explicitly on the renormalization scheme and scale (even in those cases where the full correlator~does not), and the magnitude of the unknown higher-order terms crucially depends on the relevant choice of this scheme~and scale. Therefore, controlling higher-order perturbative corrections poses a serious problem.

Since the pioneering work \cite{aliev}, the correlator expressed in terms of the on-shell (or pole) heavy-quark mass has~been
employed for the extraction of the decay constant. However, after the three-loop result for the correlator has appeared
\cite{chetyrkin} it became evident that the perturbative expansion in terms of the on-shell mass shows no signal of convergence:~the LO, NLO, and NNLO terms all give comparable contributions to the decay constant. In contrast to this, a reshuffling~of the perturbative expansion making use of the $\overline{\rm MS}$ mass of the heavy quark leads to a clear hierarchy of the perturbative contributions to the decay constant \cite{jamin}. So, we adopt the OPE of the relevant correlator in terms of the~$\overline{\rm MS}$ heavy-quark mass, denoted hereafter by $m_Q\equiv \overline{m}_Q(\overline{m}_Q)$.

Second, the knowledge of the correlator for only moderate values of $\tau$ allows one to extract the characteristics of the bound state with some error which reflects the intrinsic uncertainty of the method of QCD sum rules.

This section presents the extraction of decay constants of pseudoscalar and vector heavy mesons from a truncated OPE applying our algorithm described in the previous section. As already mentioned, our algorithm involves the Borel-parameter dependent effective dual threshold and allows one to probe all the uncertainties --- of both OPE and intrinsic (i.e., systematic) origin --- in the decay constants.

The OPE parameters used in our analysis are listed below:
\begin{eqnarray}\label{Table:1}
&&m(2\;{\rm GeV})= (3.5 \pm 0.5)\; {\rm MeV},\quad m_s(2\;{\rm
GeV})= (100 \pm 10)\; {\rm MeV},\nonumber\\ &&\langle \bar
qq\rangle(2\; {\rm GeV})=-((267\pm 17) \;{\rm
MeV})^3,\quad\frac{\langle \bar ss\rangle(2\; {\rm GeV})}{\langle
\bar qq\rangle(2\; {\rm GeV})}=0.8\pm 0.3,\nonumber\\ &&
\left\langle\frac{\alpha_s}{\pi}GG\right\rangle=(0.024\pm
0.012)\;{\rm GeV}^4,\quad m_0^2=(0.8\pm 0.2)\;{\rm
GeV}^2,\nonumber\\ &&\alpha_S(M_Z)=0.1176\pm 0.0020.\label{Eq:OPEP}
\end{eqnarray}
As a benchmark, we perform the calculations for the very accurate values, reported in \cite{mb},
\begin{eqnarray}
 m_c=(1.279\pm 0.013)\;{\rm GeV},\quad m_b=(4.163\pm 0.016)\;{\rm GeV}.
 \label{Eq:mc2}
\end{eqnarray}

\subsection{Vacuum correlator of pseudoscalar currents and sum rule for $f_P$}
\label{Sec:CSR}
We consider the correlator
\begin{eqnarray}
 \label{PiP_QCD}
 \Pi(p^2)=i \int d^4x\, e^{ipx}\langle
0|T\left(j_5(x)j^\dagger_5(0)\right)| 0\rangle
\end{eqnarray}
of two pseudoscalar heavy--light currents
\begin{eqnarray}
j_5(x)=(m_Q+m)\bar q(x) i\gamma_5 Q(x).
\end{eqnarray}
The Borel-transformed OPE series for this correlator is of the form
\begin{eqnarray}
\label{OPEP_QCD}
\Pi(\tau)=\int\limits^\infty_{(m_Q+m)^2}ds\,e^{-s\tau}\rho_{\rm
pert}(s,\mu) + \Pi_{\rm power}(\tau,\mu),
\end{eqnarray}
where the perturbative spectral density may be found as a power series in the strong coupling $\alpha_s$ \cite{chetyrkin}.

The explicit expressions for the perturbative spectral densities and the power corrections used in our analysis are given in \cite{LMS11a,LMS10b,LMS13}. These expressions are based on rewriting the results of \cite{chetyrkin,jamin} in the $\overline{MS}$ scheme, in which case the perturbative part of the OPE series for the pseudoscalar correlator exhibits reasonable convergence.

The correlator (\ref{PiP_QCD}) may be evaluated by inserting a complete set of hadronic intermediate states:
\begin{eqnarray}
 \label{PiP_phen}
 \Pi(\tau)={f_Q^2
M_Q^4}e^{-M_Q^2\tau}+\mbox{contributions of higher states},
\end{eqnarray}
where $f_Q$ is the decay constant of the $P_Q$ meson, defined according to
\begin{eqnarray}
 \label{fP}
 (m_Q+m) \langle 0 |\bar u i\gamma_5 Q| P_Q
\rangle = f_Q M_Q^2.
\end{eqnarray}
Employing the quark--hadron duality assumption, one obtains the following relation:
\begin{eqnarray}
 \label{PiP_dual}
 f_Q^2 M_Q^4 e^{-M_Q^2\tau}=\Pi_{\rm dual}(\tau,
s_{\rm eff}(\tau)) \equiv \int\limits^{s_{\rm
eff}(\tau)}_{(m_Q+m)^2}ds\, e^{-s\tau}\rho_{\rm pert}(s,\mu) +
\Pi_{\rm power}(\tau,\mu).
\end{eqnarray}

\subsection{Decay constants of the $D$ and $D_s$ mesons}\label{Sec:DDC}
\begin{figure}[!ht]
\begin{adjustwidth}{-\extralength}{0cm}
\centering
\subfloat[\centering]{\includegraphics[width=6.16cm]{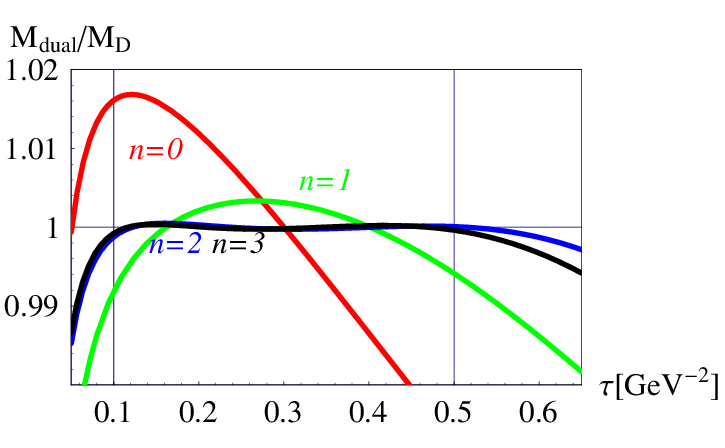}}
\subfloat[\centering]{\includegraphics[width=6.16cm]{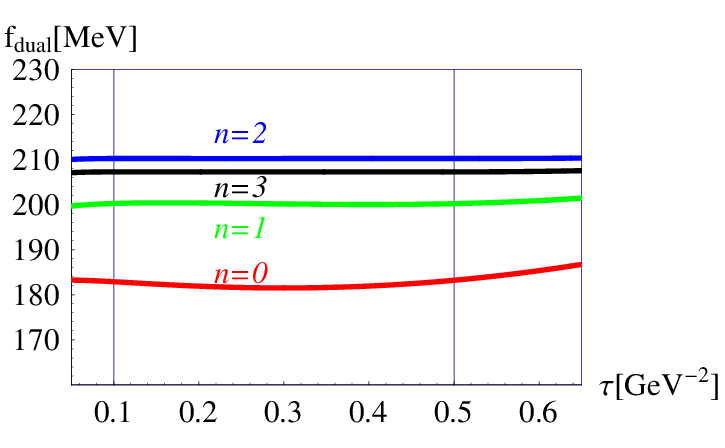}}
\subfloat[\centering]{\includegraphics[width=6.16cm]{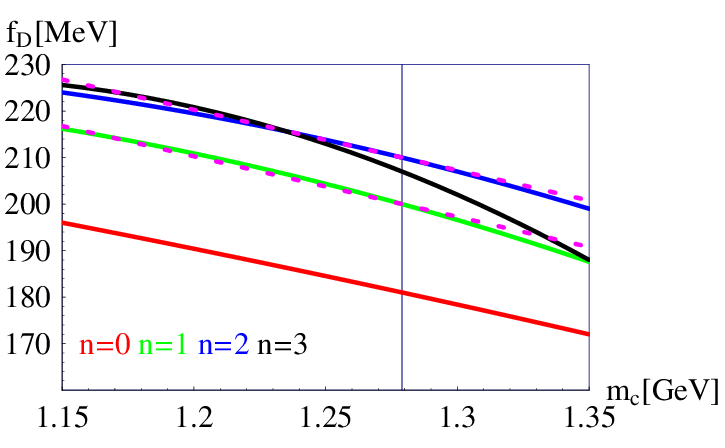}}
\end{adjustwidth}
\caption{\label{Plot:fD}Dual mass ({\bf a}) and dual decay constant ({\bf b}) of the $D$ meson extracted by adopting different Ans\"atze (\ref{zeff}) for the~effective continuum threshold $s_{\rm eff}(\tau)$ and fixing these thresholds according to (\ref{chisq}). The results for $m_c\equiv {\overline m}_c({\overline m_c})=1.279$ GeV, $\mu=m_c$, and central values of the other relevant parameters are presented. ({\bf c}) Dual decay constant of the $D$ meson vs.\ $m_c$ for $\mu=m_c$~and central values of the other OPE parameters. The index $n=0,1,2,3$ denotes the power of our polynomial Ansatz for the effective continuum threshold in (\ref{zeff}).}
\end{figure}

The Borel window for the charmed meson is chosen according to the criteria discussed above: $\tau=(0.1 - 0.5)\;\mbox{GeV}^{-2}$. Figure~\ref{Plot:fD} illustrates the application of our prescription of obtaining the effective continuum threshold and extracting the corresponding $f_D$. (For the corresponding plots for $f_{D_s}$, which look very similar, we refer to \cite{LMS11a,LMS10b}).

We would like to point out that $\tau$-dependent effective thresholds lead to a much better~reproduction of the meson mass in the window than a constant one (Figure~\ref{Plot:fD}a). This signals that the dual correlators corresponding~to the $\tau$-dependent thresholds are less contaminated by the excited states.

The systematic uncertainty is described by the band of values delimited by the two dotted lines in Figure~\ref{Plot:fD}({\bf c}), which include the results~derived with the linear, quadratic, and cubic Ans\"atze for the effective continuum threshold. We assume the flat distribution of the decay constant in this range.

\begin{figure}[htb]
\begin{adjustwidth}{-\extralength}{0cm}
\centering
\subfloat[\centering]{\includegraphics[width=6.8cm]{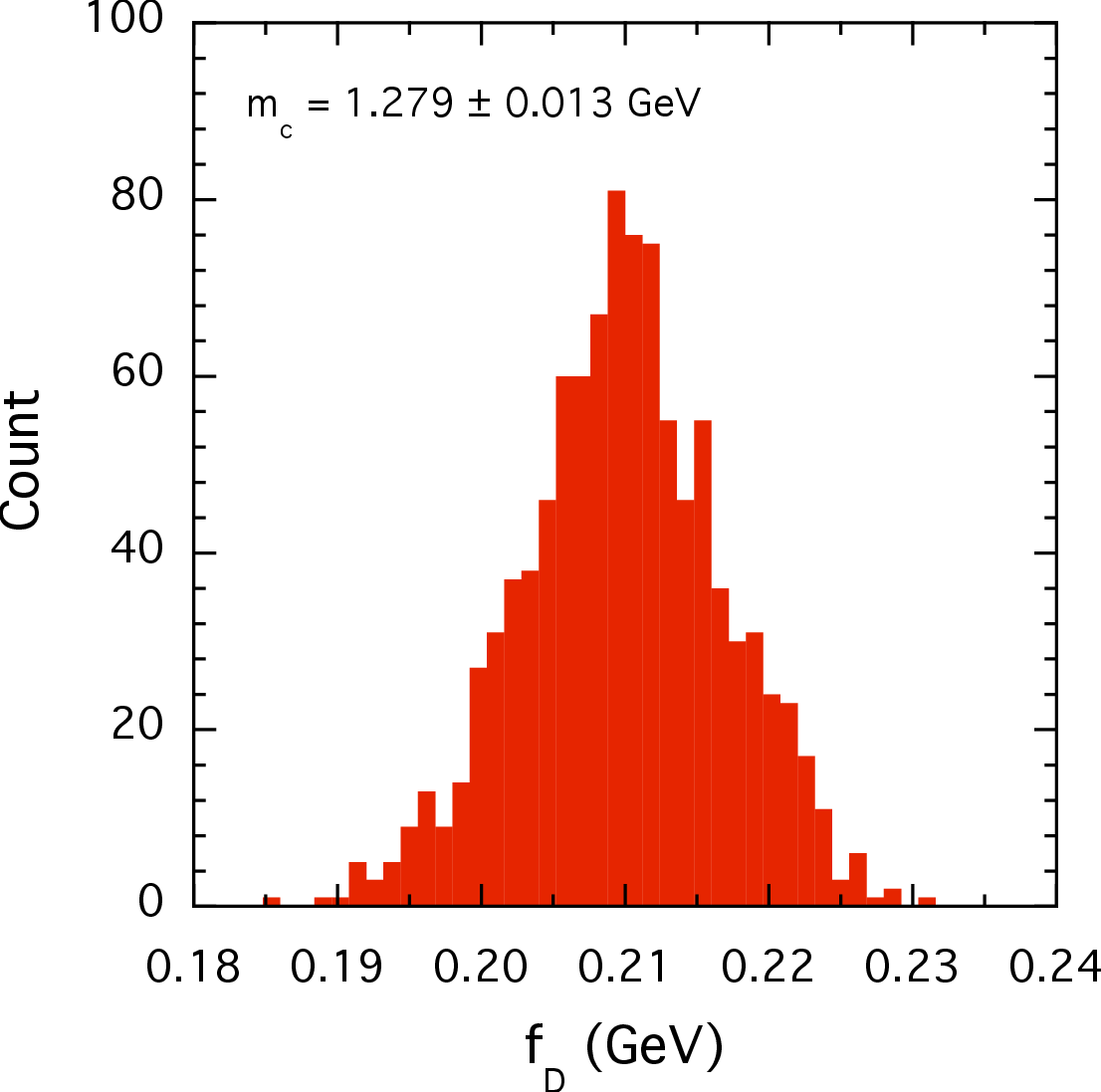}}\hspace{3ex}
\subfloat[\centering]{\includegraphics[width=6.8cm]{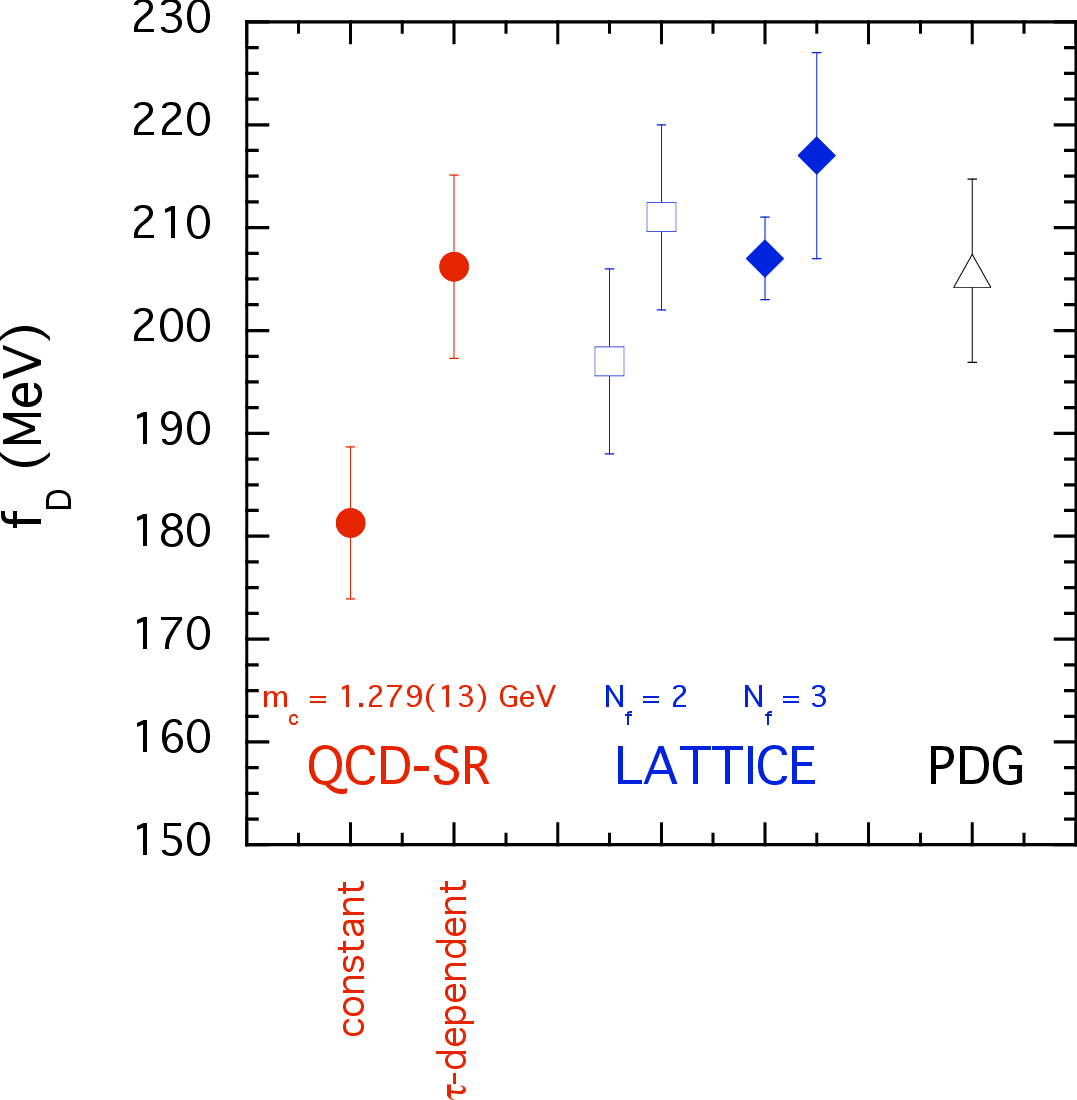}}
\end{adjustwidth}
\caption{\label{Plot:fD_bootstrap}({\bf a}) Distribution of $f_D$ obtained by a bootstrap analysis of the OPE uncertainties. For all OPE parameters but $\mu$, Gaussian distributions with corresponding errors quoted in (\ref{Eq:OPEP}) are employed. A variation of $m_c$ in the interval (\ref{Eq:mc2}) is allowed. For $\mu$, we assume a uniform distribution in the~range $1\;{\rm GeV} < \mu < 3\; {\rm GeV}$. ({\bf b}) Summary of our results for $f_D$. For comparison, the lattice results are shown for two dynamical light flavours ($N_f = 2$) \cite{ETMC1,ETMC2} and three dynamical~flavours~($N_f = 3$) \cite{HPQCD1,FNAL+MILC1}. The triangle represents the experimental result from PDG \cite{PDG}. For the $\tau$-dependent QCD-SR result,~the depicted error is the sum of the OPE and systematic uncertainties given in (\ref{fD}), added in quadrature.}
\end{figure}

\begin{figure}[H]
\begin{adjustwidth}{-\extralength}{0cm}
\centering
\subfloat[\centering]{\includegraphics[width=6.8cm]{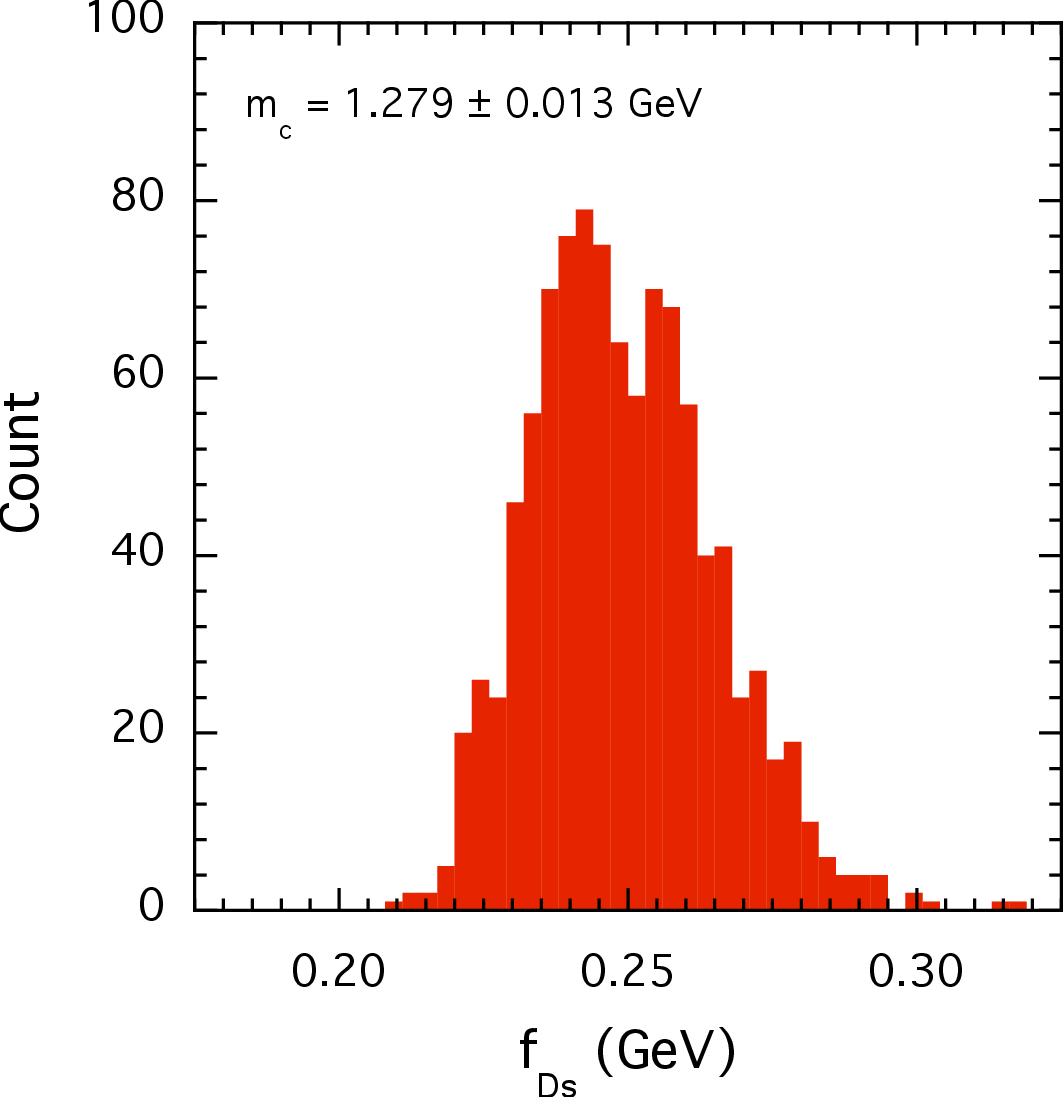}}\hspace{4ex}
\subfloat[\centering]{\includegraphics[width=6.8cm]{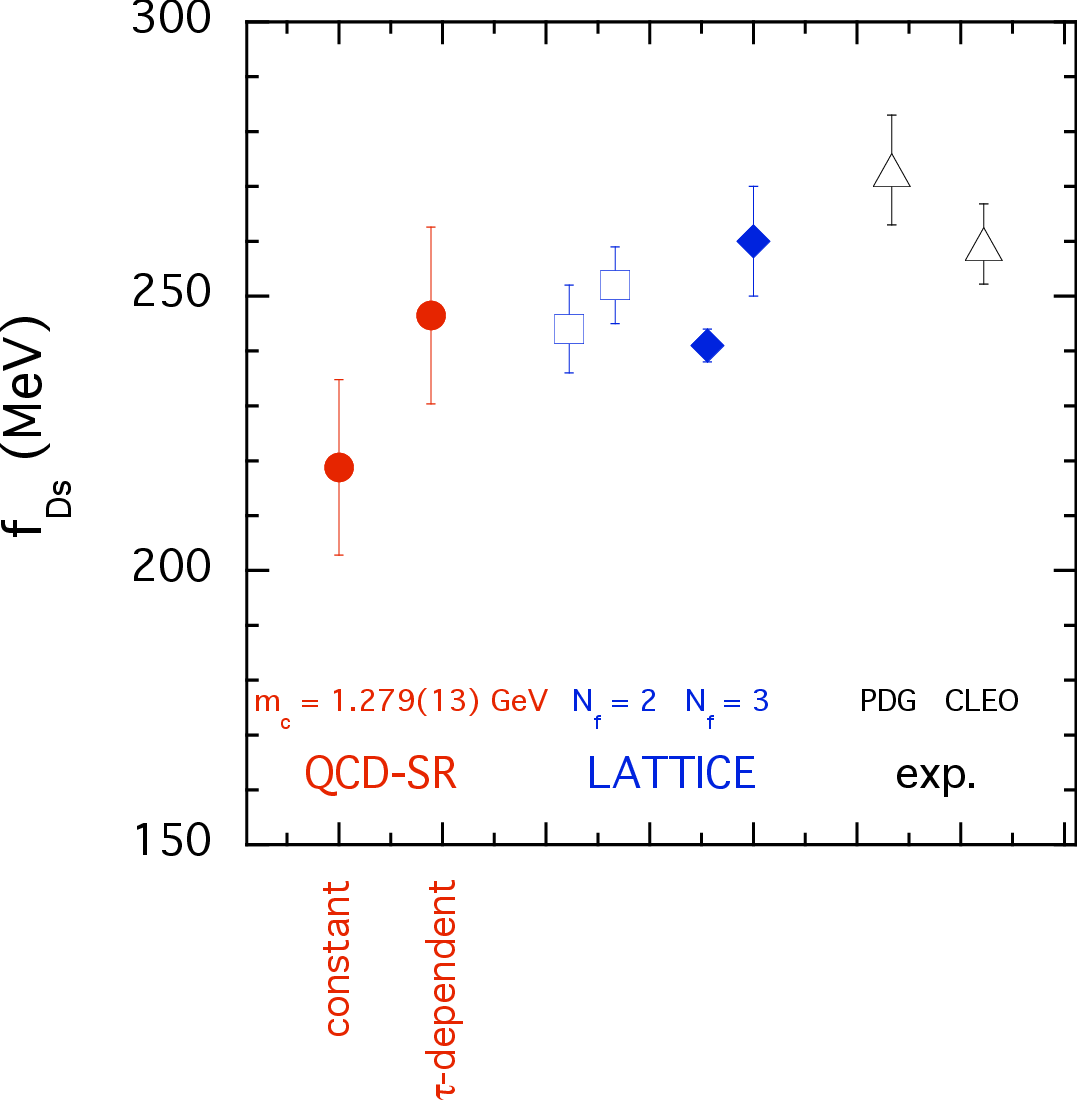}}
\end{adjustwidth}
\caption{\label{Plot:fDs_bootstrap}({\bf a}) Distribution of $f_{D_s}$ as corresponding errors given in (\ref{Eq:OPEP}) are adopted. A variation of $m_c$ in the interval (\ref{Eq:mc2}) is~allowed. For $\mu$, we assume a uniform distribution in the range $1\;{\rm GeV} < \mu < 3\; {\rm GeV}$. ({\bf b}) Summary of our results for $f_{Ds}$. Lattice results are depicted for $N_f=2$ \cite{ETMC1,ETMC2} and $N_f=3$ \cite{HPQCD1,FNAL+MILC1}. The experimental results are from PDG \cite{PDG} and the CLEO~collaboration~\cite{cleo}. For the $\tau$-dependent QCD-SR result, the error shown is the sum of the OPE and systematic uncertainties given in (\ref{fDs}), added~in quadrature.}
\end{figure}

Figures~\ref{Plot:fD_bootstrap}({\bf a}) and \ref{Plot:fDs_bootstrap}({\bf a}) display the results of a bootstrap analysis of the OPE uncertainties. The distribution has a Gaussian shape, and therefore the corresponding OPE uncertainty is the Gaussian error. Adding the width of the band provided by the $\tau$-dependent $n=1,2,3$ Ans\"atze for the effective continuum threshold as the (intrinsic) systematic error of our approach, we obtain the following results:
\begin{eqnarray}
 \label{fD}
 && f_{D} = (206.2 \pm 7.3_{\rm (OPE)} \pm 5.1_{\rm
 (syst)})\; \mbox{MeV},\\
 \label{fDs}
 &&
 f_{D_s} = (245.3 \pm 15.7_{\rm (OPE)} \pm 4.5_{\rm
(syst)})\; {\rm MeV}.
\end{eqnarray}
The main source of the OPE uncertainty in the extracted $f_D$ and $f_{D_s}$ comes from the OPE parameters other than $m_c$ (mainly, the renormalization scale and the quark condensate).

Notice that the bootstrap procedure for a $\tau$-independent effective threshold gives a substantially lower $f_D$ range,~viz., $f_D{(n=0)} = (181.3\pm 7.4_{\rm (OPE)})\; \mbox{MeV}$ and $f_{D_s}{(n=0)} = (218.8 \pm
16.1_{\rm (OPE)})\;{\rm MeV}$, which deviate from our results (\ref{fD}) and (\ref{fDs}) obtained using $\tau$-dependent thresholds by almost three times the~OPE uncertainty. Moreover, as already noted in the previous section, making use
of merely a constant Ansatz~for the effective continuum threshold does not allow one to probe at all the intrinsic systematic error of the QCD sum~rule. From (\ref{fD}) and (\ref{fDs}) the latter turns out to be of the same order as the OPE uncertainty.

The $\tau$-dependent threshold leads to a clearly discernible effect and brings the QCD sum-rule results into~perfect agreement with recent lattice results and the data (Figure~\ref{Plot:fD_bootstrap}({\bf b})). A perfect agreement of our result with the lattice ones~and with experiment provides a further confirmation of the reliability of our procedure.

For the ratio of the $D_{(s)}$-meson decay constants, we find
\begin{eqnarray}
\label{ratioD} f_{D_s}/f_D = 1.193\pm 0.025_{(\rm OPE)}\pm
0.007_{(\rm syst)},
\end{eqnarray}
to be compared with the PDG average, $f_{D_s}/f_D = 1.25\pm 0.06$ \cite{PDG}, and the recent lattice results $f_{D_s}/f_D = 1.24 \pm 0.03$~\cite{ETMC1} at $N_f=2$, and $f_{D_s}/f_D = 1.164 \pm 0.011$ \cite{HPQCD1} and $f_{D_s}/f_D = 1.20 \pm 0.02$ \cite{FNAL+MILC1} at $N_f=3$. The error in (\ref{ratioD}) comes~mainly from the uncertainties in the quark condensates: $\langle \bar s s\rangle/\langle \bar q q\rangle=0.8\pm 0.3$.

\subsection{Decay constants of the $B$ and $B_s$ mesons}\label{Sec:BDC}
\begin{figure}[htb]
\begin{adjustwidth}{-\extralength}{0cm}
\centering
\subfloat[\centering]{\includegraphics[width=6.16cm]{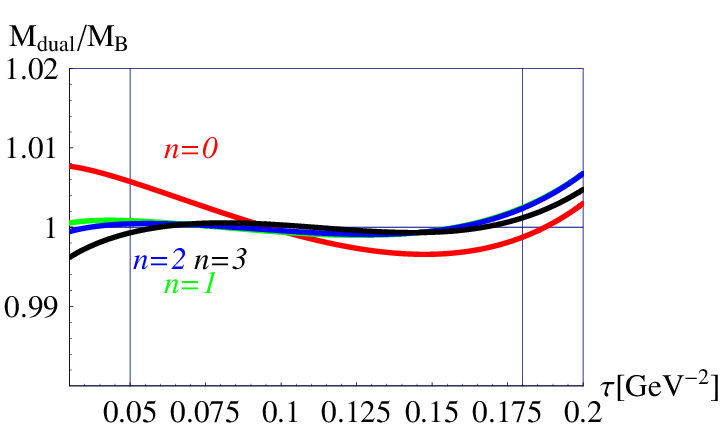}}
\subfloat[\centering]{\includegraphics[width=6.16cm]{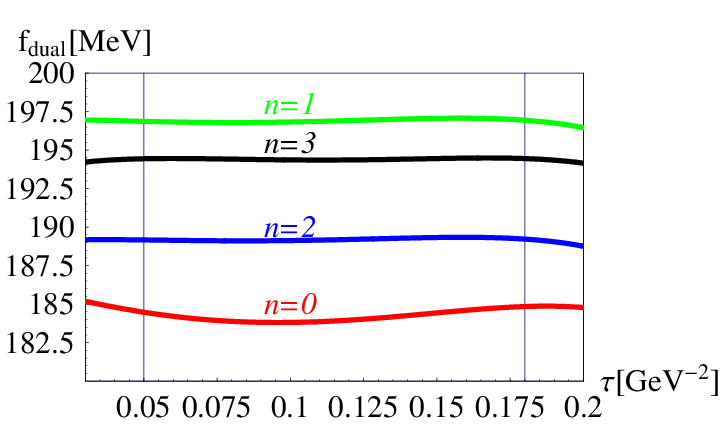}}
\subfloat[\centering]{\includegraphics[width=6.16cm]{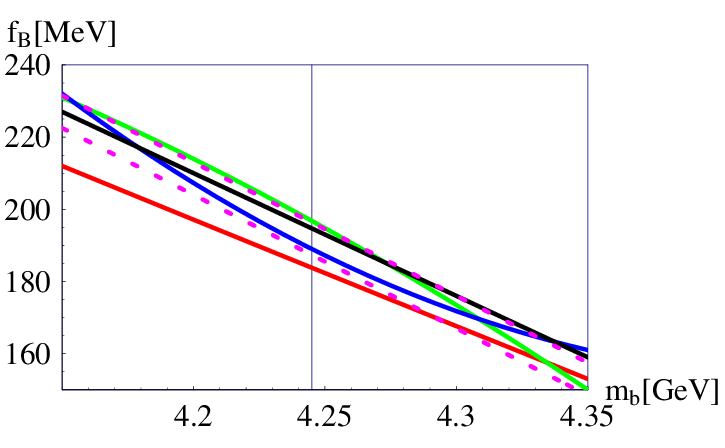}}
\end{adjustwidth}
\caption{\label{Plot:fB}Dual mass ({\bf a}) and dual decay constant ({\bf b}) of the $B$ meson, obtained by using different Ans\"atze (\ref{zeff}) for the effective continuum threshold $s_{\rm eff}(\tau)$ and fixing the coefficients according to (\ref{chisq}). The results for $m_b\equiv {\overline m}_b({\overline m_b})=4.245\;\mbox{GeV}$,~$\mu=m_b$,~and central values of all other relevant parameters are presented. ({\bf c}) Dual decay constant of the $B$ meson vs.\ $m_b$ for $\mu=m_b$ and central values of all other OPE parameters. The index $n=0,1,2,3$ denotes the power of the polynomial Ansatz (\ref{zeff}) for the effective continuum threshold.}
\end{figure}

The Borel window for $B$ and $B_S$ is chosen as $\tau = (0.05 - 0.18)\; {\rm GeV}^{-2}$ \cite{LMS10b}. Figure~\ref{Plot:fB} shows the application of our prescription to the extraction of $f_B$.

The systematic uncertainty of the sum-rule estimate for $f_B$ is given by the band of values delimited by the two dotted lines in Figure~\ref{Plot:fB}({\bf c}) which, as before, include~the results obtained with the linear, quadratic, and cubic Ans\"atze for the effective continuum threshold.

In \cite{LMS14b} we performed a bootstrap analysis of $f_B$ and $f_{B_s}$ combining all OPE uncertainties. We assume Gaussian distributions~for the OPE parameters (quark masses, condensates) with corresponding errors. The renormalization scale $\mu$ is assumed~to be uniformly distributed in the interval $2\le \mu\; (\mbox{GeV}) \le 8$.

The pseudoscalar correlator $\Pi(\tau)$ has dimension six and is therefore highly sensitive to the precise value of $m_b$. Because of this sensitivity, the sum-rule estimates for $f_B$ and $f_{B_s}$ strongly depend on $m_b$.

\begin{figure}[H]
\begin{adjustwidth}{-\extralength}{0cm}
\centering
\subfloat[\centering]{\includegraphics[width=7.5cm]{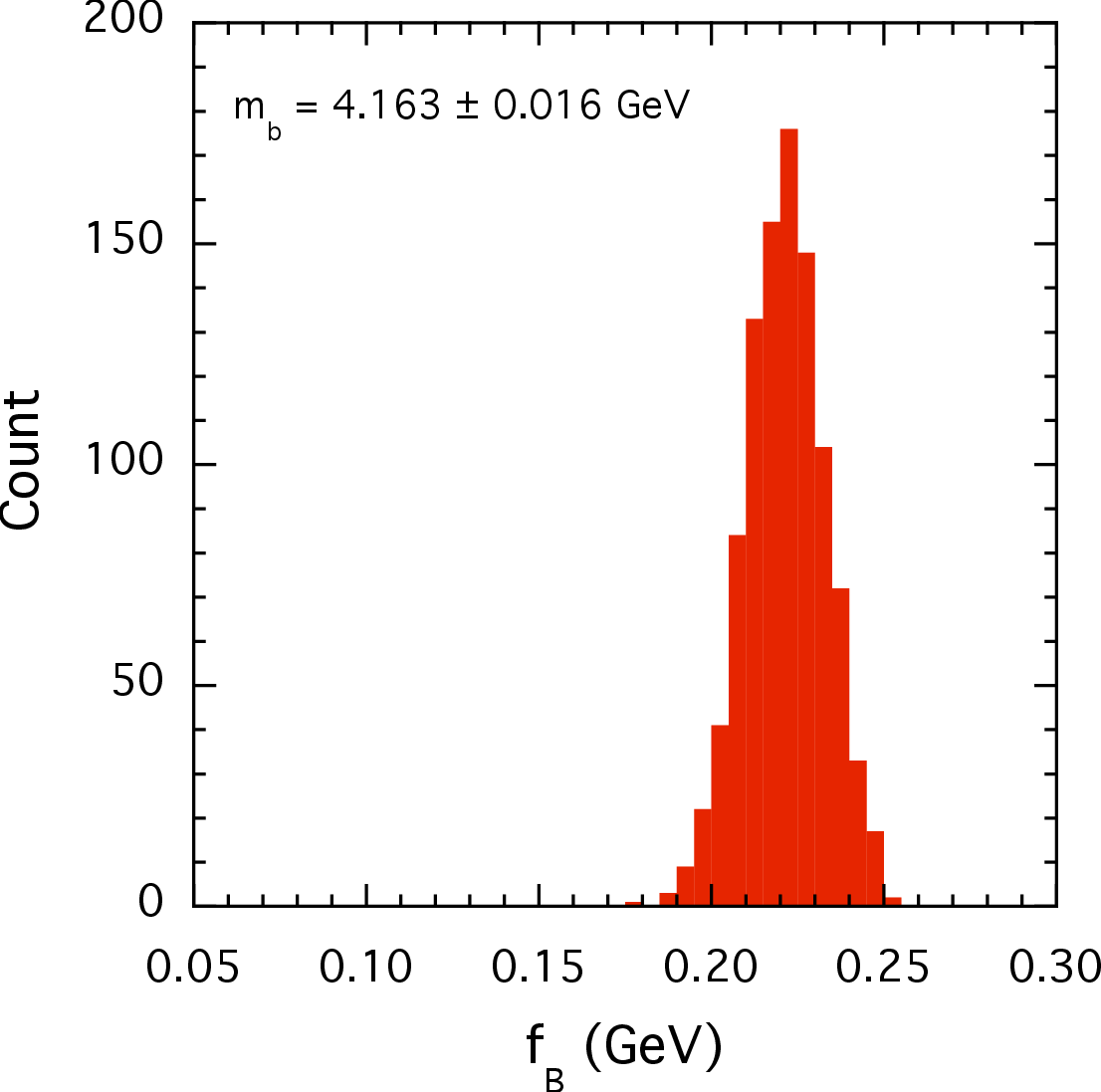}}\hspace{3ex}
\subfloat[\centering]{\includegraphics[width=7.5cm]{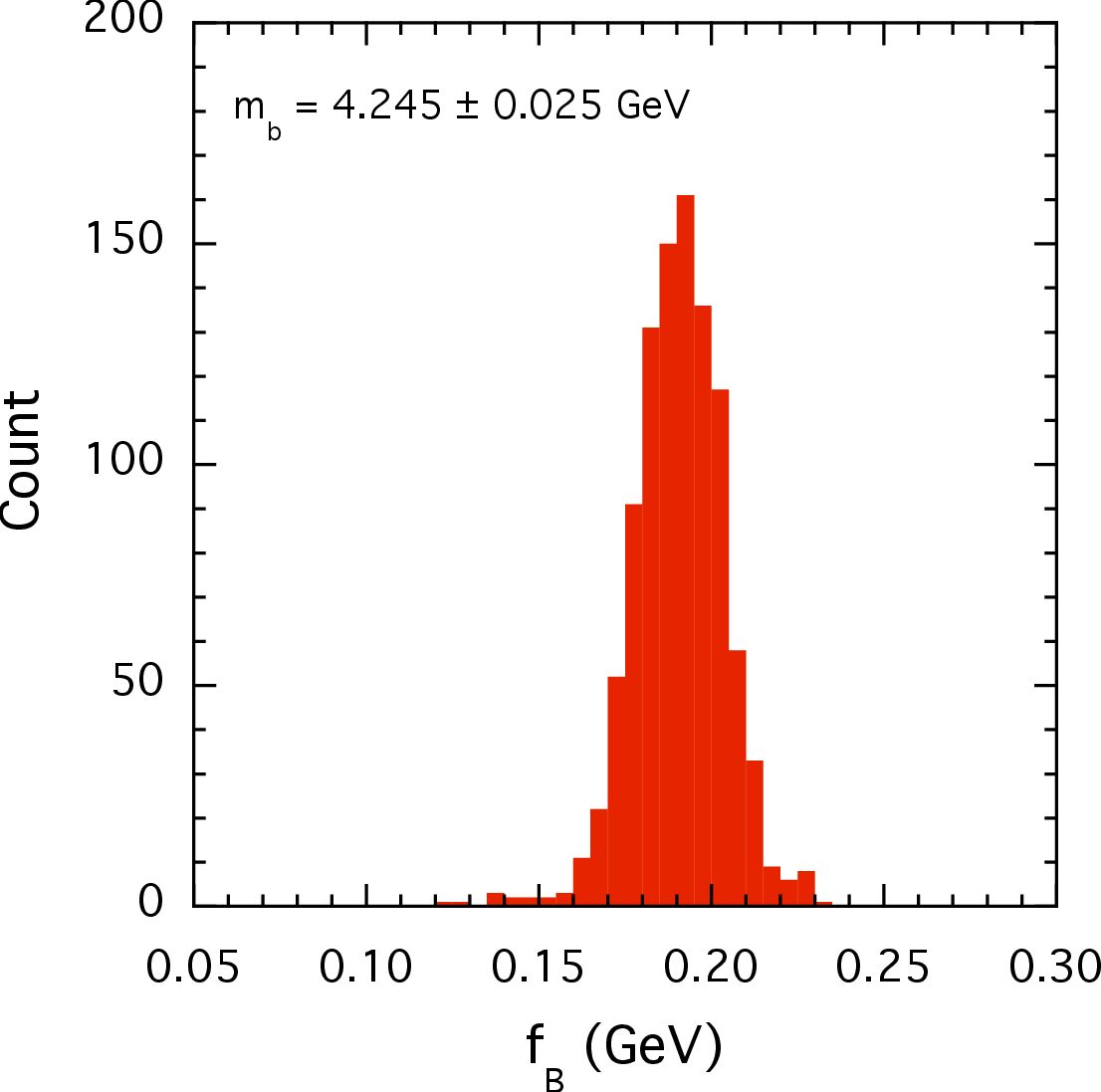}}
\end{adjustwidth}
\caption{\label{Plot:fB_bootstrap}Distribution of $f_B$ for two ranges of $m_b$: the range (\ref{Eq:mc2}) ({\bf a}), and the range specified by (\ref{mb})~({\bf b}).}
\end{figure}

\begin{figure}[!ht]
\begin{tabular}{c}
\includegraphics[width=7.5cm]{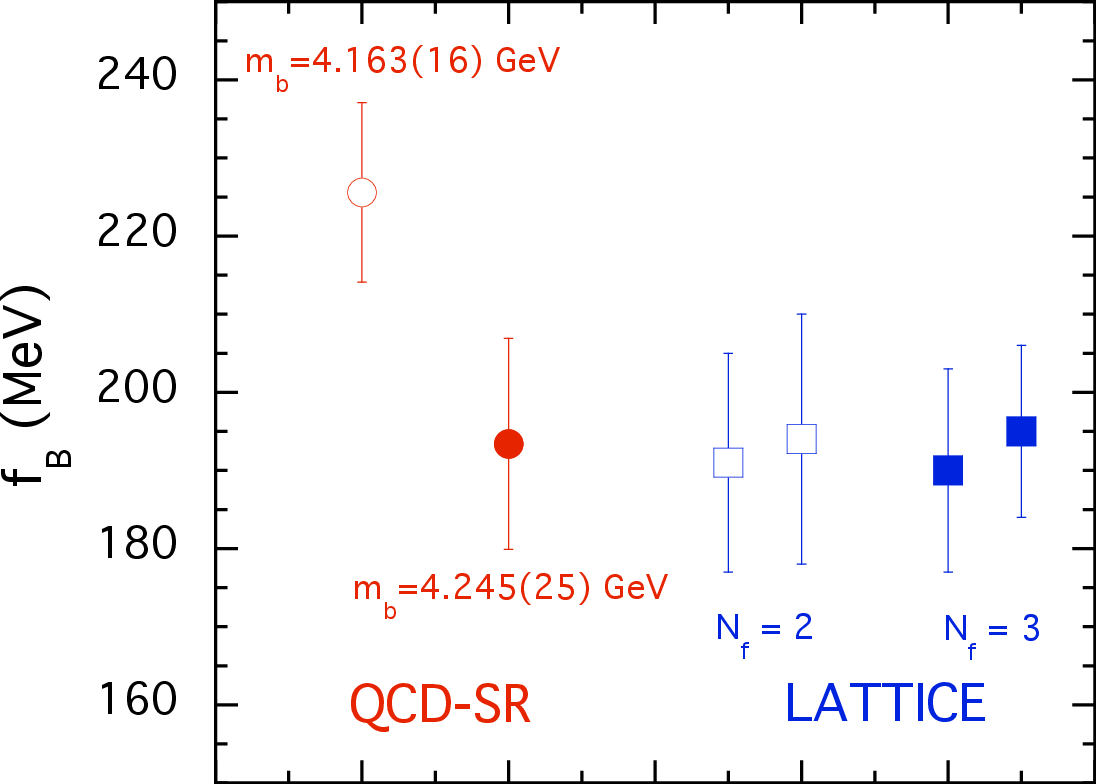}
\end{tabular}
\caption{\label{Plot:fB_summary}Our estimates for $f_B$, with $m_b$ in the ranges (\ref{Eq:mc2}) and (\ref{mb}), vs.\ recent
results from lattice QCD for $N_f=2$ \cite{ETMC2,ETMC3}~and $N_f=3$ \cite{HPQCD2,FNAL+MILC2}.}
\end{figure}

Adopting the precise range $m_b=(4.163\pm 0.016)\;\mbox{GeV}$ from \cite{mb} leads to a rather accurate estimate: $f_{B} = (225.6 \pm 11.3_{\rm (OPE)} \pm 2.2_{\rm (syst)})\; {\rm MeV}$. However, we observe (see Figure~\ref{Plot:fB_summary}) some tension between this value and recent lattice calculations of $f_B$, which yield, on average, $f_B{\rm (lattice)}=(193\pm 13)\;\mbox{MeV}$. Requiring the sum-rule~estimate~to match the lattice average leads to a rather accurate determination of $m_b$:
\begin{eqnarray}
\label{mb} {\overline m}_b({\overline m_b}) = (4.245\pm 0.025)\;
{\rm GeV}.
\end{eqnarray}
This result, however, differs considerably from the range found in \cite{mb} as well as from the recent finding ${\overline m}_b({\overline m_b}) = 4.164 \pm 0.023\; {\rm GeV}$ \cite{mb_HPQCD}, obtained from a (perturbative) QCD analysis similar to the one used in \cite{mb} but applied to the moments of heavy-quark current--current correlators calculated in lattice QCD with $N_f = 3$. The value (\ref{mb}) is in good agreement with the lattice determinations ${\overline m}_b({\overline m_b}) = 4.26 \pm 0.03_{\rm stat} \pm 0.09_{\rm syst}\; {\rm GeV}$ \cite{mb_Gimenez} and ${\overline m}_b({\overline m_b}) = 4.25 \pm 0.02_{\rm stat} \pm 0.11_{\rm syst}\; {\rm GeV}$ \cite{mb_UKQCD}, as well as with the recent preliminary result of the Alpha Collaboration \cite{garron}, all of them obtained using HQET on the lattice with $N_f=2$.

The B-meson decay constant and its uncertainties related to the $b$-quark mass (\ref{mb}) are
\begin{eqnarray}
 \label{fB}
 f_{B} = (193.4 \pm 12.3_{\rm (OPE)} \pm 4.3_{\rm (syst)})\; {\rm MeV}.
\end{eqnarray}
Finally, let us mention that, for the mass range (\ref{mb}), a constant effective threshold yields $f_{B}{(n=0)} = (184 \pm 13_{\rm
(OPE)})\; {\rm MeV}$.

\begin{figure}[H]
\begin{adjustwidth}{-\extralength}{0cm}
\centering
\subfloat[\centering]{\includegraphics[width=8.6cm]{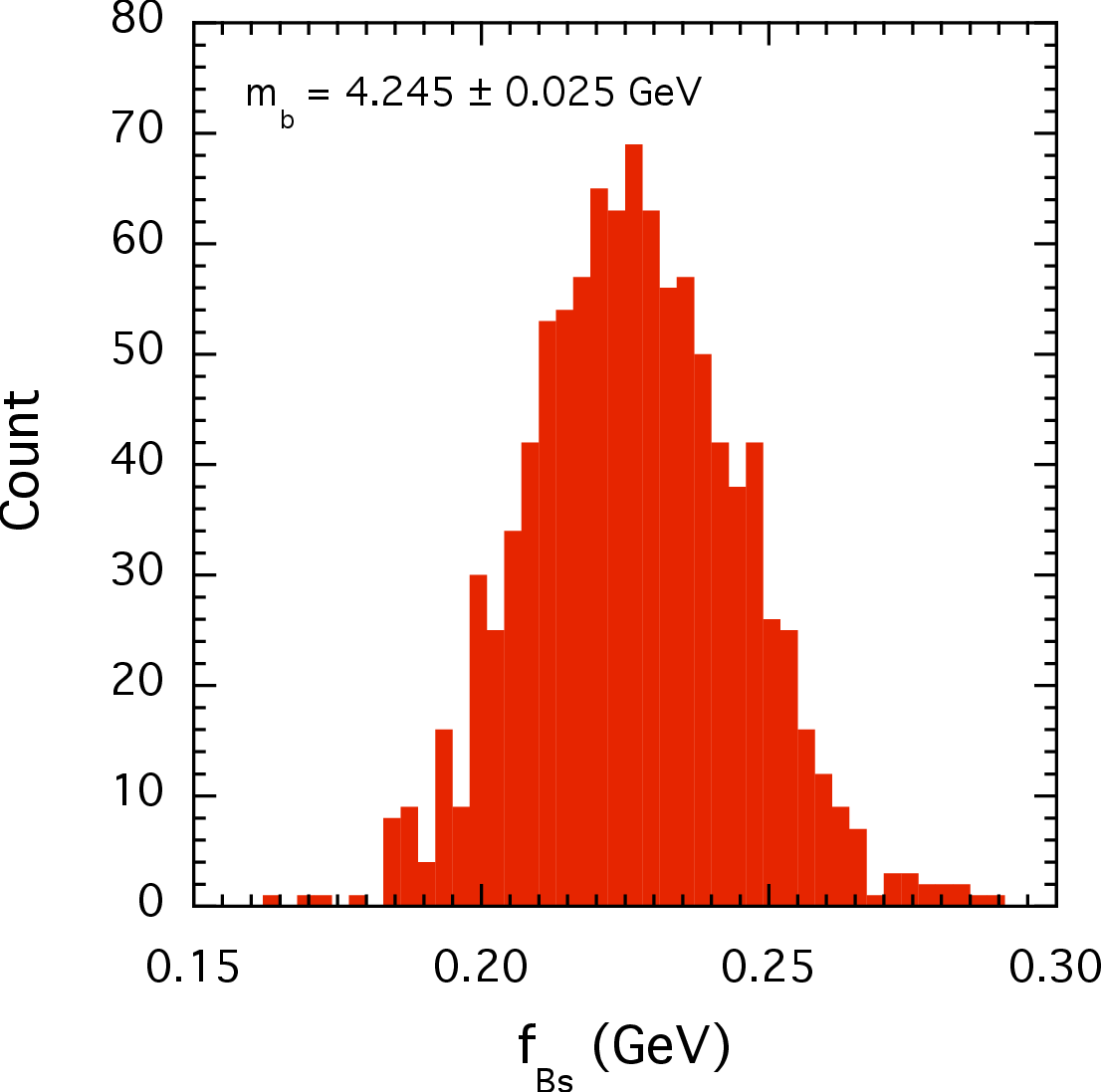}}\hspace{4ex}
\subfloat[\centering]{\includegraphics[width=8.6cm]{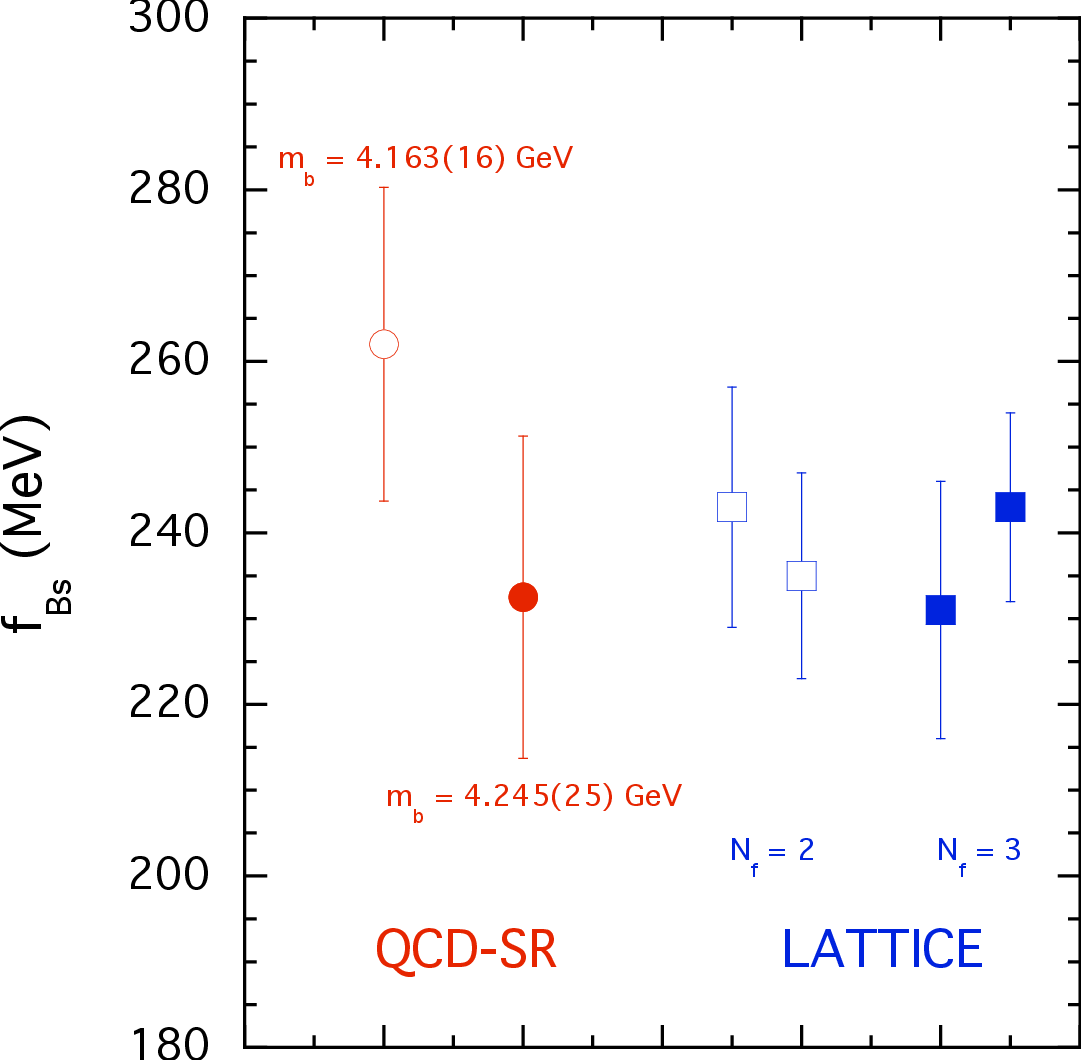}}
\end{adjustwidth}
\caption{\label{Plot:fBs_bootstrap}({\bf a}) Distribution of $f_{B_s}$ for $m_b=(4.245\pm 0.025)\;\mbox{GeV}$ [see (\ref{mb})]. ({\bf b}) Our results, corresponding to the $m_b$-ranges (\ref{Eq:mc2}) and (\ref{mb}), vs.\ lattice-QCD results for $N_f=2$ \cite{ETMC2,ETMC3} and $N_f=3$ \cite{HPQCD2,FNAL+MILC2}.}
\end{figure}

A bootstrap analysis of $f_{B_s}$ combining all OPE uncertainties, for $m_b=(4.163\pm 0.016)\;\mbox{GeV}$ \cite{mb}~gives
$f_{B_s} = (262.0 \pm 18.1_{\rm (OPE)} \pm 2.9_{\rm (syst)})\;{\rm MeV}$, while for $m_b=(4.245\pm 0.025)\;\mbox{GeV}$, it leads to
\begin{eqnarray}
\label{fBs} f_{B_s} = (232.5 \pm 18.6_{\rm (OPE)} \pm 2.4_{\rm
(syst)})\; {\rm MeV}.
\end{eqnarray}
Figure~\ref{Plot:fBs_bootstrap}({\bf b}) compares our results with recent lattice determinations.

For the ratio of the decay constants of beauty mesons, we find
\begin{eqnarray}
\label{ratioB}
f_{B_s}/f_B = 1.203\pm 0.020_{(\rm OPE)}\pm 0.007_{(\rm syst)},
\end{eqnarray}
which has to be compared with the lattice results $f_{B_s}/f_B = 1.27\pm 0.05 $ at $N_f=2$ \cite{ETMC3} and $f_{B_s}/f_B = 1.226\pm 0.026$~\cite{HPQCD2} and $f_{B_s}/f_B = 1.245\pm 0.043$ \cite{FNAL+MILC2} at $N_f=3$. Similar to the charmed ratio
(\ref{ratioD}), the error in (\ref{ratioB}) comes mainly from~the uncertainty in the ratio of quark condensates: $\langle \bar s s\rangle/\langle \bar q q\rangle=0.8\pm 0.3$.

The double ratio of the decay constants --- the Grinstein ratio $R_1$ \cite{grinstein} --- is practically free from OPE uncertainties. We obtain the particularly accurate value \begin{eqnarray}
\label{doubleratio}
\frac{f_{B_s}/f_B}{f_{D_s}/f_D} -1 = 0.013\pm 0.011_{(\rm syst)},
\end{eqnarray}
which is consistent with the lattice determination $(f_{B_s}/f_B)/(f_{D_s}/f_D) = 0.018\pm 0.006\pm 0.010$ \cite{double_lat}.

\subsection{Vacuum correlator of vector currents and sum rule for $f_V$}
The decay constants of ground-state vector mesons may be extracted by analyzing the two-point correlation function
\begin{eqnarray}
 \label{PiV}
 i\int d^4x\,e^{ipx}
\langle0|T\!\left(j_\mu(x)j^\dagger_\nu(0)\right)|0\rangle=
\left(-g_{\mu\nu}+\frac{p_\mu p_\nu}{p^2}\right)\Pi(p^2)
+\frac{p_\mu p_\nu}{p^2}\Pi_L(p^2)
\end{eqnarray}
of the heavy--light vector currents for a heavy quark $Q$ of mass $m_Q$ and a light quark $q$ of mass $m$,
\begin{eqnarray}
j_\mu(x)=\bar q(x)\gamma_\mu Q(x),
\end{eqnarray}
or, more precisely, the Borel transform $\Pi(\tau)$ of its transverse structure $\Pi(p^2)$ to the Borel variable $\tau$. Equating~$\Pi(\tau)$~as calculated within QCD and the expression obtained by insertion of a complete set of hadron states yields the sum~rule
\begin{eqnarray}
 \label{PiVtau}
 \Pi(\tau)&=&f^2_{V}M_V^2e^{-M_V^2\tau}
+\int\limits_{s_{\rm phys}}^{\infty}ds\,e^{-s\tau}\rho_{\rm
hadr}(s)\nonumber\\&=&\int\limits^\infty_{(m_Q+m)^2}ds\,e^{-s\tau}\rho_{\rm
pert}(s,\mu)+\Pi_{\rm power}(\tau,\mu).
\end{eqnarray}
Here, $M_V$ labels the mass, $f_V$ the decay constant, and $\varepsilon_\mu(p)$ the polarization vector of the vector meson $V$ under~study:
\begin{eqnarray}
 \label{fV}
 \langle0|\bar q\gamma_\mu Q|V(p)\rangle
=f_VM_{V}\varepsilon_\mu(p).
\end{eqnarray}
For the correlator (\ref{PiV}), $s_{\rm phys}=(M_{P}+M_\pi)^2$ is the physical continuum threshold, wherein $M_{P}$ denotes the mass of~the lightest pseudoscalar meson containing $Q$.

The explicit expressions for the perturbative spectral densities and power corrections used in our analysis are given in \cite{LMS14a,LMS14b} based on \cite{chetyrkin,rubinstein,jamin,kh}. Due to the truncation of the perturbative series, one gets an explicit (unphysical) dependence of~the dual correlator and of the extracted decay constant on the scale $\mu$. In principle, any scale should be equivalently~good. In practice, however, the distinctness of the hierarchy of the perturbative contributions to the dual correlator depends on the precise choice of the scale. This opens a possibility of choosing the scale $\mu$ such that the hierarchy of the perturbative expansion is improved.

Invoking the quark--hadron duality concept and introducing the effective continuum threshold, we arrive at the following expression:
\begin{eqnarray}
 \label{srVV}
 f_V^2 M_V^2 e^{-M_V^2\tau}= \int\limits^{s_{\rm
eff}(\tau)}_{(m_Q+m)^2} ds\, e^{-s\tau}\rho_{\rm pert}(s,\mu) +
\Pi_{\rm power}(\tau,\mu) \equiv \Pi_{\rm dual}(\tau,s_{\rm eff}(\tau)).
\end{eqnarray}
We refer to the r.h.s.\ of this relation as the {\it dual correlator\/}, and to the masses and decay constants extracted from this expression as the corresponding \emph{dual\/} quantities. In addition to $\rho_{\rm pert}(s,\mu)$ and $\Pi_{\rm power}(\tau,\mu)$, similar to $f_P$, the extraction~of $f_V$ requires, as further input, a criterion that fixes the functional behaviour of the effective continuum threshold~$s_{\rm eff}(\tau)$.

We make use of the same criterion as in the case of the extraction of $f_P$. We shall see that QCD sum rules armed with this criterion allow a very satisfactory extraction of the vector-meson decay constants, with an accuracy that is certainly competitive to that found within the framework of lattice QCD.

\subsection{Decay constants of the $D^*$ and $D^*_s$ mesons}
\begin{figure}[htb]
\begin{adjustwidth}{-\extralength}{0cm}
\centering
\subfloat[\centering]{\includegraphics[width=6.16cm]{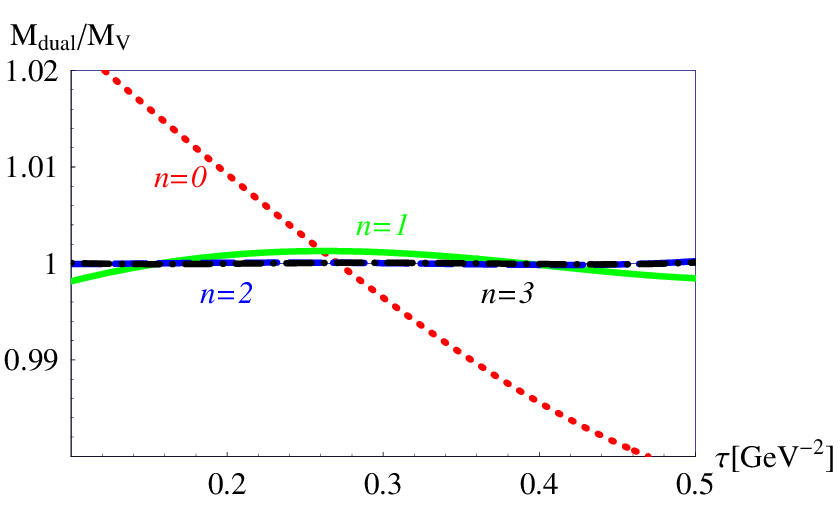}}
\subfloat[\centering]{\includegraphics[width=6.16cm]{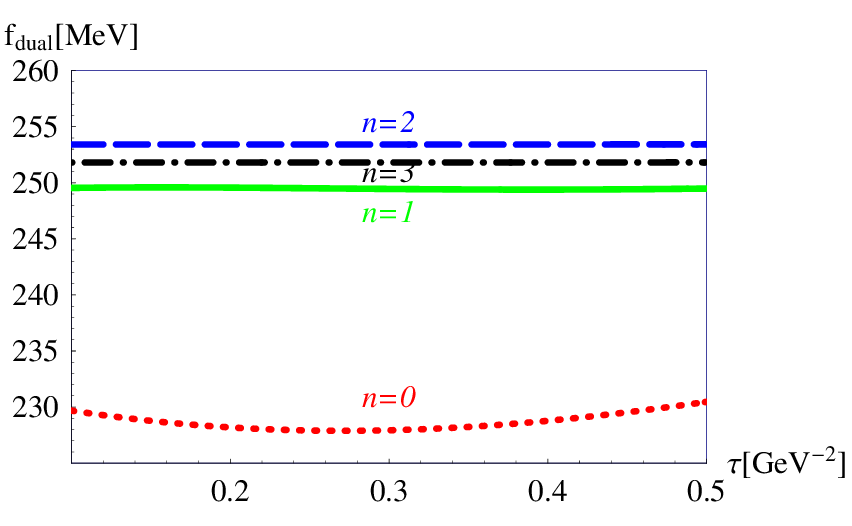}}
\subfloat[\centering]{\includegraphics[width=6.16cm]{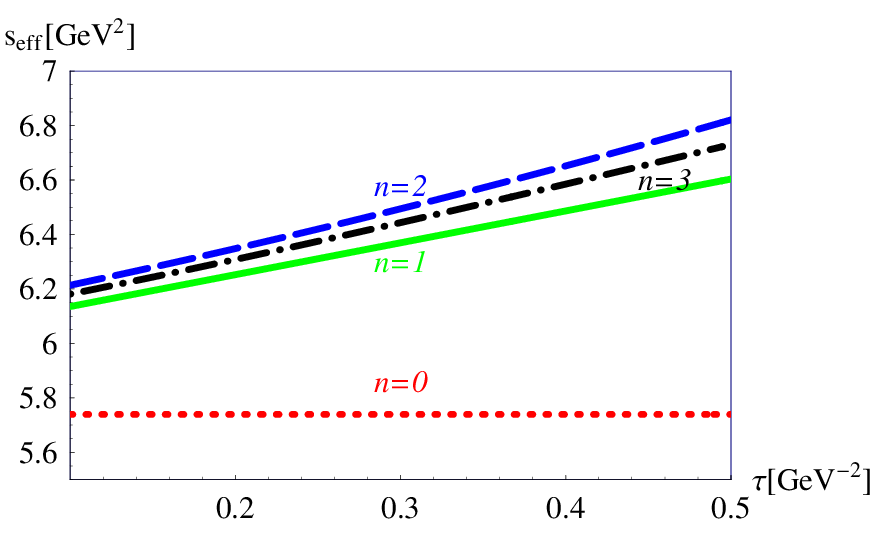}}
\end{adjustwidth}
\caption{\label{Plot:fDV}Dependence on the Borel parameter $\tau$ of the dual mass ({\bf a}) and the dual decay constant ({\bf b}) of the $D^*$ meson, obtained~by employing different Ans\"atze (\ref{zeff}) for the effective continuum threshold $s_{\rm eff}(\tau)$ and fixing all thresholds according to (\ref{chisq});~the results are presented for central values of all OPE parameters and for $\mu=1.84$ GeV. ({\bf c}) Our $\tau$-dependent effective thresholds obtained by the fitting procedure as explained in the text. The integer $n=0,1,2,3$ is the degree of the polynomial in our Ansatz (\ref{zeff}) for $s_{\rm eff}(\tau)$: dotted lines (red) --- $n=0$; solid lines (green) --- $n=1$; dashed lines (blue) --- $n=2$; dot-dashed lines (black) --- $n=3$.}
\end{figure}

The $\tau$-window for the charmed mesons is chosen as $\tau=(0.1$--$0.5)\;\mbox{GeV}^{-2}$ \cite{LMS11a}. Figure~\ref{Plot:fDV} shows the application of our procedure for fixing the effective continuum threshold and extracting the resulting $f_{D^*}$. The extraction plots for $D_s^*$ are very similar to those of $D^*$ in Figure~(\ref{Plot:fDV}) and are not presented here. For details, we refer to \cite{LMS14a}.

As is obvious from Figure~\ref{Plot:fDV}({\bf a}), using a constant threshold leads to a contamination of the dual correlator by excited~states (at a percent level in the dual mass) while this contamination is strongly reduced for $n>0$. The results for the decay constant in Figure~\ref{Plot:fDV}({\bf b}) corresponding to $n>0$ are nicely grouped together, whereas the $n=0$ prediction lies $\approx 30$~MeV below. Interestingly, the effect visible at only a 1--2\% level in the dual mass in Figure~\ref{Plot:fDV}({\bf a}) manifests itself at a 10\%~level in the decay constant in Figure~\ref{Plot:fD}({\bf b}). Consequently, the results obtained for $n>0$, less contaminated by excited states, constitute a significant improvement with respect to the results obtained for a constant threshold, i.e., $n=0$.

\begin{figure}[H]
\begin{adjustwidth}{-\extralength}{0cm}
\centering
\subfloat[\centering]{\includegraphics[width=8.4cm]{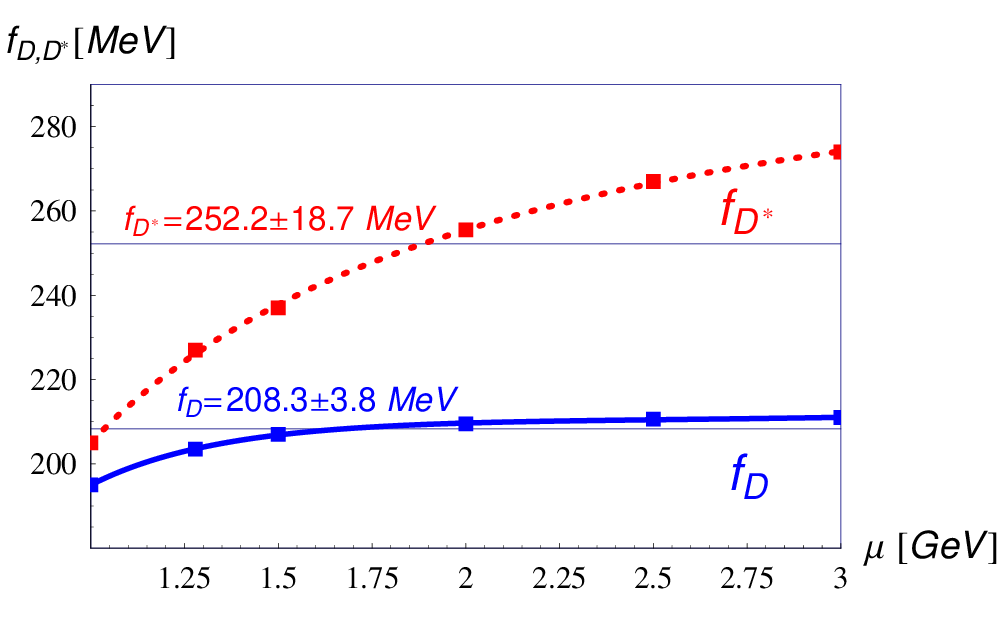}}
\subfloat[\centering]{\includegraphics[width=8.4cm]{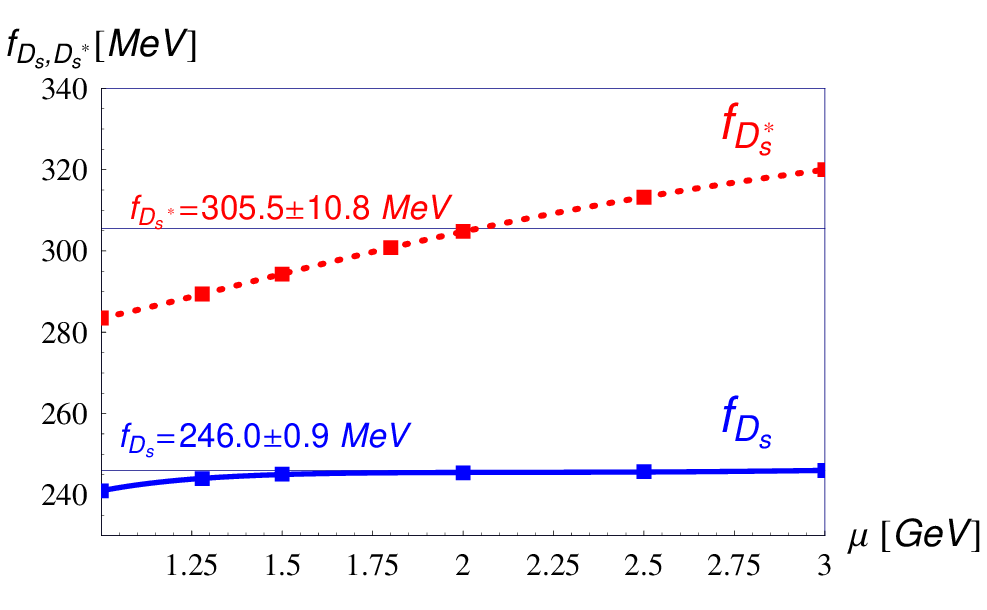}}
\end{adjustwidth}
\caption{\label{Plot:fV_vs_mu}Dependence on $\mu$ of the dual decay constants: ({\bf a}) $f^{\rm dual}_D(\mu)$ and $f^{\rm dual}_{D^*}(\mu)$, ({\bf b}) $f^{\rm dual}_{D_s}(\mu)$ and $f^{\rm dual}_{D^*_s}(\mu)$. The depicted results are obtained as follows: for a fixed value of $\mu$, central values of the OPE parameters in (\ref{Table:1}) and a Borel parameter $\tau$ within the window $0.1 <\tau\;({\rm GeV}^{-2}) <0.5$, we determine the effective thresholds by our procedure; the presented dual decay constant~then is the average of the band formed by the linear, quadratic, and cubic Ans\"atze for the effective threshold. Clearly, the effective thresholds turn out to depend on the scale $\mu$. Dotted lines (red) --- vector mesons; solid lines (blue) --- pseudoscalar mesons.}
\end{figure}

The extracted values of $f_{D^*}$ and $f_{D_s^*}$ turn out to be very sensitive to the choice of the renormalization scale $\mu$. Recall once more that this dependence is unphysical and induced by the truncation of the perturbation series. The $\mu$ dependencies of $f_{D_{(s)}^*}$ for the central values of the other OPE parameters are depicted in Figure~\ref{Plot:fV_vs_mu}.

Obviously, the $\mu$ dependence of the pseudoscalar correlator is much weaker. This effect has the following origin: both the truncated perturbative dual correlator $\Pi^{\rm dual}_{\rm pert}(s_{\rm eff},\tau,\mu)$ and the truncated $\Pi_{\rm power}(\tau,\mu)$ exhibit a rather pronounced $\mu$ dependence. For the pseudoscalar correlator, these $\mu$ dependencies to a large extent cancel each other, whereas~for~the vector correlator the cancellation does not occur.

\begin{figure}[H]
\begin{adjustwidth}{-\extralength}{0cm}
\centering
\subfloat[\centering]{\includegraphics[width=6cm]{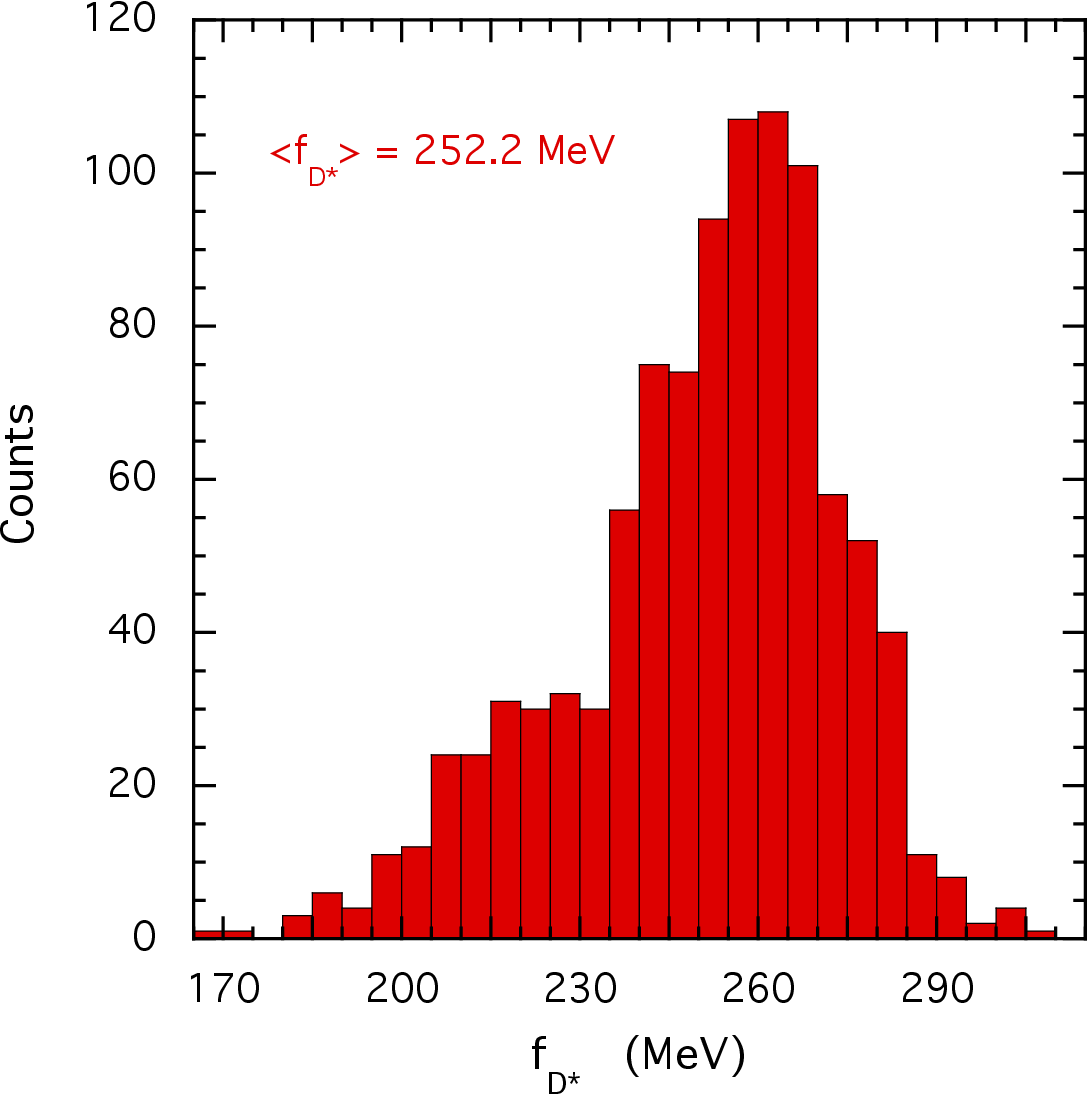}}\hspace{4ex}
\subfloat[\centering]{\includegraphics[width=6cm]{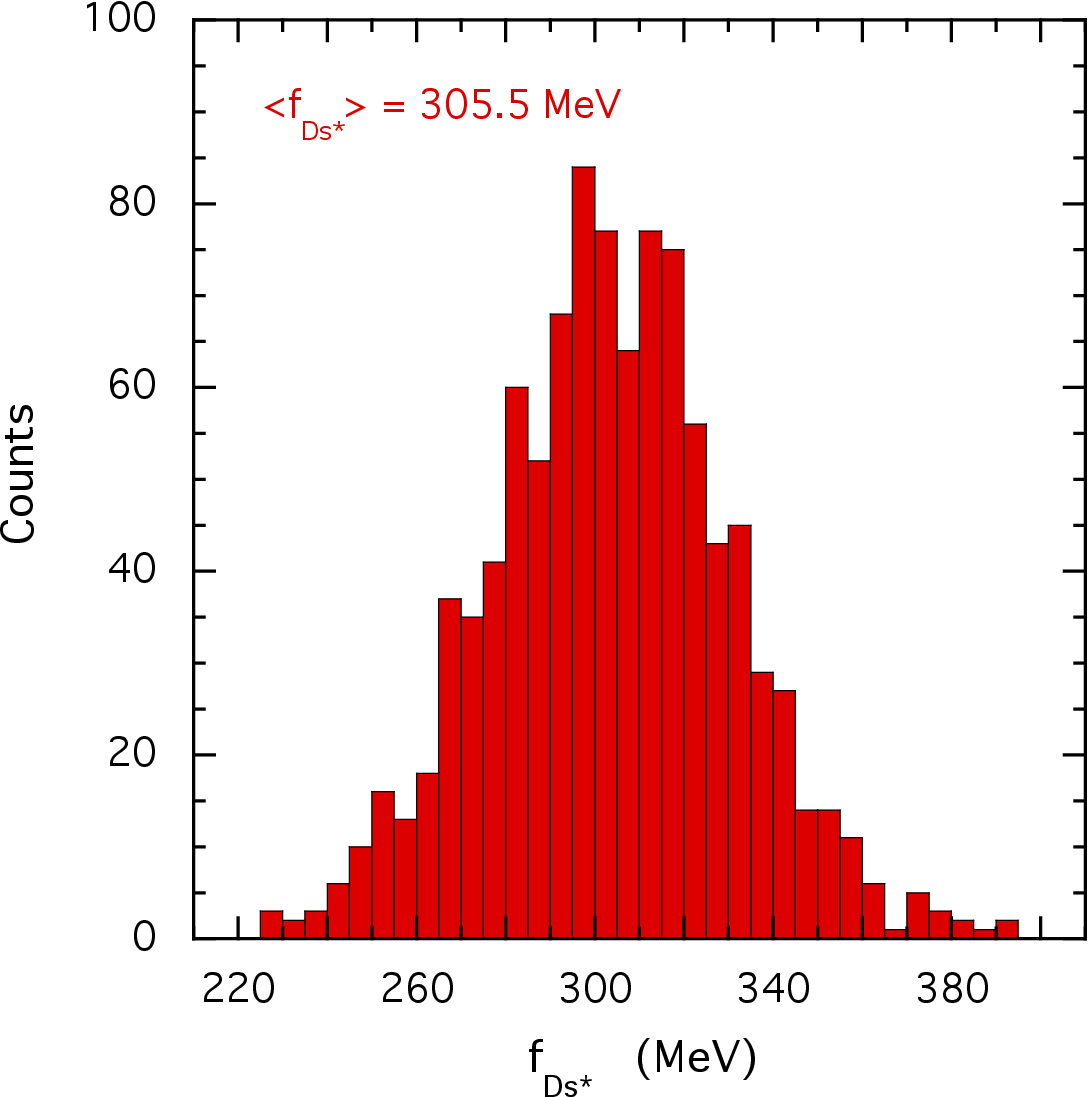}}
\end{adjustwidth}
\caption{\label{Plot:bootstrapD} Distribution of the decay constants $f_{D^*}$ ({\bf a}) and $f_{D_s^*}$ ({\bf b}) obtained by 1000 bootstrap events.}
\end{figure}

Assuming Gaussian distributions for all the OPE parameters collected in (\ref{Table:1}) and a flat $\mu$ distribution in the range $1 < \mu\;(\rm GeV) <3$, we obtain the distribution of $f_{D^*}$ depicted in Figure~\ref{Plot:bootstrapD}. The $f_{D^*}$ distribution is clearly not Gaussian, which is due to the nonlinear $\mu$ dependence of $f_{D^*}$ shown in
Figure~\ref{Plot:fV_vs_mu}. For the average and the standard deviation of~the $D^*$-meson decay constant we obtain
\begin{eqnarray}
\label{fDv_constant}
f_{D^*} = \left(252.2\pm 22.3_{\rm (OPE)}\pm 4_{\rm (syst)}\right) \mbox{MeV}.
\end{eqnarray}
The OPE uncertainty is composed as follows: 18.7 MeV are due to the variation of the scale $\mu$, 10 MeV arise from the error in $m_c\equiv {\overline m}_c({\overline m_c})$, 2 MeV from $\alpha_{\rm s}(M_Z)$, 6 MeV from the quark condensate, and 3 MeV from the gluon~condensate. Higher condensates contribute less than 1 MeV to this error. Noteworthy, allowing the effective threshold to depend on $\tau$ brings the QCD sum-rule results into reasonable agreement with the recent lattice finding $f_{D^*}=(278\pm13\pm10)\;\mbox{MeV}$~\cite{lattice}.

Combining our above results with those for $f_D$ from our analysis \cite{LMS11a}, we obtain
\begin{eqnarray}
\label{fDvs/fDs}
f_{D^*}/f_D = 1.221\pm 0.080_{\rm (OPE)}\pm 0.008_{\rm (syst)}.
\end{eqnarray}
The OPE uncertainty of this ratio is fully dominated by the impact of the $\mu$ dependence.

For $f_{D_s^*}$, we obtain
\begin{eqnarray}
\label{fDvs_constant}
f_{D^*_s} = \left(305.5\pm 26.8_{\rm(OPE)}\pm 5_{\rm (syst)}\right) \mbox{MeV}.
\end{eqnarray}
The composition of the OPE error reads: 10.8 MeV are due to the variation of the scale $\mu$, 19.5 MeV are caused by the error of strange-quark condensate, 12.5 MeV by the error of $\overline{m}_c(\overline{m}_c)$, 6.4 MeV by the gluon condensate, 1.7 MeV by the strange-quark mass, and 1.4 MeV by $\alpha_{\rm s}(M_Z)$. Higher condensates contribute 2 MeV to this uncertainty. Our result (\ref{fDv_constant}) is in good agreement with $f_{D_s^*} =(311\pm 9)$ MeV from lattice QCD \cite{lattice}.

Making use of our result for $f_{D_s}$, we obtain, for the ratio of the vector and the pseudoscalar decay constants,
\begin{eqnarray}
\label{fDv/fD}
f_{D_s^*}/f_{D_s} = 1.241\pm 0.057_{\rm (OPE)}\pm 0.007_{\rm (syst)}.
\end{eqnarray}
The OPE uncertainty in this ratio is dominated by the errors arising from the $\mu$ dependence (0.043) and the gluon condensate (0.026).

Finally, for the ratio of the $D_s^*$ and $D^*$ decay constants, we get
\begin{eqnarray}
\label{ratioDv}
f_{D^*_s}/f_{D^*} = 1.211\pm 0.061_{(\rm OPE)}\pm 0.007_{(\rm syst)}.
\end{eqnarray}
The error here arises mainly from the errors in the strange-quark mass and the condensates ratio $\langle \bar s s\rangle/\langle \bar q q\rangle=0.8\pm 0.3$. The value (\ref{ratioDv}) is slightly larger than but not in disagreement with the lattice result $f_{D^*_s}/f_{D^*} = 1.16\pm 0.02\pm 0.06$~\cite{lattice}.

\subsection{Decay constants of the $B^*$ and $B_s^*$ mesons}
The extraction of the decay constants of $B^*$ and $B_s^*$ mesons has some specific features compared to other examples discussed above.

{\it Choice of renormalization scale}: In principle, the decay constant should be independent of the scale $\mu$ at which the correlation function is evaluated. In practice, however, due to the truncations of the perturbative expansion and the series of power corrections, and~the necessity to isolate the ground-state contribution from the hadron continuum states, a reliable extraction of the~decay constant may be performed in only a limited range of the scale $\mu$. For the vector beauty meson, the suitable range of $\mu$ is found to be $\mu=3$--5 GeV: For $\mu\le3$ GeV, the perturbative expansion for the vector correlator does not exhibit a satisfactory perturbative convergence and therefore gives no reason to believe that the unknown higher-order radiative corrections both in the perturbative part of the correlation function and in the radiative corrections to the condensates are negligible. At higher scales $\mu\ge5$ GeV, the $B^*$ mass cannot be reproduced with the required accuracy, signalling that there the contamination of the excited states cannot be cleaned out.

{\it Choice of Borel-parameter window}: We require that the $B^*$--$B$ mass splitting and the masses of $B^*$ and $B$ mesons are reproduced, separately, with an accuracy not worse than 5 MeV for any $\tau$ value within the selected ranges. As follows from the properties of the~dual correlators, this requirement provides two constraints on the choice of the $\tau$ window for $B^*$:\begin{enumerate}\item The $\tau$ window for $B^*$ should be chosen at lower values of $\tau$ compared to the $B$-meson case.\item The precise choice of the $\tau$-window for $B^*$ should correlate with the scale $\mu$ at which the correlator is evaluated.\end{enumerate}To satisfy the above criteria for $B^*$, we set the lower boundary at $\tau_{\rm min}\;({\rm GeV}^{-2})=0.01$ and choose a $\mu$-dependent~upper boundary of the form $\tau_{\rm max}\;({\rm GeV}^{-2})=0.31-0.05\,\mu\;({\rm GeV})$, which choice enables us to extract $f_{B^*}$ with a systematic uncertainty not worse than 5 MeV and strongly diminishes the unphysical scale dependence of the decay constant~$f_{B^*}$.

\begin{figure}[H]
\begin{adjustwidth}{-\extralength}{0cm}
\centering
\subfloat[\centering]{\includegraphics[width=6.16cm]{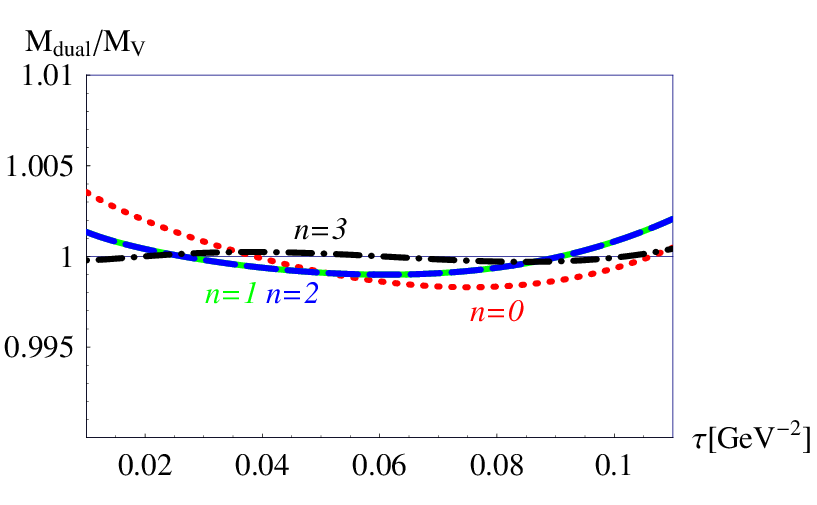}}
\subfloat[\centering]{\includegraphics[width=6.16cm]{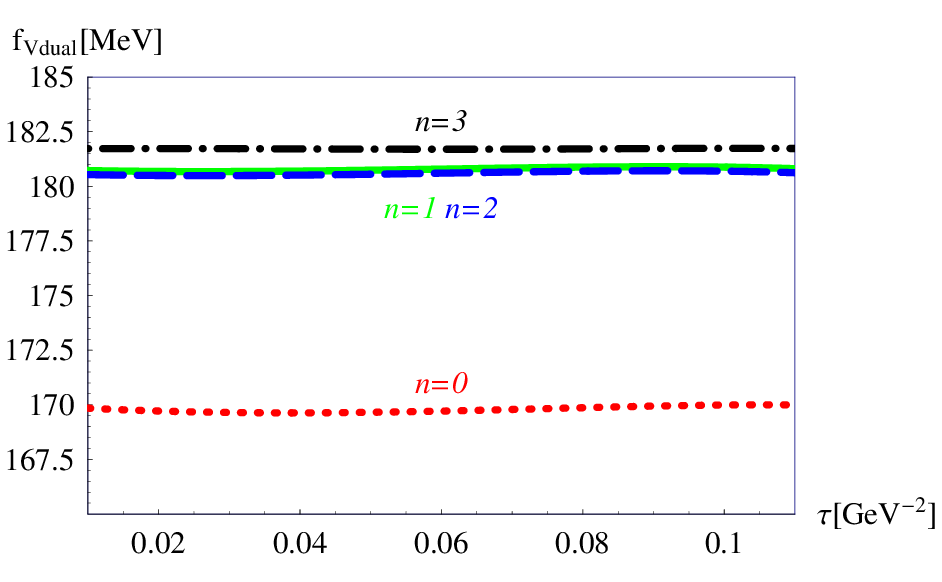}}
\subfloat[\centering]{\includegraphics[width=6.14cm]{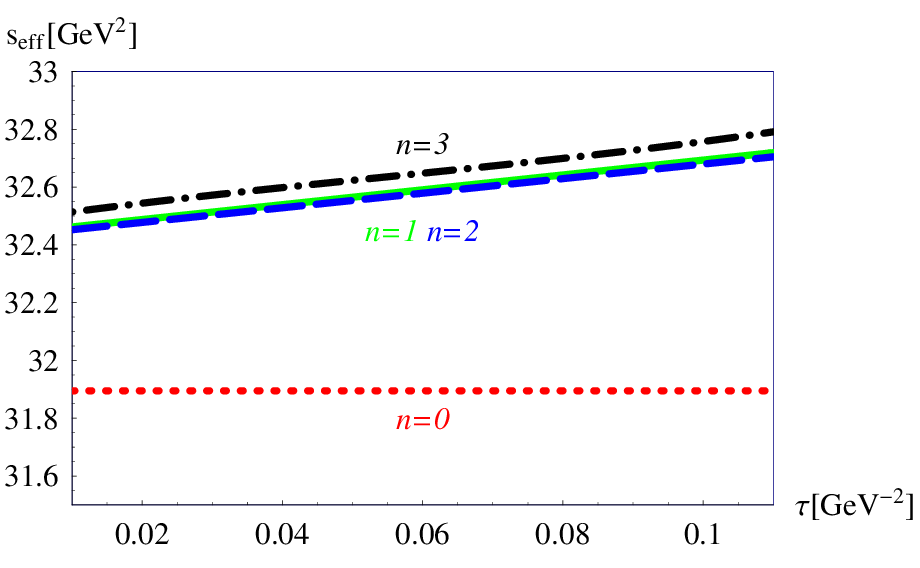}}
\end{adjustwidth}
\caption{\label{Plot:fBv} Dependence on the Borel parameter $\tau$ of the dual mass ({\bf a}) and the dual decay constant ({\bf b}) of the $B^*$ meson, obtained~by adopting different Ans\"atze (\ref{zeff}) for the effective threshold $s_{\rm eff}(\tau)$ and fixing these thresholds by minimizing (\ref{chisq}); the results are presented for the central values of all OPE parameters. ({\bf c}) The $\tau$-dependent effective thresholds as obtained by our algorithm. The integer $n=0,1,2,3$ is the degree of the polynomial in our Ansatz (\ref{zeff}) for $s_{\rm eff}(\tau)$: dotted lines (red)---$n=0$; solid lines (green)---$n=1$; dashed lines (blue)---$n=2$; dot-dashed lines (black)---$n=3$.}
\end{figure}

Figure~\ref{Plot:fBv} shows the application of our procedure for fixing the effective threshold and extracting the resulting
$f_{B^*}$. The corresponding plots for $f_{B_s^*}$ are qualitatively very similar and can be found in \cite{LMS14b}.

As evident from Figure~\ref{Plot:fBv}({\bf a}), using a constant threshold leads to a contamination of the dual correlator by excited~states (beyond the acceptable level), while this contamination is strongly reduced for $n>0$: the decay-constant values in Figure~\ref{Plot:fBv}({\bf b}) resulting for $n>0$ are nicely grouped together, whereas the $n=0$ prediction emerges some 10 MeV~below.

\begin{figure}[H]
\begin{adjustwidth}{-\extralength}{0cm}
\centering
\subfloat[\centering]{\includegraphics[width=8.7cm]{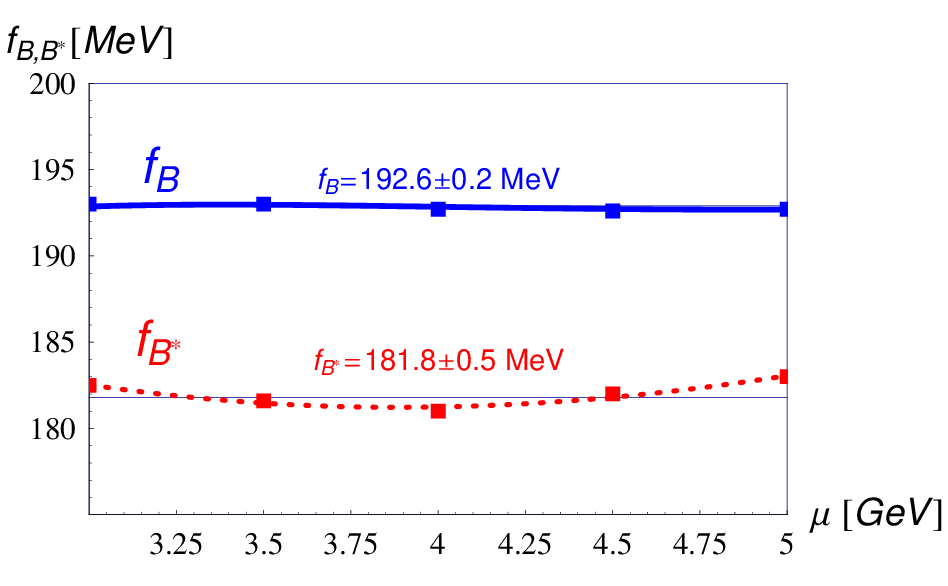}}
\subfloat[\centering]{\includegraphics[width=8.7cm]{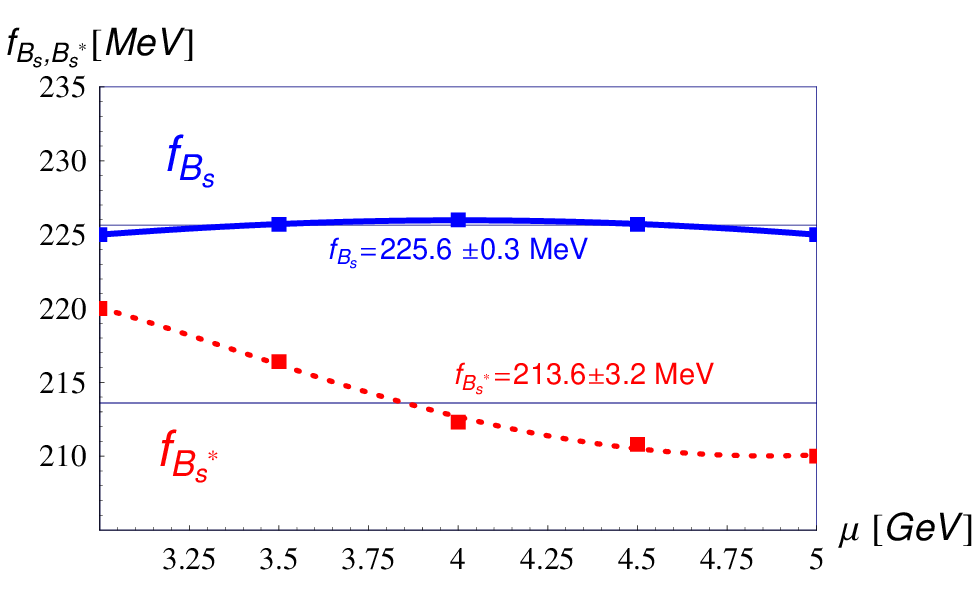}}
\end{adjustwidth}
\caption{\label{Plot:fBV_vs_mu}
Renormalization-scale dependence of the predicted decay constants: ({\bf a}) $f^{\rm dual}_B(\mu)$ and $f^{\rm dual}_{B^*}(\mu)$, ({\bf b}) $f^{\rm dual}_{B_s}(\mu)$ and $f^{\rm dual}_{B^*_s}(\mu)$. For each decay constant, we depict the $\mu$-related uncertainty, i.e., the standard deviation calculated assuming a flat $\mu$ distribution in the range $\mu=3$--5 GeV. Dotted lines (red)---vector beauty mesons; full lines (blue)---pseudoscalar beauty mesons.}
\end{figure}

A particularly convincing feature of the presented extraction procedure is the insensitivity of the extracted value~of $f_{B^*}$ (as well as that of $f_B$ ) to scale variations in the interval $\mu=3$--5 GeV (Figure~\ref{Plot:fBV_vs_mu}), achieved by demanding an accurate reproduction of the $B^*$ mass in the full $\tau$ window, which requires a specific choice of the $\tau$ window correlated with the scale $\mu$ at which the correlator is evaluated. Such choice of the $\tau$ window allows us to keep the systematic uncertainty, estimated by the half width of the band encompassing the results for the linear, quadratic, and cubic thresholds, at a level below 4 MeV in the full $\mu$ range.

\begin{figure}[ht]
\begin{tabular}{ccc}
\includegraphics[width=6.22cm]{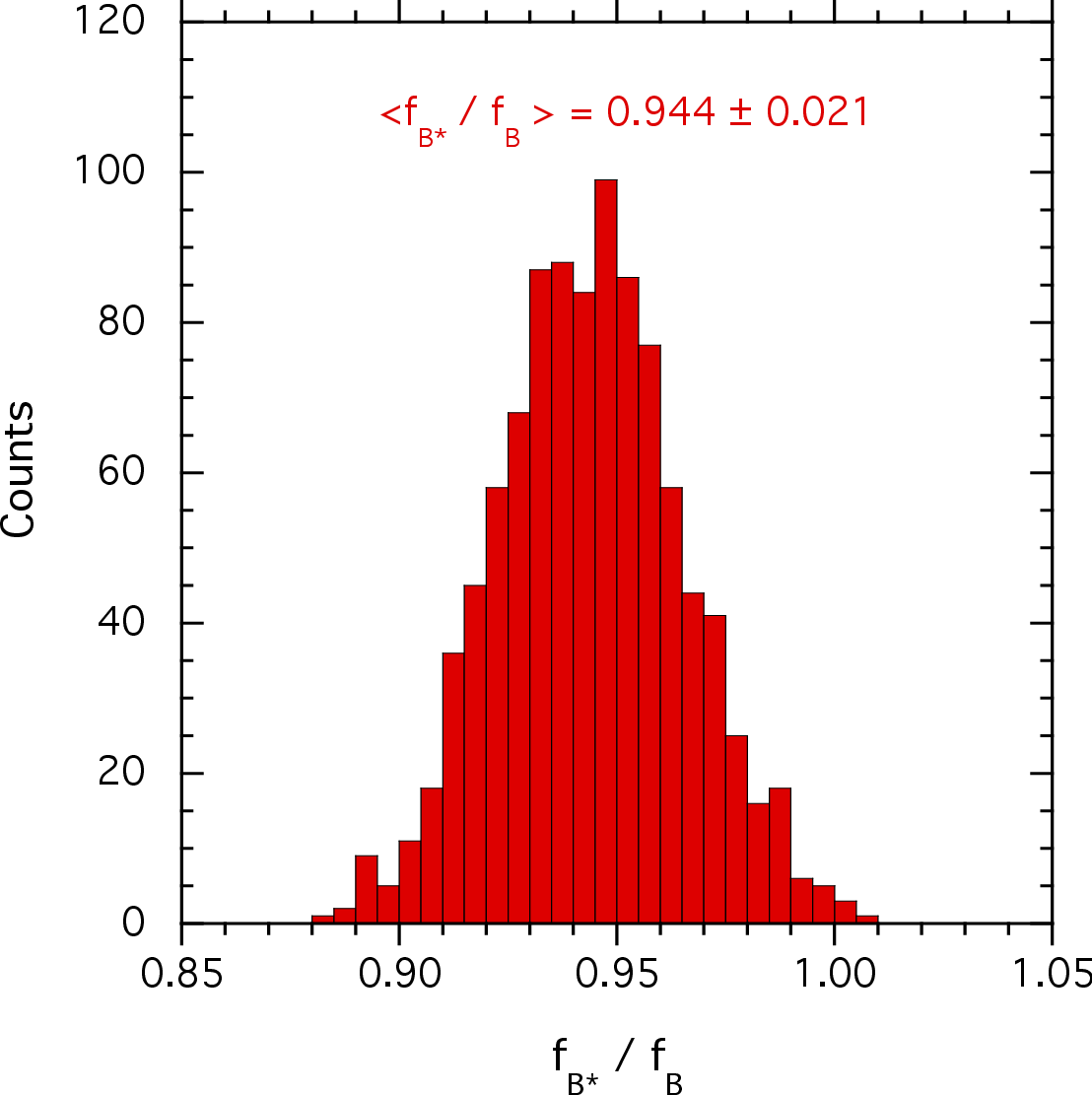}&
\includegraphics[width=6.22cm]{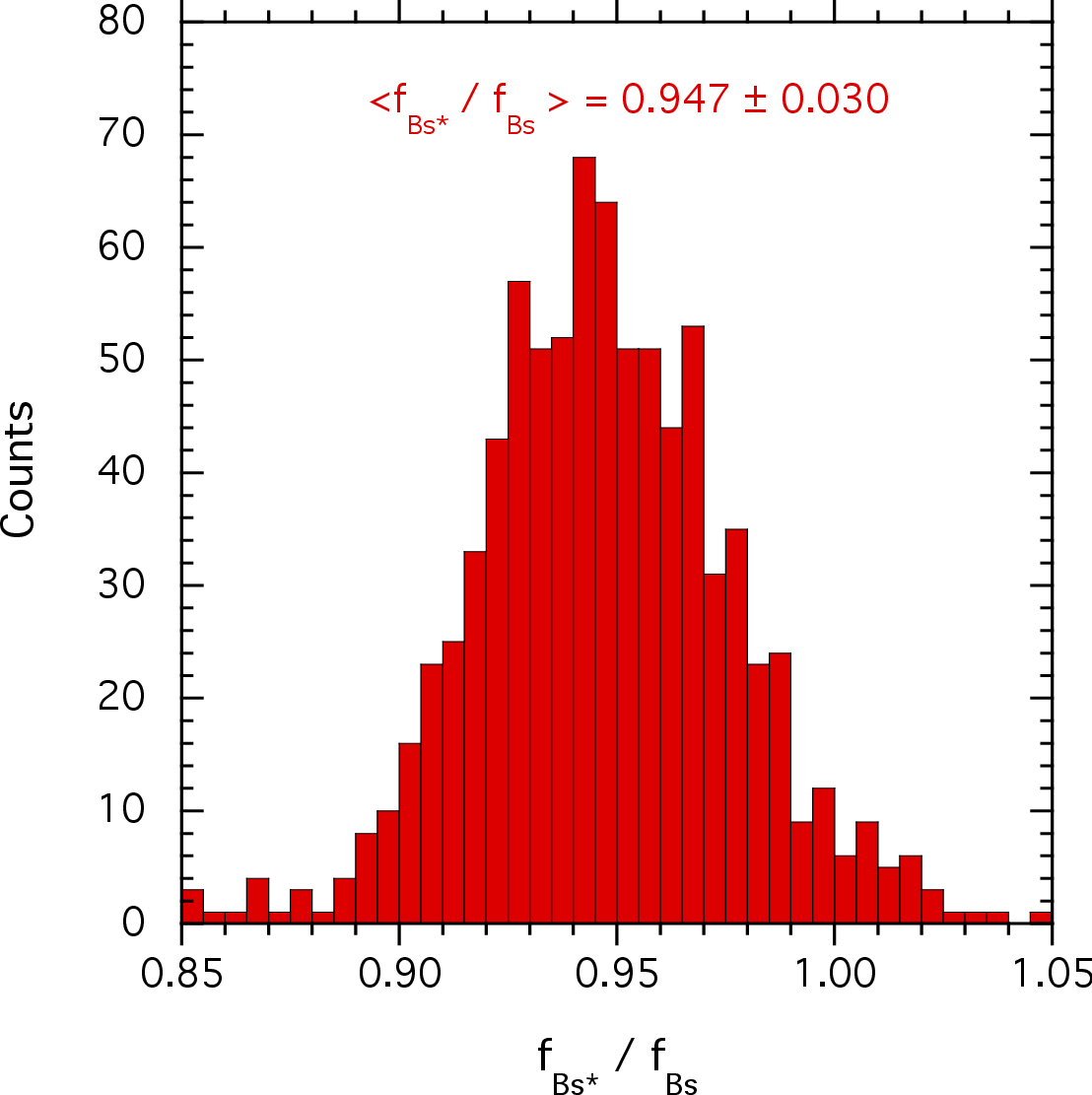}
\end{tabular}
\caption{\label{Plot:bootstrapB}Distributions of the ratios $f_{B^*}/f_B$ and $f_{B_s^*}/f_{B_s}$ of beauty-meson decay constants, obtained by generating 1000 bootstrap events. For both ratios, their final distributions possess Gaussian-like shapes, with the standard deviations quoted in the plots.}
\end{figure}

Assuming Gaussian distributions for all OPE parameters collected in (\ref{Table:1}), we get the distribution of $f_{B^*}$ depicted~in Figure~\ref{Plot:bootstrapB}. For the average and the standard deviation of the $B^*$-meson decay constant, we obtain
\begin{eqnarray}
 \label{fBv_constant}
 f_{B^*}=\left(181.8\pm13.1_{\rm OPE}\pm4_{\rm
syst}\right)\mbox{MeV}.
\end{eqnarray}
The OPE uncertainty is composed as follows: 11 MeV are due to the variation of $m_b$ and 6 MeV arise from the quark condensate. The uncertainties of all other OPE parameters contribute less than 1 MeV to the OPE uncertainty~of~$f_{B*}$.

The ratio
\begin{eqnarray}
\label{fBvs/fBs}f_{B^*}/f_B=0.944\pm0.011_{\rm OPE}\pm0.018_{\rm syst}
\end{eqnarray}
can be predicted with a rather high accuracy as the OPE uncertainties cancel to a large extent in this ratio. The main contribution to the OPE error in the ratio arises from the gluon condensate, which enters with a different~sign in the pseudoscalar and the vector correlator (in detail: $\pm0.01_{\langle aGG\rangle}\pm0.005_{m_b}\pm0.001_{\langle qq\rangle}$). The total uncertainty~of~the ratio is dominated by the \emph{systematic\/} uncertainties of the decay constants. Figure~\ref{Plot:bootstrapB} shows the distribution of the ratio as obtained by a bootstrap analysis.

For $B^*_s$, we choose the same Borel-parameter window as for $B^*$ and again require that the deviation of the dual~mass from the known $B_s^*$ mass does not exceed 10 MeV in the full $\tau$ window. Unfortunately, the sensitivity of $f_{B_s^*}$ to the choice of the scale $\mu$ at which the vector correlator is evaluated turns out to be rather pronounced.

Averaging over the OPE parameters (by using Gaussian distributions for all OPE parameters except for $\mu$, for which a flat distribution in the range $\mu=3$--5 GeV is assumed) yields
\begin{eqnarray}
\label{fbsstarfinal} f_{B_s^*}=(213.6\pm18.2_{\rm OPE}\pm6_{\rm
syst})\;\mbox{MeV},
\end{eqnarray}
with the following main contributions to the OPE error: 11.5 MeV from the $s$-quark condensate and 14.1 MeV~from~$m_b$; an
uncertainty of 3.2 MeV arises from the $\mu$ dependence of $f_{B^*_s}$.

As seen in Figure~\ref{Plot:fBV_vs_mu}, contrary to $f_{B^*_s}$, the sensitivity of $f_{B_s}$ to the choice of $\mu$ is negligible. As a consequence, the OPE uncertainty in the ratio
\begin{eqnarray}
 \label{bsstarbsfinal}
 f_{B_s^*}/f_{B_s}=0.947\pm0.023_{\rm OPE}\pm0.020_{\rm syst}
\end{eqnarray}
is dominated by the sensitivity of $f_{B_s^*}$ to the choice of the scale $\mu$. The (obligatory) bootstrap analysis gives for the ratio $f_{B_s^*}/f_{B_s}$ the nearly Gaussian distribution shown in Figure~\ref{Plot:bootstrapB}.

\subsection{Strong isospin-breaking effects in the decay constants of heavy mesons}
In \cite{LMS16,LMS17a}, our algorithm has been sucessfully applied to the analysis of the strong isospin-breaking (IB) effects in the decay constants of heavy mesons. Two versions of QCD sum rules have been applied: our improved Borel QCD sum rules \cite{LMS16}, and local-duality QCD sum rules \cite{LMS17a}.

In \cite{LMS16}, using our criterion for finding the Borel-dependent effective threshold, the ratios $[f_{H_d} - f_{H_u}] / f_{H_{ud}}$ have been predicted with rather good accuracy since the ratios are almost free from the OPE uncertainties which cancel each other in these ratios. Adopting $m_d - m_u ~ (2\;{\rm GeV}) = (2.67 \pm 0.22)$ MeV \cite{FLAG}, we obtain
\begin{eqnarray}
(f_{D^+} - f_{D^0}) / f_{D} & = & 0.0047 (6) ~ , \nonumber \\
(f_{D^{*+}} - f_{D^{*0}}) / f_{D^*} & = & 0.0068 (9) ~ , \nonumber \\
(f_{B^0} - f_{B^+}) / f_{B} & = & 0.0047 (6) ~ , \nonumber \\
(f_{B^{*0}} - f_{B^{*+}}) / f_{B^*} & = & 0.0045 (5) ~ ,
\end{eqnarray}
where the quoted uncertainties are dominated by the systematic uncertainties of the sum-rule extraction.

The IB differences of the decay constants reported in \cite{LMS16} exhibit a bit worse accuracy,
\begin{eqnarray}
f_{D^+} - f_{D^0} & = & 0.97 \pm 0.13 ~ {\rm MeV} ~ , \\
f_{D^{*+}} - f_{D^{*0}} & = & 1.73 \pm 0.27 ~ {\rm MeV} ~ , \\
f_{B^0} - f_{B^+} & = & 0.90 \pm 0.13 ~ {\rm MeV} ~ , \\
f_{B^{*0}} - f_{B^{*+}} & = & 0.81 \pm 0.11 ~ {\rm MeV} ~ ,
\end{eqnarray}
as they are influenced by uncertainties of the OPE parameters and the residual unphysical scale dependence of the extracted decay constants, related to the OPE series truncation.

In \cite{LMS17a}, a different version of QCD sum rules was used leading to very close results for IB differences of the decay constants:
\begin{eqnarray}
\label{deltaf_D}
f_{D^+} - f_{D^0} & = & (0.96 \pm 0.09) ~ {\rm MeV} ~ , \\
\label{deltaf_Dstar}
f_{D^{*+}} - f_{D^{*0}} & = & (1.18 \pm 0.35) ~ {\rm MeV} ~ , \\
\label{deltaf_B}
f_{B^0} - f_{B^+} & = & (1.01 \pm 0.10) ~ {\rm MeV} ~ , \\
\label{deltaf_Bstar}
f_{B^{*0}} - f_{B^{*+}} & = & (0.89 \pm 0.30) ~ {\rm MeV} ~ .
\end{eqnarray}
A nice agreement between the IB effects obtained within rather different versions of QCD sum rules clearly speaks in favour of our algorithm for fixing the Borel-parameter dependent threshold and evaluating the systematic uncertainties.

\subsection{Summary of our results for the decay constants of heavy mesons}

Exploiting the tools offered by the improved QCD sum rules, we analyzed in great detail the decay constants of vector mesons with special emphasis on the involved uncertainties of the predicted decay-constant values: the OPE error (related to the precision with which the QCD parameters are known) and the systematic error intrinsic to the sum-rule approach as a whole (reflecting the limited accuracy of the extraction procedure).

\begin{enumerate}\item Both for the pseudoscalar and for the vector correlators, the perturbative expansion in terms of the heavy-quark pole-mass does not seem to converge whereas reorganizing it in terms of the corresponding running mass leads to a clear hierachy of the perturbative contributions.\item The dependence of the vector correlator, known at three-loop accuracy, on the renormalization scale $\mu$ turns~out to be sizeably stronger compared to the pseudoscalar correlator. Respectively, the error related to the remaining scale dependence of the vector-meson decay constants proves to be twice as large as that for pseudoscalar-meson decay constants.\item A $\tau$-dependent effective threshold visibly improves the stability of the dual mass in the Borel window. This means that the dual correlator is much less contaminated by excited states than the one inferred upon~confining oneself to $\tau$-independent effective thresholds. Moreover, our $\tau$-dependent thresholds entail a visible shift in the sum-rule predictions for the decay constants of vector mesons.\item The decay-constant ratios $f_V/f_P$ can be predicted with very good accuracy because of large cancellations between the OPE uncertainties in the ratios and a good control over the systematic uncertainties of the decay constants:
\begin{eqnarray*}
&&f_{D^*}/f_D= 1.221\pm 0.09, \qquad
f_{D^*_s}/f_{D_s}= 1.241\pm 0.06, \\
&&f_{B^*}/f_{B}=0.944\pm0.021,\qquad
f_{B_s^*}/f_{B_s}=0.947\pm0.030,
\end{eqnarray*}
where the error given is the total uncertainty, including the systematic and the OPE uncertainties.
\end{enumerate}

\section{Challenges by Exotic Hadrons: Multiquark-Adequate QCD Sum Rules}\label{Sec:MQ}

Appropriately adapted, the framework of QCD sum rules may be straightforwardly adopted to enable also the extraction of basic features of exotic hadrons involving more or other valence constituents than the conventional quark--antiquark mesons or three-quark hadrons. The term ``exotic hadrons" encompasses a vast variety of strongly bound states: multiquark states, such as tetraquarks, pentaquarks, hexaquarks, heptaquarks, and so forth, hybrid quark--gluon bound states, as well as pure-gluon bound states nicknamed glueballs. Merely for the sake of simplicity, let us narrow our focus to the class of multiquark~hadrons. With respect to a QCD sum-rule examination of such states, it seems advisable to distinguish two subsets of multiquarks, the presumably simpler to treat those of ``flavour-exotic'' nature:
\begin{Definition}\label{dFE}A multiquark hadron is termed \textbf{flavour-exotic} if it exhibits more open quark flavours than the corresponding category of conventional hadrons does, which means at least three open~quark flavours in the case of mesonic states or at least four open quark flavours in the case of baryonic~states.\end{Definition}\noindent
The subclass of multiquarks requiring an, of course, similar but, nevertheless, somewhat more elaborate QCD sum-rule investigation are the ones of ``flavour-cryptoexotic'' nature:
\begin{Definition}\label{dFC}A multiquark hadron is called \textbf{flavour-cryptoexotic} if it does not exhibit more~open quark flavours than the corresponding category of conventional hadrons, that is, trivially, at~most~two open quark flavours in the case of some meson or three open quark flavours in the case of~some~baryon.\end{Definition}

Not surprising, the multiquarks with the least number of valence degrees of freedom constitutes the class of tetraquark mesons $T$, bound states of two antiquarks $\overline q_a$, $\overline q_c$ and two quarks~$q_b$, $q_d$, with masses $m_a$, $m_b$, $m_c$, $m_d$ and indices $a,b,c,d$ indicating the quarks'~flavour:
\begin{equation}T=[\overline q_a\,q_b\,\overline q_c\,q_d]\ ,\qquad a,b,c,d\in\{u,d,s,c,b\}\ .\label{tm}\end{equation}
Group-theoretically, the requirement of colour confinement may be easily satisfied \cite{LMS19Pa,LMS19Pb} since the decomposition into irreducible SU(3) representations $\mathbf{1},\mathbf{8},\mathbf{10},\mathbf{\overline{10}},\mathbf{27}$ of the tensor product of two fundamental representations $\mathbf{3}$ and two (complex-conjugate) fundamental SU(3) representations $\mathbf{\overline{3}}$ of the Lie group SU(3) involves two SU(3) singlet representations $\mathbf{1}$: \begin{equation}q_b\,q_d\,\overline q_a\,\overline q_c\sim\mathbf{3\otimes3\otimes\overline{3}\otimes\overline{3}=81= \textcolor{red}{1}\oplus\textcolor{red}{1}\oplus8\oplus8\oplus8\oplus8\oplus10\oplus\overline{10}\oplus27}\ .\label{GT}\end{equation}

Trivially, the number of flavour degrees of freedom actually involved in any tetraquark state of interest spans the range from one, if all four (anti-) quarks carry one and the same quark flavour, up to four, if the four (anti-) quarks carry mutually different quark flavours. However, as a consequence of quark-flavour compensation between quarks and antiquarks of identical quark flavour, the numbers of quark flavours actually openly exhibited by the resulting tetraquark mesons need not be identical to the number of quark flavours involved in the bound states but may be less and even zero. Table~\ref{TC} confronts, for the conceivable quark compositions of the tetraquarks, the quark-level numbers of involved quark flavours with the hadron-level amount of quark flavours shown by the respective tetraquark~meson.

\begin{table}[H]\caption{Classification of tetraquarks (\ref{tm}) by different vs.~open quark-flavour content~$a\ne b\ne c\ne d$, \emph{open-flavour number} referring to all flavours not counterbalanced by their antiflavours. (From Ref.~\cite{LMS18Pb}.)\label{TC}}\begin{center}\begin{tabular}{ccc}\toprule\textbf{Number of Different}&$\quad$ \ \textbf{Quark Composition} \ $\quad$&\textbf{Number of Open}\\\textbf{Quark Flavours Involved}&$\overline q_\square\,q_\square\ \,\overline q_\square\,q_\square$&\textbf{Quark Flavours Involved}\\\midrule
4&$\overline q_a\,q_b\ \,\overline q_c\,q_d$&4\\\midrule
3&$\overline q_a\,q_b\ \,\overline q_c\,q_b$&4\\&$\overline q_a\,q_b\ \,\overline q_a\,q_c$&4\\&$\overline q_a\,q_b\ \,\overline q_b\,q_c$&2\\&$\overline q_a\,q_b\ \,\overline q_c\,q_c$&2\\\midrule
2&$\overline q_a\,q_b\ \,\overline q_a\,q_b$&4\\&$\overline q_a\,q_a\ \,\overline q_a\,q_b$&2\\&$\overline q_a\,q_a\ \,\overline q_b\,q_a$&2\\&$\overline q_a\,q_b\ \,\overline q_b\,q_a$&0\\&$\overline q_a\,q_a\ \,\overline q_b\,q_b$&0\\\midrule
1&$\overline q_a\,q_a\ \,\overline q_a\,q_a$&0\\\bottomrule\end{tabular}\end{center}\end{table}

Quite generally, for some hadron $H$ the contact of this hadron's QCD-level description, on the one hand, and hadron-level description, on the other hand, may be established by means of appropriately defined hadron interpolating operators ${\cal O}_H$, gauge-invariant local operators composed of the QCD dynamical degrees of freedom (the quark and gluon field operators), with nonzero overlap with the hadron $|H\rangle$, as confirmed by their nonvanishing matrix elements when sandwiched between the QCD vacuum, $|0\rangle$, and the hadron state~$|H\rangle$:\begin{equation}\langle0|{\cal O}_H|H\rangle\ne0\ .\end{equation}

Suppressing, for a moment, notationally any reference to properties such as parity or spin degrees of freedom of the hadrons under analysis, for conventional mesons~formed by some valence quark of flavour $b$ and some valence antiquark of flavour $a$, the most obvious choice for these mesons' interpolating operators are the quark--antiquark bilinear~currents
\begin{equation}j_{\overline ab}(x)\equiv\overline q_a(x)\,q_b(x)\ .\label{b}\end{equation}

For exotic hadrons of the tetraquark kind~(\ref{tm}), the application of Fierz transformations \cite{MF} reveals that each colour-singlet operator constituted by two quarks and two antiquarks, henceforth generically called $\theta$, may be expressed in form of a linear combination of only two different products of the colour-singlet conventional-meson interpolating operators (\ref{b}) \cite{RLJ}. Consequently, this provides, for tetraquark interpolating operators, the operator~basis
\begin{equation}\theta_{\overline ab\overline cd}(x)\equiv j_{\overline ab}(x)\,j_{\overline cd}(x)\ ,\qquad\theta_{\overline ad\overline cb}(x)\equiv j_{\overline ad}(x)\,j_{\overline cb}(x)\ .\label{t}\end{equation}

The basic two-current structure (\ref{t}) of the tetraquark interpolating operators $\theta$, in turn, suggests to start one's analyses of tetraquarks from the correlation functions --- the latter, in general, defined as vacuum expectation values of time-ordered products (symbolized by T), of relevant field operators --- of four quark-bilinear operators of the form (\ref{b}). Accordingly, all of these four-current correlation functions are endowed by the identical generic~structure
\begin{equation}\left\langle{\rm T}\!\left(j(y)\,j(y')\,j^\dag(x)\,j^\dag(x')\right)\right\rangle\ ;\label{4}\end{equation}
the actual involvement of tetraquark states should be betrayed by the contributions of these tetraquarks to (some of) the correlation functions (\ref{4}) in form of intermediate-state poles.

In view of the two-current structure (\ref{t}), the gaps between tetraquark interpolating operators $\theta(x)$ and suitable products of two conventional-meson interpolating currents~$j(x)$ may be bridged by performing adequate contractions of the configuration-space coordinates of two quark--antiquark bilinear~operators (\ref{b}). The application of this procedure results in correlation functions that involve one or two tetraquark interpolating operators $\theta$, namely,
\begin{itemize}\item twofold (configuration-space) contracted two-point correlators of two operators~(\ref{t}), \begin{equation}\left\langle{\rm T}\!\left(\theta(y)\,\theta^\dag(x)\right)\right\rangle=\lim_{\underset{\scriptstyle y'\to y}{\scriptstyle x'\to x}}\left\langle{\rm T}\!\left(j(y)\,j(y')\,j^\dag(x)\,j^\dag(x')\right)\right\rangle\ ;\label{2}\end{equation}\item just once contracted three-point correlators of one operator (\ref{t}) and two operators~(\ref{b}),\begin{equation}\left\langle{\rm T}\!\left(j(y)\,j(y')\,\theta^\dag(x)\right)\right\rangle=\lim_{x'\to x}\left\langle{\rm T}\!\left(j(y)\,j(y')\,j^\dag(x)\,j^\dag(x')\right)\right\rangle\ .\label{3}\end{equation}\end{itemize}

Within the QCD sum-rule analysis of multiquark hadrons, here exemplified for the case of tetraquark mesons, the maybe crucial step is to separate the wheat from the chaff by unambiguously identifying under an unmistakable attribute precisely all those perturbative Feynman graphs that ought to contribute to the formation of the sought tetraquark pole(s):
\begin{Definition}A QCD contribution to a correlation function (\ref{4}) is called \textbf{tetraquark-phile}~\cite{LMS17Pb,LMS18} if it is (potentially) capable of supporting the formation of a tetraquark-related intermediate-state~pole.\label{dTP}\end{Definition}\noindent
In order to facilitate systematic scans for or the identification of all members of such (sub)set of Feynman diagrams, a straightforwardly applicable criterion has been proposed \cite{LMS17b,LMS17c}:
\begin{Proposition}\label{pTP}For some four-point correlation function (\ref{4}) with external momenta in initial~state $p_1$, $p_2$ and external momenta in final state $q_1$, $q_2$, regarded as a function of the Mandelstam variable\begin{equation}s\equiv(p_1+p_2)^2=(q_1+q_2)^2\ ,\end{equation}a QCD-level contribution is supposed to be tetraquark-phile if it exhibits a nonpolynomial dependence on $s$ and if it develops an intermediate-state four-quark-related branch cut starting at the branch~point\begin{equation}\hat s\equiv(m_a+m_b+m_c+m_d)^2\ .\end{equation}\end{Proposition}\noindent For a given Feynman graph, its actual contribution to the formation of a tetraquark pole of interest may be established by demonstrating the existence of the adequate solution to the associated Landau equations \cite{LDL}. Thoroughly worked-out examples of the application of this technique to but a few presently relevant Feynman graphs are given in Refs.~\cite{LMS17c,LMS19c,LMS21b}.

To highlight the implications of the proposed approach for the extraction of tetraquark ground-state properties, let us focus to the class of tetraquarks specified by Line 1 of Table~\ref{TC}:
\begin{Definition}\label{dDFE}The quark-flavour content of a tetraquark (\ref{tm}) is termed \mbox{\textbf{definitely flavour-exotic}}~if it encompasses four mutually different quark flavours $a\ne b\ne c\ne d$, i.e., if this state is of~the~kind\begin{equation}T=[\overline q_a\,q_b\,\overline q_c\,q_d]\ ,\qquad a,b,c,d\in\{u,d,s,c,b\}\ ,\qquad a\ne b\ne c\ne d\ .\label{F}\end{equation}\end{Definition}

At least for the subset (\ref{F}) of tetraquarks it seams advisable to distinguish two variants of correlation functions (\ref{4}), differing in the respective quark-flavour arrangements of their --- with respect to their (would-be tetraquark) intermediate states --- initial and final states:
\begin{Definition}\label{dPR}A definitely flavour-exotic correlation function (\ref{4}) of interpolating currents~(\ref{b})~is\begin{itemize}\item\textbf{flavour-preserving} \cite{LMS17Pd} for equal quark-flavour distributions of incoming and outgoing~states, i.e., the flavour content of the final-state mesons is identical to the one of the initial-state mesons,\begin{equation}\left\langle{\rm T}\!\left(j_{\overline ab}(y)\,j_{\overline cd}(y')\,j^\dag_{\overline ab}(x)\,j^\dag_{\overline cd}(x')\right)\right\rangle\ ,\qquad\left\langle{\rm T}\!\left(j_{\overline ad}(y)\,j_{\overline cb}(y')\,j^\dag_{\overline ad}(x)\,j^\dag_{\overline cb}(x')\right)\right\rangle\ ;\label{fp}\end{equation}\item
\textbf{flavour-rearranging} \cite{LMS17Pd} for unlike incoming- and outgoing-state quark-flavour distributions, viz., the flavour content of the final-state mesons differs from the one of the initial-state mesons,\begin{equation}\left\langle{\rm T}\!\left(j_{\overline ab}(y)\,j_{\overline cd}(y')\,j^\dag_{\overline ad}(x)\,j^\dag_{\overline cb}(x')\right)\right\rangle\ .\label{fr}\end{equation}\end{itemize}\end{Definition}

\begin{figure}[H]\includegraphics[width=10.633cm]{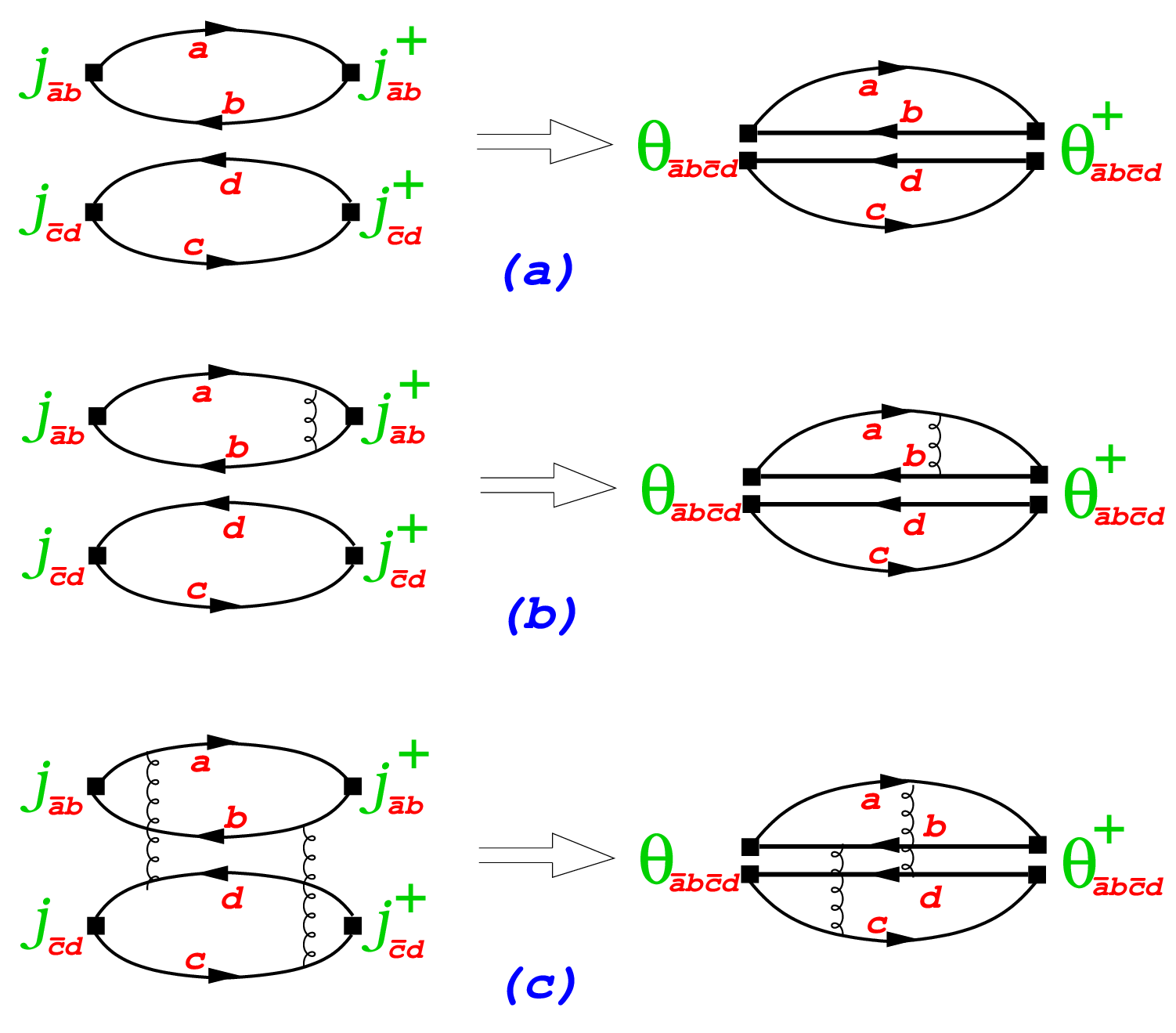}\caption{Definitely flavour-exotic four-current correlation function (\ref{4}) of flavour-preserving type, specified in Definition~\ref{dPR} (left column), and its contraction (\ref{2}) to a two-point correlation function of tetraquark interpolating operators~(\ref{t}) (right column), reproduced from Refs.~\cite{LMS19a,LMS19Pc}: Representative contributions, just for illustration, of the lowest perturbative orders: (\textbf{a}) $O(\alpha_{\rm s}^0)$, (\textbf{b}) $O(\alpha_{\rm s})$ and (\textbf{c})~$O(\alpha_{\rm s}^2)$. Full lines indicate quarks and antiquarks, curly lines gluon exchanges between quarks and antiquarks.\label{F2p}}\end{figure}

\begin{figure}[H]\includegraphics[width=10.633cm]{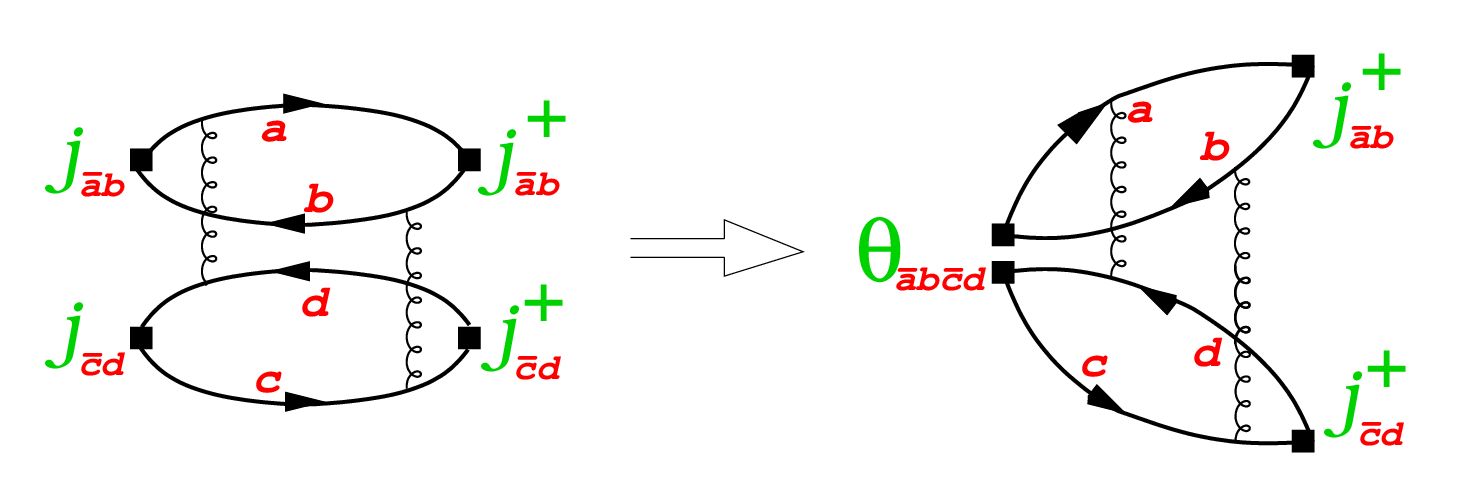}\caption{Definitely flavour-exotic four-current correlation function (\ref{4}) of flavour-preserving~type, specified in Definition~\ref{dPR} (left Feynman graph), and its contraction (\ref{3}) to a correlation function of one tetraquark interpolating operator~(\ref{t}) and two quark-bilinear currents (\ref{b}) (right Feynman graph), reproduced from Ref.~\cite{LMS19a}: Typical contribution of lowest tetraquark-phile perturbative order~$O(\alpha_{\rm s}^2)$. Full lines indicate quarks and antiquarks, curly lines gluon exchanges between quarks and antiquarks.\label{F3p}}\end{figure}

\begin{figure}[H]\includegraphics[width=10.633cm]{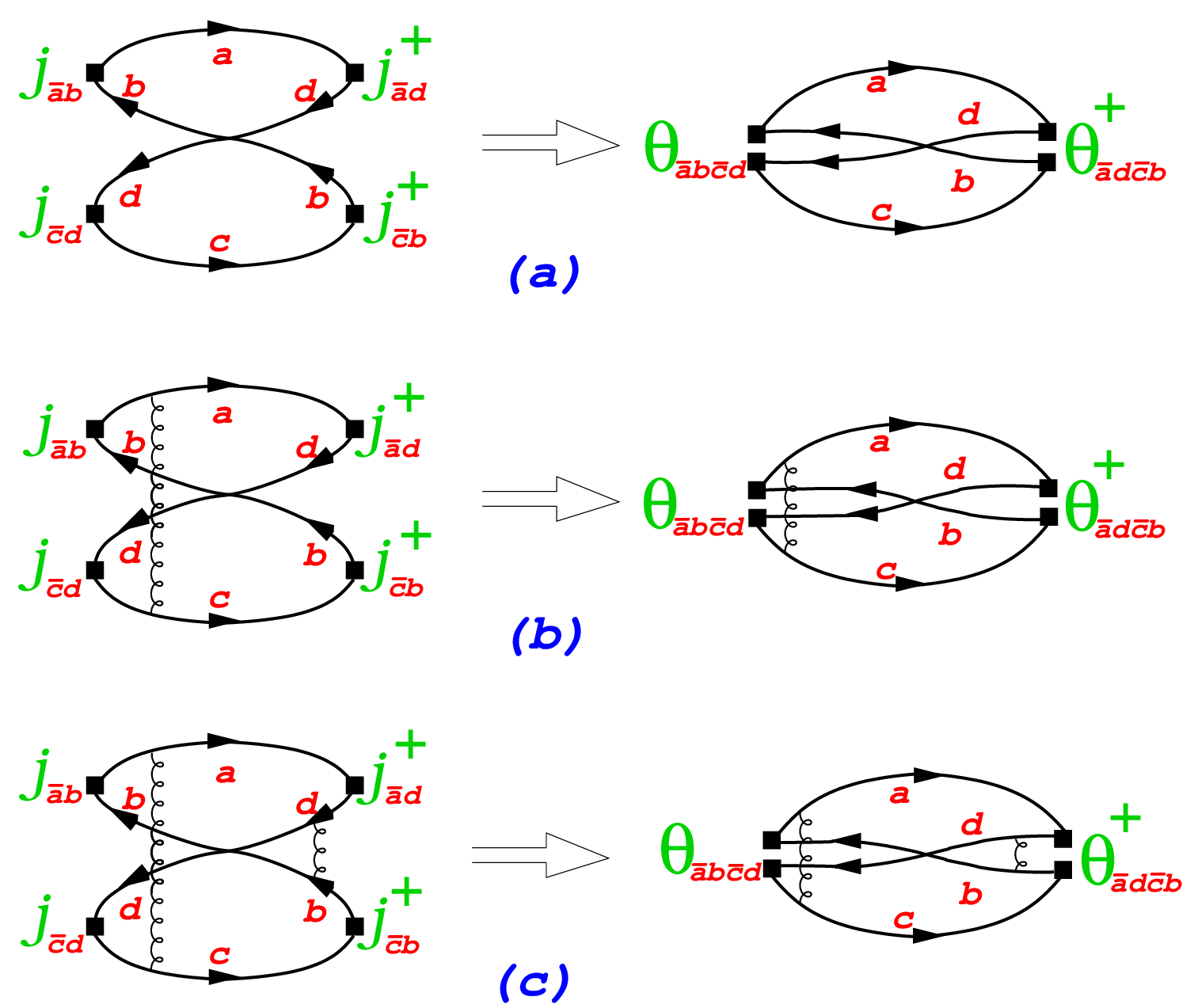}\caption{Definitely flavour-exotic four-current correlation function (\ref{4}) of flavour-rearranging type, specified in Definition~\ref{dPR} (left column), and its contraction (\ref{2}) to a two-point correlation function of tetraquark interpolating operators~(\ref{t}) (right column), reproduced from Refs.~\cite{LMS19a,LMS19c}: Representative contributions, just for illustration, of the lowest perturbative orders: (\textbf{a}) $O(\alpha_{\rm s}^0)$, (\textbf{b}) $O(\alpha_{\rm s})$ and (\textbf{c})~$O(\alpha_{\rm s}^2)$. Full lines indicate quarks and antiquarks, curly lines gluon exchanges between quarks and antiquarks.\label{F2r}}\end{figure}

\begin{figure}[H]\includegraphics[width=10.633cm]{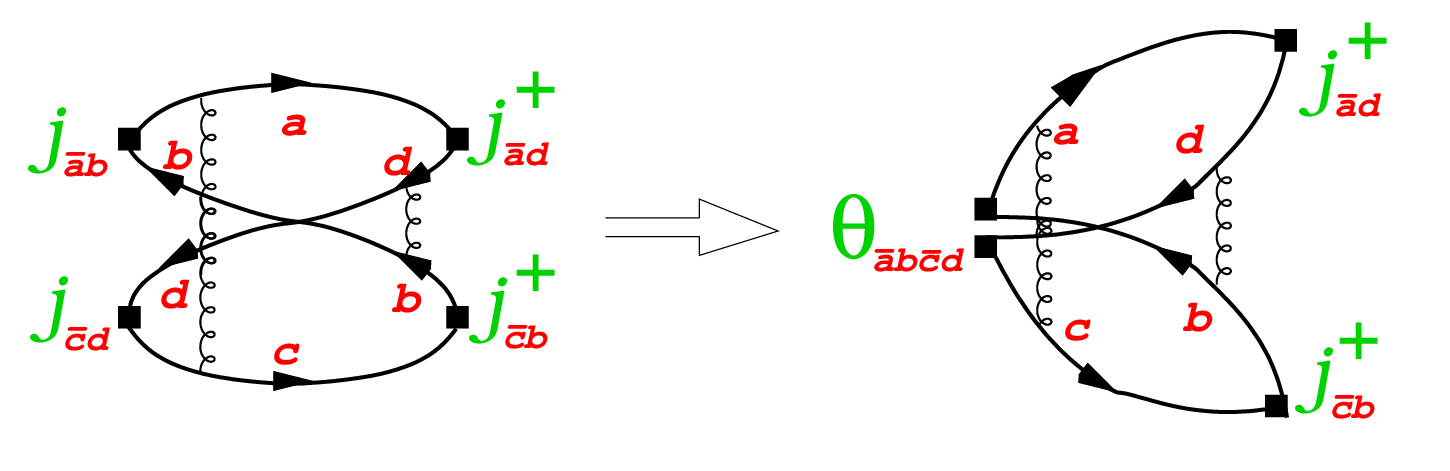}\caption{Definitely flavour-exotic four-current correlation function (\ref{4}) of flavour-rearranging~type, specified in Definition~\ref{dPR} (left Feynman graph), and its contraction (\ref{3}) to a correlation function of one tetraquark interpolating operator~(\ref{t}) and two quark-bilinear currents (\ref{b}) (right Feynman graph), reproduced from Ref.~\cite{LMS19c}: Typical contribution of lowest tetraquark-phile perturbative order~$O(\alpha_{\rm s}^2)$. Full lines indicate quarks and antiquarks, curly lines gluon exchanges between quarks and antiquarks.\label{F3r}}\end{figure}

For both the two-point contractions (\ref{2}) and the three-point contractions (\ref{3}) of the definitely flavour-exotic correlation function (\ref{4}), representative examples, for contributions of lowest orders of a perturbative expansion in powers of the strong fine-structure constant\begin{equation}\alpha_{\rm s}\equiv\frac{g_{\rm s}^2}{4\pi}\label{as}\ ,\end{equation}are presented, in diagrammatic form, for the flavour-preserving correlation function (\ref{fp}) in Figures~\ref{F2p} and \ref{F3p}, and the flavour-rearranging correlation function (\ref{fr}) in Figures~\ref{F2r}~and~\ref{F3r}.

A closer inspection of such definitely flavour-exotic perturbative contributions reveals, hardly surprisingly, undeniable differences in analyses but striking similarities in~outcomes:\begin{itemize}\item In the flavour-preserving case, all contributions of the types exemplified by Figure~\ref{F2p}(a) or Figure~\ref{F2p}(b) are clearly disconnected, the latter as a consequence of the tracelessness of all generators of any special unitary group --- here of the colour group SU(3) --- that manifests when summing over all colour degrees of freedom of one of the quark loops. As confirmed by the Landau equations, for perturbative contributions the property of being tetraquark-phile is restricted to Feynman graphs of second or higher order of~$\alpha_{\rm s}$.\item In the flavour-rearranging case, even lowest-order contributions prove to be connected. In order to decide some contribution's capability to support a tetraquark pole, one has to resort to the Landau equations. The latters' verdict is that contributions of the type given in Figure~\ref{F2r}(a) and Figure~\ref{F2r}(b) do not exhibit the sought four-quark~singularity: A potentially tetraquark-phile behaviour requires graphs of, at least, order $O(\alpha_{\rm s}^2)$ and a positioning of the gluon exchanges that promotes the feature of being tetraquark-phile.\end{itemize}\emph{Mutatis mutandis}, the very same conclusions hold for the perturbative contributions to the single contractions (\ref{3}), tetraquark-phile examples of which are given in Figures~\ref{F3p} and \ref{F3r}.

QCD sum rules constitute analytical relationships between the properties of hadrons and the (basic) parameters of QCD, the underlying quantum field theory. The formulation of QCD sum rules, starting from appropriate correlation functions evaluated in parallel at the phenomenological hadron level and at the fundamental QCD level, proceeds along a nowadays almost standard route. The latter's main ingredients include: invoking Wilson's operator product expansion~\cite{KGW}; applying dispersion relations (and, perhaps, subtractions) to cast the intermediate outcomes in the form of dispersion integrals of spectral densities; performing Borel transformations to variables~called Borel parameters $\tau$, certain powers of which multiply the nonperturbative QCD-level ``power corrections''; and, last but not least, by assuming quark--hadron duality, cancelling perturbative QCD-level contributions above effective thresholds $s_{\rm eff}(\tau)$ against all higher hadron excitations and the hadron continuum.

Discarding, in the course of the straightforward application of the QCD sum-rule approach along the above lines, the pair of likewise arising but for the study of tetraquarks irrelevant QCD sum rules for conventional quark--antiquark mesons, provides the sought QCD sum rules for, in the present case, definitely flavour-exotic tetraquarks. For any~meson state $T$ of this sort, the characteristics of primary interest presumably encompass its mass~$M$,\begin{itemize}\item decay constants $f_{\overline ab\overline cd}$ and $f_{\overline ad\overline cb}$, deduced from the vacuum--tetraquark matrix elements of two distinct operators (\ref{t}) interpolating any definitely flavour-exotic tetraquark~(\ref{F}), \begin{equation}f_{\overline ab\overline cd}\equiv\langle0|\theta_{\overline ab\overline cd}|T\rangle\ ,\qquad f_{\overline ad\overline cb}\equiv\langle0|\theta_{\overline ad\overline cb}|T\rangle\ ;\label{f}\end{equation}\item momentum-space amplitudes $A(T\to j_{\overline ab}\,j_{\overline cd})$ and $A(T\to j_{\overline ad}\,j_{\overline cb})$, Fourier-transformed vacuum--tetraquark matrix elements of suitable pairs of quark bilinear operators~(\ref{b}),
\begin{equation}\begin{array}{l}\langle0|{\rm T}[j_{\overline ab}(y)\,j_{\overline cd}(y')]|T\rangle\xrightarrow[\text{transformation}]{\text{Fourier}}A(T\to j_{\overline ab}\,j_{\overline cd})\ ,\\[2ex]\langle0|{\rm T}[j_{\overline ad}(y)\,j_{\overline cb}(y')]|T\rangle\xrightarrow[\text{transformation}]{\text{Fourier}}A(T\to j_{\overline ad}\,j_{\overline cb})\ .\end{array}\label{A}\end{equation}\end{itemize}

For these hadronic properties, the effective-threshold improved multiquark-adequate QCD sum rules for definitely flavour-exotic tetraquarks arising from either once or twice contracted four-point correlation functions~(\ref{4}) formulated in terms of QCD-level spectral densities $\rho_{\rm p}(s)$ and $\Delta_{\rm p}(s)$ in the flavour-preserving case, and in terms of QCD-level spectral densities $\rho_{\rm r}(s)$ and $\Delta_{\rm r}(s)$ in the flavour-rearranging case, assume the symbolical form~\cite{LMS19a,LMS19c}\pagebreak
\begin{align}&(f_{\overline ab\overline cd})^2\exp(-M^2\,\tau)\nonumber\\&=\int\limits_{\hat s}^{s_{\rm eff}(\tau)}{\rm d}s\exp(-s\,\tau)\,\rho_{\rm p}(s)+\mbox{Borel-transformed power corrections}\ ,\\&f_{\overline ab\overline cd}\,A(T\to j_{\overline ab}\,j_{\overline cd})\exp(-M^2\,\tau)\nonumber\\&=\int\limits_{\hat s}^{s_{\rm eff}(\tau)}{\rm d}s\exp(-s\,\tau)\,\Delta_{\rm p}(s)+\mbox{Borel-transformed power corrections}\ ,\\&f_{\overline ab\overline cd}\,f_{\overline ad\overline cb}\exp(-M^2\,\tau)\nonumber\\&=\int\limits_{\hat s}^{s_{\rm eff}(\tau)}{\rm d}s\exp(-s\,\tau)\,\rho_{\rm r}(s)+\mbox{Borel-transformed power corrections}\ ,\\&f_{\overline ad\overline cb}\,A(T\to j_{\overline ab}\,j_{\overline cd})\exp(-M^2\,\tau)\nonumber\\&=\int\limits_{\hat s}^{s_{\rm eff}(\tau)}{\rm d}s\exp(-s\,\tau)\,\Delta_{\rm r}(s)+\mbox{Borel-transformed power corrections}\ .\end{align}

Needless to stress, with (slightly) more effort rather similar procedures may be applied to the members of the class of flavour-cryptoexotic tetraquarks recalled in Definition~\ref{dFC} \cite{L23b}.

\section{Overall Summary and Conclusions}

SVZ sum rules are one of the widely used analytic methods for deriving parameters of hadron ground states from OPE series for two-point vacuum Green functions of QCD. These correlation functions can be calculated in QCD in form of a perturbation series in the strong coupling $\alpha_s$ and involve also nonperturbative power corrections given by QCD condensates. In practice, however, only few lowest terms of the perturbative expansion of the correlation function are known: one has to deal with a truncated OPE series. The truncated OPE series reflects all symmetries of the QCD Lagrangian but the analytic properties of the truncated correlation functions turn out to be rather different from the known analytic properties of the full QCD correlation functions: The latters involve an isolated pole corresponding to the ground state and a physical hadron continuum separated from the ground state by a mass gap, the formers only a continuum of colourless quark--gluon states.

The extraction of the parameters of ground-state ordinary hadrons from a truncated OPE thus represents a difficult, mathematically not well-defined problem. A crucial (but unphysical) parameter of the QCD sum-rule approach is dubbed the effective continuum threshold which separates the region where the quark--gluon continuum is dual to the hadron continuum. The effective threshold thus controls the accuracy of the quark--hadron duality approximation and to large extent determines the numerical value of the ground-state parameters obtained by QCD sum rules. Here, we studied possibilities to improve the accuracy of quark--hadron duality approximations by defining a {\em Borel-parameter dependent} effective threshold, formulated criteria to deduce this effective continuum threshold, and provided a number of examples of its application to decay constants of pseudoscalar and vector heavy charmed and beauty mesons.

The proper construction of QCD sum rules for the exotic multiquark hadrons poses additional challenges. The properties of such states should be extracted from vacuum correlators of colourless multiquark currents. Quark--hadron duality relations for correlators of multiquark currents exhibit qualitative differences to duality relations for correlators of quark--antiquark or three-quark currents. As a consequence, multiquark ground-state contributions prove to be dual to specific parts of the OPE arising at order $\alpha_s^2$ and higher.

In the present compilation, we presented and discussed various ingredients crucial for our proposed refinements of the QCD sum-rule approach to, among others, nuclear systems. Let us briefly summarize these refinements in a coherent manner:

\begin{enumerate}\item{\em Improved procedure for the extraction of ground-state parameters from vacuum correlators}: Systematic uncertainties of bound-state parameters extracted from a truncated OPE for vacuum correlators may be reduced to the uncertainties of the effective continuum threshold which controls the accuracy of the quark--hadron duality approximation. Allowing the Borel-parameter dependence of the effective threshold and formulating a procedure for fixing it, one obtains the band of values which is believed to contain the true value of the bound-state parameter of interest. We have checked the reliability of this algorithm in realistic potential models containing a confining and a Coulomb potential; these models were shown to exhibit a one-to-one correspondence with the extraction procedures in QCD. Although not rigorous in the mathematical sense, our procedures open the possibility to obtain realistic estimates of the systematic uncertainties of bound-state parameters inferred using the method of QCD sum rules.\item{\em Applications of the improved procedures}:
We presented several applications to the decay constants of heavy mesons. In all instances, our algorithm based on a Borel-dependent effective threshold had visible impact on the extracted decay-constant value compared to standard algorithms adopting QCD sum rules and brought the QCD sum-rule results to a nice agreement with the results of lattice QCD. Noteworthy, our algorithm gave the pioneering prediction $f_{B^*}/f_B<1$, which was later confirmed by lattice QCD.

\item{\em QCD sum rules for multiquark hadron systems}:
We studied, in great detail, subtleties of quark--hadron duality relations for multiquark hadrons, with the number of involved quarks greater or equal to four. For multiquarks, because of colour clusterization, quark--hadron duality relations contain contributions of multi-hadron states on the phenomenological side, which precisely cancel the contributions of factorizable QCD diagrams on the theoretical side of QCD sum rules. Because of these cancellations, the contributions of multiquark hadrons turn out to be dual to specific nonfactorizable QCD diagrams with multigluon exchanges between quark loops.
\end{enumerate}

We deliberately did not touch some interesting applications to the extraction of form factors from three-point vacuum correlators and from vacuum--hadron correlators. For both these aspects of our developed techniques, we refer to the original publications \cite{LM06,LM07,LMS07a,LMS07c,LMS07d,LMS07f,BLMS07,BLM11a,BLM11b,LMS11b,LM12,BLM12}.

\authorcontributions{Conceptualization, W.L., D.M., and S.S.; writing---original draft preparation, W.L., D.M., and S.S.; writing---review and editing, W.L., D.M., and S.S. All three authors have read and agreed to the published version of the manuscript.}

\funding{This research received no external funding.}

\dataavailability{Data sharing not applicable.}

\acknowledgments{The authors would like to sincerely thank Hagop Sazdjian for a long-standing and extraordinarily fruitful collaboration on various of the issues also covered in the present overview. The work of D.M. was conducted under the state assignment of Lomonosov Moscow State University.}

\conflictsofinterest{The authors declare no conflicts of interest.}

\abbreviations{Abbreviations}{%
The following abbreviations are used in this manuscript:\\

\noindent
\begin{tabular}{@{}ll}
IB & isospin breaking\\
OPE & operator product expansion\\
QCD & quantum chromodynamics\\
SVZ & Shifman--Vainshtein--Zakharov
\end{tabular}
}

\begin{adjustwidth}{-\extralength}{0cm}

\reftitle{References}


\PublishersNote{}
\end{adjustwidth}

\begin{thebibliography}{999}

\bibitem{svz}Shifman, M.; Vainshtein, A.; Zakharov, V. {\em Nucl. Phys. B} {\bf 1979}, {\em 147}, 385.

\bibitem{bell}Bell, J.S.; Bertlmann, R.A. {\em Z. Phys. C} {\bf 1980}, {\em 4}, 11; {\em Phys. Lett. B} {\bf 1984}, {\em 137}, 107.

\bibitem{shifman}Shifman, M. {\em Prog. Theor. Phys. Suppl.} {\bf 1998}, {\em 131}, 1.

\bibitem{ck}Colangelo, P.; Khodjamirian, A. QCD Sum rules: a Modern Perspective. In {\em At the Frontier of Particle Physics---Handbook of QCD}, Shifman, M., Ed.; World Scientific: Singapore, 2001; Volume 3, p. 1495.

\bibitem{nsvz}Novikov, V.; Shifman, M.; Vainshtein, A.; Zakharov, V. {\em Nucl. Phys. B} {\bf 1984}, {\em 237}, 525.

\bibitem{nsvz1}Vainshtein, A.I.; Zakharov, V.I.; Novikov, V.A.; Shifman, M.A. {\em Sov. J. Nucl. Phys.} {\bf 1980}, {em 32}, 840.

\bibitem{qmsr}Novikov, V.A. et al. {\em Phys. Rep.} {\bf 1978}, {\em 41}, 1; Voloshin, M.B. {\em Nucl. Phys. B} {\bf 1979}, {\em 154}, 365; Bell, J.S.; Bertlmann, R. {\em Nucl. Phys. B} {\bf 1981}, {\em 177}, 218; {\em Nucl. Phys. B} {\bf 1981}, {\em 187}, 285; Novikov, V.A.; Shifman, M.A.; Vainshtein, A.I.; Zakharov, V.I. {\em Nucl. Phys. B} {\bf 1981}, {\em 191}, 301.

\bibitem{orsay}Le Yaouanc, A. et al. {\em Phys. Rev. D} {\bf 2000}, {\em 62}, 074007; {\em Phys. Lett. B} {\bf 2000}, {\em 488}, 153; {\em Phys. Lett. B} {\bf 2001}, {\em 517}, 135.

\bibitem{jamin}Jamin, M.; Lange, B. {\em Phys. Rev. D} {\bf 2002}, {\em 65}, 05600553.

\bibitem{voloshin}Voloshin, M.B. {\em Int. J. Mod. Phys. A} {\bf 1995}, {\em 10}, 2865.

\bibitem{franz}Lucha, W.; Sch\"oberl, F. {\em Int. J. Mod. Phys. C} {\bf 1999}, {\em 10}, 607.

\bibitem{LMS07c}Lucha, W.; Melikhov, D.; Simula, S. Systematic Uncertainties of Hadron Parameters Obtained with QCD Sum Rules. {\em Phys. Rev. D} {\bf 2007}, {\em 76}, 036002.

\bibitem{LMS07f}Lucha, W.; Melikhov, D.; Simula, S. Can One Control Systematic Errors of QCD Sum-Rule Predictions for Bound States?. {\em Phys. Lett. B} {\bf 2007}, {\em 657}, 148.

\bibitem{LMS07d}Lucha, W.; Melikhov, D.I.; Simula, S. Heavy-to-Light Correlators Beyond the Light Cone. {\em Phys. Atom. Nucl.} {\bf 2008}, {\em 71}, 545; {\em Yad. Fiz.} {\bf 2008}, {\em 71}, 569.

\bibitem{LMS08a}Lucha, W.; Melikhov, D.; Simula, S. Accuracy of Bound-State Form Factors Extracted from Dispersive Sum Rules. {\em Phys. Lett. B} {\bf 2009}, {\em 671}, 445.

\bibitem{M08a}Melikhov, D. Hadron Form Factors from Sum Rules for Vacuum-to-Hadron Correlators. {\em Phys. Lett. B} {\bf 2009}, {\em 671}, 450.

\bibitem{bootstrap}Efron, B.; Tibshirani, R.~J. An Introduction to the Bootstrap. {\em Monographs on Statistics and Applied Probability}; CRC Press: 1993; Volume {\em 57}.

\bibitem{LMSS09}Lucha, W.; Melikhov, D.; Sazdjian, H.; Simula, S. Effective Continuum Threshold for Vacuum-to-Bound-State Correlators. {\em Phys. Rev. D} {\bf 2009} {\em 80}, 114028, arXiv:0910.3164 [hep-ph].

\bibitem{aliev}Aliev T.~M.; Eletsky, V.L. {\em Yad.~Fiz.} {\bf 1983}, {\em 38}, 1537.

\bibitem{chetyrkin}Chetyrkin, K.G.; Steinhauser, M. {\em Phys.~Lett.~B} {\bf 2001}, {\em 502}, 104; {\em Eur.~Phys.~J.~C} {\bf 2001}, {\em 21}, 319.

\bibitem{mb}Chetyrkin, K.G. et al., {\em Phys.~Rev.~D} {\bf 2009}, {\em 80}, 074010.

\bibitem{LMS11a}Lucha, W.; Melikhov, D.; Simula, S. OPE, Charm-Quark Mass, and Decay Constants of $D$ and $D_s$ Mesons from QCD Sum Rules. {\em Phys. Lett. B} {\bf 2011}, {\em 701}, 82.

\bibitem{LMS10b}Lucha, W.; Melikhov, D.; Simula, S. Decay Constants of Heavy Pseudoscalar Mesons from QCD Sum Rules. {\em J. Phys. G: Nucl. Part. Phys.} {\bf 2011}, {\em 38} 105002, arXiv:1008.2698 [hep-ph].

\bibitem{LMS13}Lucha, W.; Melikhov, D.; Simula, S. Accurate Bottom-Quark Mass from Borel QCD Sum Rules for $f_B$ and $f_{B_s}$. {\em Phys. Rev. D} {\bf 2013}, {\em 88}, 056011, arXiv:1305.7099 [hep-ph].

\bibitem{ETMC1}Blossier, B. et al. [ETM Collaboration] Pseudoscalar Decay Constants of Kaon and D-Mesons from $N_f=2$ Twisted mass. {\em JHEP} {\bf 2009}, {\em 0907}, 043.

\bibitem{ETMC2}Blossier, B. et al. [ETM Collaboration] {\em JHEP} {\bf 2010}, {\em 1004}, 049.

\bibitem{HPQCD1}Follana, E.; Davies, C.T.H.; Lepage, G.P.; Shigemitsu, J. [HPQCD Collaboration and UKQCD Collaboration] {\em Phys. Rev. Lett.} {\bf 2008}, {\em 100}, 062002.

\bibitem{FNAL+MILC1}Bazavov, A. et al. [Fermilab Lattice and MILC Collaborations] {\em PoS} {\bf 2009}, {\em LAT2009} 249.

\bibitem{PDG}Olive, K.A. et al. [Particle Data Group] {\em Chin.~Phys.~C} {\bf 2014}, {\em 38}, 090001.

\bibitem{cleo}Alexander, J.P. et al. [CLEO] {\em Phys.~Rev.~D} {\bf 2009}, {\em 79}, 052001; Artuso, M. et al. [CLEO] {\em Phys. Rev. Lett.} {\bf 2007}, {\em 99}, 071802.

\bibitem{LMS14b}Lucha, W.; Melikhov, D.; Simula, S. Accurate Decay-Constant Ratios $f_{B^\ast}/f_B$ and $f_{B_s^\ast}/f_{B_s}$ from Borel QCD Sum Rules. {\em Phys. Rev. D} {\bf 2015}, {\em 91}, 116009, arXiv:1504.03017 [hep-ph].

\bibitem{ETMC3}Blossier, B. et al. [ETM Collaboration] {\em PoS} {\bf 2009}, {\em LAT2009}, 151; {\em JHEP} {\bf 2010}, {\em 1004}, 049.

\bibitem{HPQCD2}Shigemitsu, J. et al. [HPQCD Collaboration] arXiv:0910.4131 [hep-lat].

\bibitem{FNAL+MILC2}Bernard, C. et al. [Fermilab Lattice and MILC Collaborations] {\em PoS} {\bf 2008}, {\em LATTICE2008}, 278.

\bibitem{mb_HPQCD}McNeile, C.; Davies, C.T.H.; Follana, E.; Hornbostel, K.; Lepage G.P. [HPQCD Collaboration] High-Precision $c$ and $b$ Masses, and QCD Coupling from Current-Current Correlators in Lattice and Continuum QCD. arXiv:1004.4285 [hep-lat].

\bibitem{mb_Gimenez}Gimenez, V.; Giusti, L.; Martinelli, G.; Rapuano, F. NNLO Unquenched Calculation of the $b$ Quark Mass. {\em JHEP} {\bf 2000}, {\em 03}, 018.

\bibitem{mb_UKQCD}McNeile, C.; Michael, C.; Thompson, G. [UKQCD Collaboration], An Unquenched Lattice QCD Calculation of the Mass of the Bottom Quark. {\em Phys. Lett. B} {\bf ????}, {\em 600}, 77.

\bibitem{garron}Garron, N. [ALPHA Collaboration] Talk given at ICHEP 2010, Paris, to be published in the Proceedings.

\bibitem{grinstein}Grinstein, B. {\em Phys. Rev. Lett.} {\bf 1993}, {\em 71}, 3067.

\bibitem{double_lat}Onogi, T. et al., {\em Nucl. Phys. B (Proc. Suppl.)} {\bf 2003}, {\em 119}, 610.

\bibitem{LMS14a}Lucha, W.; Melikhov, D.; Simula, S. Decay Constants of the Charmed Vector Mesons $D^\ast$ and $D_s^\ast$ from QCD Sum Rules. {\em Phys. Lett. B} {\bf 2014}, {\em 735}, 12, arXiv:1404.0293 [hep-ph].

\bibitem{rubinstein}Reinders, L.J.; Rubinstein, H.R.; Yazaki, S. {\em Phys. Lett. B} {\bf 1981}, {\em 103}, 63; {\em Phys. Rep.} {\bf 1985}, {\em 127}, 1.

\bibitem{kh}Gelhausen, P.; Khodjamirian, A.; Pivovarov, A.~A.; Rosenthal, D. {\em Phys. Rev. D} {\bf 2013}, {\em 88}, 014015.

\bibitem{lattice}Becirevic, D.; Lubicz, V.; Sanfilippo, F.; Simula, S.; Tarantino,C. {\em JHEP} {\bf 2012}, {\em 1202}, 042.

\bibitem{LMS16}Lucha, W.; Melikhov, D.; Simula, S. Isospin Breaking in the Decay Constants of Heavy Mesons from QCD Sum Rules. {\em Phys. Lett. B} {\bf 2017}, {\em 765}, 365, arXiv:1609.05050 [hep-ph].

\bibitem{LMS17a}Lucha, W.; Melikhov, D.; Simula, S. Local-Duality QCD Sum Rules for Strong Isospin Breaking in the Decay Constants of Heavy--Light Mesons. {\em Eur. Phys. J. C} {\bf 2018}, {\em 78}, 168, arXiv:1702.07537 [hep-ph].

\bibitem{FLAG}Aoki, S. et al. [FLAG Working Group], arxiv:1310.8555 [hep-lat].

%

\bibitem{LMS17b}Lucha, W.; Melikhov, D.; Sazdjian, H. Narrow Exotic Tetraquark Mesons in Large-$N_c$ QCD. {\em Phys. Rev. D} {\bf 2017}, {\em 96}, 014022, arXiv:1706.06003 [hep-ph].

\bibitem{LMS17Pb}Lucha, W.; Melikhov, D.; Sazdjian, H. Exotic States and Their Properties from Large-$N_c$ QCD. {\em PoS} {\bf 2017}, {\em 314}, 390, arXiv:1709.02132 [hep-ph].

\bibitem{LMS17c}Lucha, W.; Melikhov, D.; Sazdjian, H. Tetraquark and Two-Meson States at Large $N_c$. {\em Eur. Phys. J. C} {\bf 2017}, {\em 77}, 866, arXiv:1710.08316 [hep-ph].

\bibitem{LMS17Pd}Lucha, W.; Melikhov, D.; Sazdjian, H. Constraints From the $1/N_{\rm c}$ Expansion on Properties of Exotic Tetraquark Mesons. {\em PoS} {\bf 2018}, {\em 310}, 233, arXiv:1711.03925 [hep-ph].

\bibitem{LMS18Pb}Lucha, W.; Melikhov, D.; Sazdjian, H. Exotic Tetraquark Mesons in Large-$N_c$ Limit: an Unexpected Great Surprise. {\em EPJ Web of Conferences} {\bf 2018}, {\em 192}, 00044, arXiv:1808.05519 [hep-ph].

\bibitem{LMS18}Lucha, W.; Melikhov, D.; Sazdjian, H. Are There Narrow Flavour-Exotic Tetraquarks in Large-$N_c$ QCD?. {\em Phys. Rev. D} {\bf 2018}, {\em 98}, 094011, arXiv:1810.09986 [hep-ph].

\bibitem{LMS19a}Lucha, W.; Melikhov, D.; Sazdjian, H. Tetraquark-Adequate Formulation of QCD Sum Rules. {\em Phys. Rev. D} {\bf 2019}, {\em 100}, 014010, arXiv:1901.03881 [hep-ph].

\bibitem{LMS19Pa}Lucha, W.; Melikhov, D.; Sazdjian, H. Flavour-Exotic Tetraquarks in Large-$N_c$ QCD: Do They Exist?. {\em PoS} {\bf 2020}, {\em 364}, 474, arXiv:1908.08802 [hep-ph].

\bibitem{LMS19Pb}Lucha, W.; Melikhov, D.; Sazdjian, H. Tetraquark-Adequate QCD Sum Rules. {\em PoS} {\bf 2020}, {\em 364}, 536, arXiv:1908.08803 [hep-ph].

\bibitem{LMS19b}Lucha, W.; Melikhov, D.; Sazdjian, H. Cluster Reducibility of Multiquark Operators. {\em Phys. Rev. D} {\bf 2019}, {\em 100}, 094017, arXiv:1908.10164 [hep-ph].

\bibitem{LMS19c}Lucha, W.; Melikhov, D.; Sazdjian, H. Tetraquark-Adequate QCD Sum Rules for Quark-Exchange Processes. {\em Phys. Rev. D} {\bf 2019}, {\em 100}, 074029, arXiv:1909.06324 [hep-ph].

\bibitem{LMS19Pc}Lucha, W.; Melikhov, D.; Sazdjian, H. Multiquark-Adequate QCD Sum Rules: the Case of Flavour-Exotic Tetraquarks. {\em EPJ Web Conf.} {\bf 2019}, {\em 222}, 03016, arXiv:1910.12064 [hep-ph].

\bibitem{LMS20}Lucha, W.; Melikhov, D.; Sazdjian, H. OPE and Quark--Hadron Duality for Two-Point Functions of Tetraquark Currents in the $1/N_c$ Expansion. {\em Phys. Rev. D} {\bf 2021}, {\em 103}, 014012, arXiv:2012.03894 [hep-ph].

\bibitem{LMS21b}Lucha, W.; Melikhov, D.; Sazdjian, H. Tetraquarks in Large-$N_c$ QCD. {\em Prog. Part. Nucl. Phys.} {\bf 2021}, {\em 120}, 103867, arXiv:2102.02542 [hep-ph].

\bibitem{LMS21P}Lucha, W.; Melikhov, D.; Sazdjian, H. Cluster Reducibility of Multiquark Operators and Tetraquark-Adequate QCD Sum Rules. {\em Supl. Rev. Mex. F\'is.} {\bf 2022}, {\em 3}, 0308035, arXiv:2111.10239 [hep-ph].

\bibitem{L23a}Lucha, W. Mission Target: Exotic Multiquark Hadrons --- Sharpened Blades. {\em Universe} {\bf 2023}, {\em 9}, 171, arXiv:2302.14439 [hep-ph].

\bibitem{L23b}Lucha, W. Mission Target: Tetraquark Mesons of Flavour-Cryptoexotic Type. {\em Universe} {\bf 2023}, {\em 9}, 358, arXiv:2306.15474 [hep-ph].

\bibitem{MF}Fierz, M. Zur Fermischen Theorie des $\beta$-Zerfalls. {\em Z.~Phys.} {\bf 1937}, {\em 104}, 553.

\bibitem{RLJ}Jaffe, R.L. Two Types of Hadrons. {\em Nucl.~Phys.~A} {\bf 2008}, {\em 804}, 25.

\bibitem{LDL} Landau, L.D. On Analytic Properties of Vertex Parts in Quantum Field Theory. {\em Nucl.~Phys.} {\bf 1959}, {\em 13}, 181.

\bibitem{KGW} Wilson, K.G. Non-Lagrangian Models of Current Algebra. {\em Phys.~Rev.} {\bf 1969}, {\em 179}, 1499.

\bibitem{LM06}Lucha, W.; Melikhov, D. Quark--Hadron Duality and Hadron Properties from Correlators of Pseudoscalar and Axial Currents. {\em Phys. Rev. D} {\bf 2006}, {\em 73}, 054009, arXiv:hep-ph/0602217.

\bibitem{LM07}Lucha, W.; Melikhov, D. OPE and Sum Rules for Correlators of Pseudoscalar and Axial Currents. {\em Phys. Atom. Nucl.} {\bf 2007}, {\em 70}, 891.

\bibitem{LMS07a}Lucha, W.; Melikhov, D.; Simula, S. Dispersion Representations and Anomalous Singularities of the Triangle Diagram. {\em Phys. Rev. D} {\bf 2007}, {\em 75}, 016001; {\bf 2015} {\em 92}, 019901 (E), arXiv:hep-ph/0610330.

\bibitem{LMS07c}Lucha, W.; Melikhov, D.; Simula, S. Systematic Uncertainties of Hadron Parameters Obtained with QCD Sum Rules. {\em Phys. Rev. D} {\bf 2007}, {\em 76}, 036002, arXiv:0705.0470 [hep-ph].

\bibitem{LMS07d}Lucha, W.; Melikhov, D.I.; Simula, S. Heavy-to-Light Correlators Beyond the Light Cone. {\em Phys. Atom. Nucl.} {\bf 2008}, {\em 71}, 545; {\em Yad. Fiz.} {\bf 2008}, {\em 71}, 569.

\bibitem{LMS07f}Lucha, W.; Melikhov, D.; Simula, S. Can One Control Systematic Errors of QCD Sum-Rule Predictions for Bound States?. {\em Phys. Lett. B} {\bf 2007}, {\em 657}, 148, arXiv:0709.1584 [hep-ph].

\bibitem{BLMS07}Braguta, V.; Lucha, W.; Melikhov, D. Pion Form Factor at Spacelike Momentum Transfers from Local-Duality QCD Sum Rule. {\em Phys. Lett. B} {\bf 2008}, {\em 661}, 354, arXiv:0710.5461 [hep-ph].

\bibitem{BLM11a}Balakireva, I.; Lucha, W.; Melikhov, D. Accuracy of the Pion Elastic Form Factor Extracted from a Local-Duality Sum Rule. {\em J. Phys. G: Nucl. Part. Phys.} {\bf 2012}, {\em 39}, 055007, arXiv:1103.3781 [hep-ph].

\bibitem{BLM11b}Balakireva, I.; Lucha, W.; Melikhov, D. Pion Elastic and $(\pi^0,\eta,\eta^\prime)\to\gamma\,\gamma^\ast$ Transition Form Factors in a Broad Range of Momentum Transfers. {\em Phys. Rev. D} {\bf 2012}, {\em 85}, 036006, arXiv:1110.6904 [hep-ph].

\bibitem{LMS11b}Lucha, W.; Melikhov, D. The Puzzle of the $\pi\to\gamma\,\gamma^\ast$ Transition Form Factor. {\em J. Phys. G: Nucl. Part. Phys.} {\bf 2012}, {\em 39}, 045003, arXiv:1110.2080 [hep-ph].

\bibitem{LM12}Lucha, W.; Melikhov, D. $\gamma^\ast\,\gamma^\ast\to\eta_c$ Transition Form Factor. {\em Phys. Rev. D} {\bf 2012}, {\em 86}, 016001, arXiv:1205.4587 [hep-ph].

\bibitem{BLM12}Balakireva, I.; Lucha, W.; Melikhov, D. Elastic and Transition Form Factors of Light Pseudoscalar Mesons from QCD Sum Rules. {\em Phys. Atom. Nucl.} {\bf 2013}, {\em 76}, 326; {\em Yad. Fiz.} {\bf 2013}, {\em 76}, 358, arXiv:1203.2599 [hep-ph].

\end{thebibliography}
\end{document}